\documentclass[12pt]{article}

\usepackage{geometry} 	
\usepackage{setspace}   	
\usepackage{amsmath,amssymb,amsfonts,amsthm}		
\usepackage[T1]{fontenc}
\usepackage{libertinus}
\usepackage{libertinust1math}
\usepackage{bm}                                 

  \everydisplay{%
    \abovedisplayskip=10pt%
    \belowdisplayskip=10pt%
    \abovedisplayshortskip=6pt%
    \belowdisplayshortskip=6pt%
  }
\usepackage{enumitem}

\usepackage{graphicx}
\usepackage{subcaption}
\usepackage{float}      

\usepackage{fancyhdr}			

\usepackage{xcolor}				
\usepackage{soul} 				

\usepackage{hyperref}			
	\hypersetup{colorlinks=true, citecolor = black, linkcolor = black, urlcolor=black}

\usepackage{tocloft}			

\usepackage{natbib}
\usepackage[USenglish]{babel}
\usepackage[style=iso]{datetime2} 

\usepackage[capitalise]{cleveref}

\usepackage{dutchcal} 

\usepackage[textsize=tiny,disable]{todonotes} 
\usepackage{marginnote}
\newcommand{\mytodo}[2][]{{
 \let\marginpar\marginnote
 \reversemarginpar
 \todo[#1]{#2}}}

\usepackage{booktabs} 
\usepackage{multicol}
\usepackage{multirow}

\usepackage{array}
\newcolumntype{N}{c@{}S}
\newcolumntype{H}{>{\setbox0=\hbox\bgroup}c<{\egroup}@{}}
\newcolumntype{L}[1]{>{\raggedright\let\newline\\\arraybackslash\hspace{0pt}}m{#1}}
\newcolumntype{C}[1]{>{\centering\let\newline\\\arraybackslash\hspace{0pt}}m{#1}}
\newcolumntype{R}[1]{>{\raggedleft\let\newline\\\arraybackslash\hspace{0pt}}m{#1}}

\usepackage[round-mode=places, table-number-alignment=center]{siunitx}

\usepackage{lscape} 

\usepackage[raggedright]{titlesec} 
\makeatletter
\renewcommand*{\@seccntformat}[1]{\csname the#1\endcsname\hspace{20pt}} 
\makeatother

\titleformat*{\section}{\fontsize{16}{16}\bfseries}

\titlespacing*{\paragraph}
  {0pt}
  {0.25em}
  {0.5em}

\titlespacing*{\section}
  {0pt}
  {1em}
  {0.5em}

\titlespacing*{\subsection}
  {0pt}
  {0.5em}
  {0.25em}

\titlespacing*{\subsubsection}
  {0pt}
  {0.25em}
  {0.125em}

\definecolor{darkpowderblue}{rgb}{0.0, 0.2, 0.6}
\definecolor{carmine}{rgb}{0.59, 0.0, 0.09}
\definecolor{cadmiumgreen}{rgb}{0.0, 0.42, 0.24}
\definecolor{burntorange}{rgb}{0.8, 0.33, 0.0}

\newcommand{\cbr}[1]{\left\{ {#1} \right\}}
\newcommand{\sbr}[1]{\left[ {#1} \right]}
\newcommand{\br}[1]{\left( {#1} \right)}

\newcommand{\myquote}[1]{``{#1}"}

\newcommand{\prob}{\mathbb{P}}
\newcommand{\mean}{\mathbb{E}}
\newcommand{\var}{\mathbb{V}}

\newcommand{\reals}{\mathbb{R}}

\newcommand{\naturals}{\mathbb{N}}

\newcommand{\one}[1]{\mathbf{1}\cbr{ #1 }}

\newcommand{\calG}{\mathcal{G}}

\newcommand{\calS}{\mathcal{S}}

\newcommand{\calJ}{\mathcal{J}}
\newcommand{\calA}{\mathcal{A}}

\newcommand{\convprob}{\overset{p}{\rightarrow}}

\newcommand{\covar}{\text{Cov}}

\newcommand{\bmat}[1]{\begin{bmatrix} #1 \end{bmatrix}}

\newcommand{\rank}{\operatorname{rank}}

\newcommand{\diag}{\operatorname{diag}}
\newcommand{\blockdiag}{\operatorname{blockdiag}}
\newcommand{\col}{\operatorname{col}}

\newcommand{\trace}{\operatorname{tr}}
\newcommand{\anc}{\operatorname{anc}}

\newcommand\blfootnote[1]{%
  \begingroup
  \renewcommand\thefootnote{}\footnote{#1}%
  \addtocounter{footnote}{-1}%
  \endgroup
}

\newcommand{\citetwo}[2]{%
  \citet{#1} and \citet{#2}}

\newcommand{\citefour}[4]{%
  \citet{#1}, \citet{#2}, \citet{#3} and \citet{#4}}
  
\newcommand{\citeposs}[1]{\citeauthor{#1}'s \citeyearpar{#1}}

\newcommand{\thmspaceAbove}{5pt plus 2pt minus 2pt}
\newcommand{\thmspaceBelow}{5pt plus 2pt minus 2pt}
\newtheoremstyle{myplain}%
  {\thmspaceAbove}
  {\thmspaceBelow}
  {\itshape}
  {}
  {\bfseries}
  {.}
  { }
  {}
\theoremstyle{myplain}

\newtheorem{corollary}{Corollary}

\newtheorem{proposition}{Proposition}

\newtheorem{lemma}{Lemma}
\newtheorem{algo}{Algorithm}
\newtheorem{remark}{Remark}
    \crefname{remark}{Remark}{Remarks}
    \Crefname{remark}{Remark}{Remarks}

\newtheorem{conjecture}{Conjecture}
    \crefname{conjecture}{Conjecture}{Conjectures}

\makeatletter
\newtheorem*{rep@theorem}{\rep@title}
\newcommand{\newreptheorem}[2]{%
\newenvironment{rep#1}[1]{%
 \def\rep@title{#2 \ref{##1}}%
 \begin{rep@theorem}}%
 {\end{rep@theorem}}}
\makeatother

\newreptheorem{theorem}{Theorem}
\newreptheorem{proposition}{Proposition}
\newreptheorem{corollary}{Corollary}
\newreptheorem{lemma}{Lemma}

\newcommand{\myrepproposition}[3]{
\noindent 
\begin{repproposition}{#2}[#1] \hspace*{0cm}\\
	#3
\end{repproposition}
}

\newcommand{\propositionmarker}[1]{%
  \refstepcounter{proposition}%
  \label{#1}%
}

\newcommand{\mylemma}[3]{
\noindent
\begin{lemma}[#1] \label{#2} \hspace*{0cm}
	#3
\end{lemma}
}

\newcommand{\myreplemma}[3]{
\noindent
\begin{replemma}{#2}[#1] \hspace*{0cm}
	#3
\end{replemma}
}

\newcommand{\lemmamarker}[1]{%
  \refstepcounter{lemma}%
  \label{#1}%
}

\newcommand{\myproof}[1]{
    \noindent {\bf Proof:} #1 
}

\newcommand{\myproofof}[2]{
    \vspace{5pt}
    \noindent {\bf Proof of \cref{#1}:} #2
}

\newcommand{\myremark}[3]{
\noindent
\begin{remark}[#1] \label{#2} \hspace*{0cm}
	#3
\end{remark}
}

\newcounter{propositionpart}[proposition]

\makeatletter
\renewcommand{\p@propositionpart}{\theproposition}

\makeatother
\crefalias{propositionpart}{proposition}

\newcommand{\propositionpartmarker}[1]{%
  \refstepcounter{propositionpart}%
  \label{#1}%
}

\newcounter{lemmapart}[lemma]

\makeatletter
\renewcommand{\p@lemmapart}{\thelemma}

\makeatother
\crefalias{lemmapart}{lemma}

\newcommand{\lemmapartmarker}[1]{%
  \refstepcounter{lemmapart}%
  \label{#1}%
}

\newtheorem{assumptionARpq}{Assumption}
\newtheorem{assumptionNVARpq}{Assumption}
\newtheorem{assumptionDFM}{Assumption}
\newtheorem{assumptionW}{Assumption}

\crefname{assumptionARpq}{Assumption}{Assumptions}
\Crefname{assumptionARpq}{Assumption}{Assumptions}

\crefname{assumptionNVARpq}{Assumption}{Assumptions}
\Crefname{assumptionNVARpq}{Assumption}{Assumptions}

\crefname{assumptionDFM}{Assumption}{Assumptions}
\Crefname{assumptionDFM}{Assumption}{Assumptions}

\crefname{assumptionW}{Assumption}{Assumptions}
\Crefname{assumptionW}{Assumption}{Assumptions}

\newcommand{\myassumptionNVARpq}[3]{%
    \vspace{-2pt}
    \noindent
    \begin{assumptionNVARpq}[#1]\label{#2}
        #3
    \end{assumptionNVARpq}
    \vspace{-5pt}
}

\newcommand{\myassumptionDFM}[3]{%
    \vspace{-2pt}
    \noindent
    \begin{assumptionDFM}[#1]\label{#2}
        #3
    \end{assumptionDFM}
    \vspace{-5pt}
}

\newcommand{\myassumptionW}[3]{%
    \vspace{-2pt}
    \noindent
    \begin{assumptionW}[#1]\label{#2}
        #3
    \end{assumptionW}
    \vspace{-5pt}
}

\setlist[itemize]{itemsep=2pt, topsep=3pt, parsep=0pt, partopsep=0pt}
\setlist[enumerate]{itemsep=2pt, topsep=3pt, parsep=0pt, partopsep=0pt}

\newcommand*{\plotPath}{Plots}%

\newcommand{\plotSizeSingle}{0.5}
\newcommand{\plotSizeDouble}{0.35}

\newcommand{\figspaceBeforePlotArea}{\vspace*{-10pt}}
\newcommand{\figspaceAfterPlotArea}{\vspace*{-15pt}}
\newcommand{\figspaceBetweenCaptionAndNotes}{\\[3pt]}

\newcommand{\tabspaceAfterRule}{\\[-10pt]}      
\newcommand{\tabspaceAfterHeaderRow}{\\[2pt]}
\newcommand{\tabspaceAfterBodyRow}{\\[0pt]}

\newcommand{\authorname}{Marko Mlikota}
\newcommand{\authorinstitution}{Geneva Graduate Institute}

\begin{document}


\title{\vspace*{-0.5 in} \fontsize{18}{20}\selectfont 
	\textbf{Factors as Transmission Patterns}}






\author{\hspace*{1pt}\authorname\blfootnote{
		\setlength{\baselineskip}{4mm} \fontsize{9}{11}\selectfont Correspondence:  Department of International Economics, Geneva Graduate Institute (IHEID), 1202 Geneva, Switzerland. 
		Email: marko.mlikota@graduateinstitute.ch. 
		This paper is a revised version of a part of my dissertation at the University of Pennsylvania,
		and parts of it circulated in a previous, broader working paper titled \myquote{Cross-Sectional Dynamics Under Network Structure: Theory and Macroeconomic Applications}.
		%
		I am highly indebted to my advisors, Frank Diebold and Frank Schorfheide for their continued support and guidance.
		I thank Shuxiao Zhou for research assistance. 
		For helpful comments and discussions I am also grateful to Xu Cheng, Marco Del Negro, Thorsten Drautzburg, Simon Freyaldenhoven, Wayne Gao, Domenico Giannone, Bo Honor\'e, Leon Huetsch, Daniel Lewis, Laura Liu, Geert Mesters, Aaron Mora, Serena Ng, Michael Pollmann, Giorgio Primiceri, Hélène Rey, Joao Ritto, Adrien Wicht as well as seminar and conference participants at Penn, 7th Lindau Meeting on Economic Sciences, SNDE Symposium 2023, Philadelphia Fed, and NBER Summer Institute 2023 (\myquote{Forecasting \& Empirical Methods}), among others.
		I gratefully acknowledge financial support by the Swiss National Science Foundation under Project Grant 10.003.235.
		} \\[-5pt]
	{\em \small \authorinstitution} }

\date{\vspace*{0pt} {\normalsize This Version: \today} }
\maketitle


\vspace*{-20pt}

\begin{spacing}{1.1}

\begin{abstract}

	\noindent 
	I analyze the determinants of factor strength in cross-sectional processes by assuming that bilateral links between units transmit shocks among them.
	This leads to a factor model whose factors represent linearly independent transmission patterns -- columns of the network adjacency matrix -- and whose screeplot mirrors the network's singular-value profile.
	Strong factors correspond to hubs or chained transmissions.
	Sparse factors are due to locally influential units.
	Under lagged transmission, we can infer factors regardless of their strength by estimating the (small) set of bilateral links relevant for dynamics, even without using any network data.
	Applications to monthly output dynamics across US sectors and OECD countries yield estimated links with statistically significant relationships to empirical links.

	\todo{go over all eqs; numbering required?}
	\todo{REMEMBER: DISABLE TODONOTES \& DELETE ToC BEFORE SHARING}

\end{abstract}



\thispagestyle{empty}







\end{spacing}



\newpage

\clearpage
\setcounter{page}{1}


\section{Introduction}
\label{sec_intro}

Factor models are extensively used to study high-dimensional time series dynamics.
Early studies assumed that all factors are strong \citep[see e.g.][]{ChamberlainRothschild1983,BaiNg2002,StockWatson1998,ForniLippi2001}.\todo{cite also Geweke1977 and StockWatson2002 ?}
Motivated by the absence of a clear separation of eigenvalues in empirical screeplots, 
the literature has more recently considered weak factors, whose weakness is either due to vanishing loadings \citep{Kleibergen2009,Onatski2012,AnatolyevMikusheva2022} or sparse loadings with a support that increases slower than $n$ \citep{BaileyEtAl2021,Freyaldenhoven2022,UematsuYamagata2023} or both \citep{ChudikPesaran2011,BaiNg2023}.
In the context of cross-sectional time series with a notion of proximity, 
some studies motivate weak factors with networks \citep[see e.g.][]{ChudikPesaran2011,Freyaldenhoven2022} and relate factor strength to units' out-degrees \citep{PesaranChudik2010,PesaranYang2020}.\todo{and others motivate this geographically, leading to grouped factor models, no?}
%
I work this relation out more explicitly and generally.

I study a cross-sectional time series by assuming that bilateral links between units transmit innovations among them with a lag.
This assumption is inherent in dynamic spatial panel models \citep{Korniotis2010,LeeYu2011,Elhorst2012} and their general-lag versions in \citetwo{ZhuPanLiLiuWang2017}{Schennach2018}.
I consider the Network-Vector-Autoregression (NVAR) of \citet{ZhuPanLiLiuWang2017} that I generalize in \citet{P009a} by separating the frequencies of network interactions and observations. 
As their ratio $q\in \naturals$ diverges, the NVAR($p,q$) converges to the Spatial Autoregression (SAR), which assumes contemporaneous transmission.

The NVAR maps into a factor model whose loading matrix spans the column space of the network adjacency matrix $A$.
Under the canonical normalization, each factor represents a linearly independent transmission pattern (column in $A$) and aggregates lagged values of its representative sender and of all other nodes that transmit along that pattern.
Sparse factors are then due to locally influential units and arise naturally in sparse real-world networks \citep[see e.g.][pp. 791--792 for the production network]{Horvath1998}, even without vanishing loadings, which \citet[p. 588]{BaileyEtAl2021} say \myquote{make little empirical sense}.

Assuming stationary dynamics and abstracting from cross-sectional dependence in errors, 
I characterize the screeplot that results from a given network and derive factor strength from the large-$n$ asymptotics of a NVAR($p,1$) process on a random graph.
This reveals that strong factors can arise due to units with diverging out-degrees, as in \citetwo{PesaranChudik2010}{PesaranYang2020}, but they can also be due to chained transmissions without a dominant unit.
%
It also shows that a weak factor in \citeposs{Onatski2012} sense can be rationalized by lagged innovation transmission through a Erd\H{o}s-Rényi graph with constant link probability and vanishing link strength.

The laggedness of network interactions in the NVAR($p,q$) allows us to identify all factors, regardless of their strength, even when allowing for weak cross-sectioonal dependence.
This builds on the lagged-factor approaches of \citetwo{PenaBox1987}{LamEtAl2011}
and contrasts with the treatment of weak factors as residuals to be averaged out \citep[see e.g.][]{ChudikPesaran2011,BaileyEtAl2021}.
By entertaining the possibility that network interactions unfold at a higher frequency than data is observed, we can weaken -- at observational frequency -- the laggedness assumption by increasing $q \geq 1$ and identify factors while approaching contemporaneous transmission as embodied in the SAR.
%
\todo{defend laggedness assumption; see todo here}

I propose to estimate the NVAR with a sparse underlying network using a data-driven Lasso penalty without using any network data nor specifying a particular network structure.
Basing the estimation solely on time-series dynamics is consistent with factor-model studies and distinguishes my approach from \citet{BarigozziCavaliereMoramarco2025}, who generalize the NVAR($p,1$) of \citet{ZhuPanLiLiuWang2017} by combining several observed link-types.
Targeting a sparse network is in line with many real-world networks and with the random graphs that I show rationalize the empirically observed weak factors.
It distinguishes my approach from \citet{Maung2022}, who estimates an NVAR($p,1$) with a dense, low-rank network.\footnote{
    Where the economic network is dense, as in the international trade and interbank payment networks that \citet[p. 4]{Maung2022} points to, note that $A$ contains only the links along which innovations are transmitted, which are arguably fewer than the links of the economic network itself.
}

I apply the proposed approach to study monthly industrial production (IP) growth dynamics across 117 US manufacturing, mining and utilities sectors and across 34 OECD member-countries, applicants and partners.
A forecasting exercise allows me to select a benchmark specification and corroborate the fit of the NVAR, which improves one-month-ahead forecasts relative to two variants of the factor model.
The links estimated from sectoral output dynamics show a statistically significant relationship to the production network.
This corroborates the salience of the lagged input-output conversion mechanism, which leads to sectoral output dynamics evolving as an NVAR \citep{LongPlosser1983,P009a}.
The links estimated from cross-country IP growth relate significantly to bilateral exchange rate volatility and import shares, thus pointing to likely drivers of global business cycles.
By relating dynamics to many bilateral links rather than a few latent factors, 
the NVAR explicitly estimates spillover and spillback effects among countries' economic performance.

In the NVAR, the interdependence of observations $y_{it}$ and $y_{j,t-h}$ arises as the interplay of the temporal distance between periods $t$ and $t-h$ and the cross-sectional distance between units $i$ and $j$ encoded by the network.
Under a sparse network, this relation is modeled parsimoniously; the dynamic comovement among all series is rationalized by the dynamic innovation transmission along a few bilateral links among units.
This is akin to the assumption that longer-term dynamics are driven by a set of shorter-term dynamics, which is upheld by the general class of VARMA($p,q$) models.

By reducing the number of parameters and applying shrinkage priors, the NVAR leverages both approaches available for addressing the large parameter problem in the Wold representation \citep{Geweke1984}.\todo{see also Chudik \& Pesaran (2011)}
Compared to standard shrinkage methods \citep{Litterman1986,Tibshirani1996}, it applies shrinkage to links -- which in turn summarize the information in predictors at all lags -- rather than to predictors themselves.\footnote{
    See \citet{DeMolEtAl2008,BarigozziBrownlees2018} for Lasso-applications to (unrestricted) VAR models.
}
Compared to reduced-rank VARs \citep{VeluReinselWichern1986} and its antecedents \citep{BoxTiao1977,Sims1981,Reinsel1983}, it finds the linear combination to summarize this information by relying on bilateral links among units, thus imposing a structure across lags and supplying the dynamics with a structural interpretation.

\citep{AhrensBhattacharjee2015,LamSouza2020,DePaula-Rasul-Souza2024,KrisztinPiribauer2022} developed methods to estimate spatial- and network-econometric models in cases where bilateral links are unknown.
The inference I develop extends these approaches to general lagged network effects, \todo{see what to add here when $q>1$ worked out}
%
Yet, it nests their contemporaneous-transmission models as the network interaction frequency $q$ diverges and more traditional known-network approaches \citep{Manski1993,Lee2007,BramoulleDjebbariFortin2009} as the degree of shrinkage diverges.

\todo{once $q>1$ worked out more, add contribution "rationalize dense vs sparse approaches as a matter of frequency"}


\paragraph*{Outline}

The rest of this paper is structured as follows.
In \cref{sec_NVAR}, I provide a refresher on networks, outline the NVAR and motivate this process with a production economy.
\cref{sec_NVARDFM} presents the factor representation of the NVAR and investigates the origins of factor strength from this networked perspective.
I discuss inference in \cref{sec_NVARDIMRED}, \todo{and ID?}
which I then apply in \cref{sec_app}. 
\cref{appsec_model,appsec_NVARIDINFERENCE,appsec_app} accompany the theory, inference and applications, respectively.
\cref{sec_conclusion} concludes.

\paragraph*{Notation} 

I write $a:b$ for the set of integers $\{a,a+1,...,b\}$, $a\leq b$
and 
$K$ for a generic positive and finite constant.
$e_i$ is the $i$th basis vector,
$\iota_n$ is an $n\times 1$ vector of ones,
and $\iota_\calS$ is a vector with ones for indices in the set $\calS$ and zeros elsewhere.
For a symmetric $n \times n$ matrix $B$, $\lambda_1(B) \geq ... \geq \lambda_n(B)$ denote its real eigenvalues in decreasing order.
For an $n \times n$ matrix $M$, 
its spectral radius is $\rho(M) = \max_j |\lambda_j(M)|$,
and
its singular values are $s_1(M) \geq ... \geq s_n(M) \geq 0$ with $s_j(M)^2 = \lambda_j(MM')$.
The spectral norm is $\|M\|=s_1(M)$, 
the maximum absolute column and row sums are $\|M\|_1 = \max_j \sum_i |m_{ij}|$ and $\|M\|_{\infty} = \max_i \sum_j |m_{ij}|$, respectively,
and the squared Frobenius norm is $\|M\|^2_F = \sum_{i,j} m_{ij}^2$.
Note that $\sum_{j=1}^n s_j(M)^2 = \trace(MM') = \|M\|^2_F$.
For symmetric matrices $B$ and $B_0$, the Loewner order $B \succeq B_0$ means $B-B_0$ is p.s.d.
For a vector $v$, $\| v \| = \sqrt{\sum_{i=1}^n v_i^2}$ denotes its Euclidean norm.
For a sequence of random variables $X_n$ and a deterministic sequence $b_n > 0$, 
$X_n = O_p(b_n)$ means that 
$\forall \; \epsilon > 0, \; \exists \; K < \infty$ s.t. $P(|X_n| > K b_n) \leq \epsilon \; \forall \; n$.
For a set of sequences $\{ X_{in} \}_{i=1}^n$, 
$X_{in} = O_p(b_n)$ uniformly in $i = 1:n$ means that 
$\forall \; \epsilon > 0, \; \exists \; K < \infty$ s.t. $\max_{i \leq n} P(|X_{in}| > K b_n) \leq \epsilon \; \forall \; n$.
%
%
For a time series $y_t$, I write $\var[y_t] = \Sigma_y$.

\todo{is some of it trivial and should be dropped?}

\section{Innovation Transmission Along Bilateral Links}
\label{sec_NVAR}


% ...





\paragraph*{Bilateral Connections}

Consider a cross-section indexed by $i=1:n$ and linked by bilateral connections $\{a_{ij}\}_{i,j=1:n}$.
These can be represented by an $n \times n$ adjacency matrix $A$ with elements $a_{ij}$.
I consider a general network that is directed, weighted and possibly signed, such that $a_{ij} \in [-1,1]$ shows the sign and strength of the link from unit $i$ to unit $j$, with $a_{ij} \neq a_{ji}$ possibly. 
Bilateral links give rise to higher-order connections: a walk from $i$ to $j$ of length $k \geq 1$ is $\prod_{s=1}^{k} a_{u_s,u_{s+1}}$, with $u_1 = i$ and $u_{k+1} = j$,
a product of bilateral links that lead from $i$ to $j$, possibly over intermediary units.
Simple matrix algebra reveals that $[A^k]_{ij}$ sums all walks from $i$ to $j$ of length $k$. 
I refer to this quantity as the $k$th-order connection from $i$ to $j$.
%
In the following example, even though unit $3$ is not directly connected to unit $1$ ($a_{31}=0$), there exists a second-order connection via unit $2$ ($a_{32}a_{21}\neq 0$). 
In a production network, unit $1$ could be a supplier to unit $2$, who in turn is a supplier to unit $3$.
\begin{align*}
	A =
	\begin{bmatrix}
			0 & 0 & .1 \\
			.7 & 0 & .2 \\
			0 & .9 & 0 \\
	\end{bmatrix} \; , \; \;
	A^2 =
	\begin{bmatrix}
			0 & .09 & 0 \\
			0 & .18 & .07 \\
			.63 & 0 & .18 \\
	\end{bmatrix} \; , \; \;
	A^3 =
	\begin{bmatrix}
			.06 & 0 & .02 \\
			.13 & .06 & .04 \\
			0 & .16 & .06 \\
	\end{bmatrix} \; .
\end{align*}

Let $e_t =(e_{1t}, ..., e_{nt})'$ be a set of cross-sectional innovations, 
such as productivity shocks across sectors in a production network or belief revisions across individuals in a social network.
In the following, I discuss linear processes that model how $\{e_{jt}\}_{j=1}^n$ transmit along bilateral links over time. 
Throughout, I assume that links are time-invariant and that transmission is uni-directional, with the convention that $a_{ij}$ transmits innovations from $j$ to $i$.
For this, it is helpful to define a few objects.
The out-degree of node $j$ $d_j^{out} = |\{i: a_{ij} \neq 0 \}| \leq n$ is the number of its receivers.
The in-degree of node $i$ $d_i^{in} = |\{j: a_{ij} \neq 0 \}| \leq n$ is the number of its senders.
Let $\bar{d}^{out} = \max_j d_j^{out}$ and $\bar{d}^{in} = \max_i d_i^{in}$.
Similarly, let 
$a_j^{out} = \sum_{i=1}^n a_{ij} $ and $a_i^{in} = \sum_{j=1}^n a_{ij}$,
and 
let $\calA = \{(i,j): a_{ij} \neq 0\}$ be the set of non-zero links in $A$ 
and 
$n_A = |\calA| = \sum_{j=1}^n d_j^{out} = \sum_{i=1}^n d_i^{in}$ its cardinality.
With $|a_{ij}| \leq 1$, 
we have $a_j^{out},a_i^{in} \in [-n,n]$,
$\bar{a}^{out} = \max_j a_j^{out} \leq \|A\|_1 \leq \bar{d}^{out}$,
$\bar{a}^{in} = \max_i a_i^{in} \leq \|A\|_\infty \leq \bar{d}^{in}$,
and 
$\|A\|^2_F \leq n_A$. 
If $a_{ij} \geq 0$, then 
$\bar{a}^{out} = \|A\|_1$
and 
$\bar{a}^{in} = \|A\|_\infty$.




\paragraph*{Bilateral Innovation Transmission}

Consider a weakly stationary cross-sectional time series $y_t = (y_{1t}, ..., y_{nt})'$ with mean zero, and let $e_t \sim WN(0,\Sigma)$ with $\Sigma$ p.d. 
Suppose first that $y_t = \alpha A y_{t-1} + e_t$ follows a VAR(1) with an autoregressive matrix that scales the network adjacency matrix $A$ by some $\alpha \in \reals$.
This process is a common building block in spatial panel data models \citep[see e.g.][]{LeeYu2011,Elhorst2012}.
\citet{LongPlosser1983} derive it for sectoral output and prices in a Real Business Cycle (RBC) production economy by assuming that firms can use purchased inputs for production only with a one-period delay.
In their model, $A$ is the production network, $e_t$ is a sectoral productivity process, and $\alpha=1$.
We then have 
$\partial y_{i,t+1} / \partial y_{jt}  = \partial y_{i,t+1} / \partial e_{jt} = \alpha a_{ij}$, 
and, more generally, $\partial y_{i,t+h} / \partial y_{jt} = [\alpha^h A^h]_{ij}$.
Within one period, an innovation $e_{jt}$ transmits from unit $j$ to unit $i$ along the bilateral link $a_{ij}$.
Such transmissions along direct links accumulate over time: 
$e_{jt}$ takes two periods to reach units that have a second-order connection to $j$, 
three periods to transmit along third-order connections, 
etc.

The restricted VAR($p$) of \citet{ZhuPanLiLiuWang2017} permits a more general mapping between network connections and dynamics.
Following \citet{P009a}, I state it simplified\footnote{
	Specifically, this variant disregards covariates, does not distinguish self- and cross-links and abstracts from restrictions on the rows of $A$.
} 
as
\begin{align} \label{eq_NVARp1}
	y_t = \alpha_1 A y_{t-1} + ... + \alpha_p A y_{t-p} + e_t \; .
\end{align}
In this NVAR($p,1$),
$\alpha = (\alpha_1, ..., \alpha_p)' \in \reals^{p}$ shows how innovation transmission is spread out over $p \in \naturals$ periods:
if $i$ has a first- and no higher-order connections to $j$, i.e. $[A^k]_{ij} = \one{k=1}a_{ij}$, then $\partial y_{i,t+h} / \partial e_{j,t} = \alpha_h a_{ij}$ for $h=1:p$ and zero otherwise.
In \citet{P009a}, I show that 
$\partial y_{i,t+h} / \partial y_{jt}$ is then a linear combination of connections from $i$ to $j$ of orders $k \in \underline{k}:h$ with $\underline{k} = \text{ceil}(h/p)$ (Proposition 1),
and, extending \citet{LongPlosser1983}, I derive \cref{eq_NVARp1} for sectoral output and prices in an RBC economy by assuming that inputs purchased in the past $p$ periods are imperfectly substitutable in production.

When separating 
the frequency at which innovations transmit along direct links 
from 
the frequency at which $y_t$ is observed,
we can accommodate transmissions with even more general lag structures and approach contemporaneous transmission in the limit.
Specifically, in \citet{P009a}, I suppose that we observe every $q \in \naturals$ periods a latent NVAR($p,1$) process $x_\tau$ and call the resulting observed process an NVAR($p,q$).
Distinguishing discrete sampling (stock variable) and temporal aggregation (flow variable), we have 
\begin{align} \label{eq_NVARpq}
    x_\tau = \alpha_1 A x_{\tau-1} + ... + \alpha_p A x_{\tau-p} + e_\tau \; , \quad
    y_{t} =
    \begin{cases}
        x_{tq} & \text{if $y_t$ is stock variable} \; , \\
        x_{tq} + ... + x_{tq-q+1} & \text{if $y_t$ is flow variable} \; . \footnotemark
    \end{cases}
\end{align}
\footnotetext{
	If the flow is instead observed as an average, then $y_t = (x_{tq} + ... + x_{tq-q+1})/q$, 
	and all results for the flow case in this paper apply after appropriate rescaling.
}
$q$ indicates the network-interaction frequency relative to the observational frequency.
Under $q=1$, both coincide, and $y_t$ follows an NVAR($p,1$).
%
%
Under $q>1$, multiple transmission rounds occur in a single period $t$ and dynamics at horizon $h$ may depend on connections of order $k>h$:
for example,
if $y_t$ is a stock variable, 
$\partial y_{i,t+h} / \partial y_{jt}$ is a linear combination of connection-orders $k \in \underline{k}:hq$, where $\underline{k} = \text{ceil}(hq/p)$ (Proposition 2).\footnote{
	The analogous statement for the flow case distinguishes $q$ different cases, depending on which high-frequency period $\tau \in (tq-q+1):tq$ is responsible for the change in $y_{jt}$ (Proposition 3).
}
%
%
%
%
As $q \rightarrow \infty$, 
network interactions occur at an ever higher frequency,
and the flow-case NVAR($p,q$) with $\Sigma = q^{-1}\Sigma_*$ converges to the Spatial Autoregression or the Spatial Error Model 
-- which coincide in absence of covariates and differ otherwise --, 
whereby $\sum_{l=1}^p \alpha_l$ is the spatial lag (Propositions 6 and 8).


\section{Factors as Transmission Patterns}
\label{sec_NVARDFM}






The NVAR relates the dynamics of all variables in $y_t$ to innovation transmission along a set of bilateral links.
Factor models instead relate the dynamics of all variables in $y_t$ to a set of factors, which may evolve dynamically as in a Dynamic Factor Model (DFM).
They do so by decomposing $y_{it}$ into a common component $\Lambda_{i\cdot} f_t$ and an idiosyncratic component $\xi_{it}$, with $\mean[f_t\xi_t']=0$:
\begin{align} \label{eq_DFM}
	y_t = \Lambda f_t + \xi_t  \; , \quad \xi_{t} \sim WN(0,\Sigma_\xi) \; , \quad f_t \in \reals^r \; , \; r \leq  n \; .
\end{align}
The NVAR($p,1$) can quite trivially be written as a factor model: 
given $r=\rank(A) \leq n$, 
take $n \times r$ and $r \times n$ full-rank matrices $B$ and $C$ so that $A=BC$, 
and set $\Lambda = B$ and $f_t = C x_t$, with $x_t = \sum_{l=1}^p \alpha_l y_{t-l}$.
I state this result as \cref{prop_NVARp1_to_DFM} and analyze the \myquote{networked} DFM below.
Under suitable assumptions following \citet{Pesaran2006}, \cref{prop_DFM_to_NVARp1} in \cref{appsec_model} shows that a DFM can be approximated by an NVAR under large $n$.
However, this reverse relation is not useful for my analysis because 
it cannot accommodate weak factors (as defined below). 

\myrepproposition{Factor-Model Representation of NVAR($p,1$)}{prop_NVARp1_to_DFM}{
	Let $y_t$ evolve as in \cref{eq_NVARp1} 
	with $e_t \sim WN(0,\Sigma)$ and $\mean[e_t y_{t-l}']=0$ for $l \geq 1$.
	Let $r=\rank(A)$,
	and take $n \times r$ and $r \times n$ full-rank matrices $B$ and $C$ s.t. $A=BC$.
	Then we can write $y_t$ as in \cref{eq_DFM} with $\Lambda = B$, $f_t = C \sum_{l=1}^p \alpha_l y_{t-l}$ and $\xi_t = e_t$.
}

The NVAR interprets factors as transmission patterns.
The loading matrix $\Lambda=B$ spans the column space of $A$, 
and a column $j$ of $A$ records the \emph{transmission pattern} of \emph{sender}-node $j$, $\{a_{ij}\}_{i=1}^n$.
The matrix $C$ spans the row space of $A$,
and a row $i$ of $A$ records the \emph{reception pattern} of \emph{receiver}-node $i$, $\{a_{ij}\}_{j=1}^n$.
By the usual factor-identification problem,
this rank factorization is not unique;
the DFM pins down the space spanned by the transmission patterns
but cannot identify their senders.
The network interpretation proposes a canonical normalization: 
pick $r$ nodes $\calJ=\cbr{j_1,...,j_r}$ whose transmission patterns form a basis of $\col(A)$,
and set $\Lambda = A_{\cdot\calJ}$. 
Then, $C=(\Lambda'\Lambda)^{-1}\Lambda'A$ so that $C_{\cdot\calJ} = I_r$, 
and $A_{\cdot j} = \Lambda C_{\cdot j} = \sum_{k=1}^r c_{kj}A_{\cdot j_k}$.
Factor $k$ aggregates the lagged observables $y_{j,t-l}$ of all nodes $j$ whose transmission pattern has a component along that of representative sender $j_k$:
$$ f_{kt} = C_{k\cdot}  \sum_{l=1}^p \alpha_l y_{t-l} = \sum_{l=1}^p \alpha_l \br{ y_{j_k,t-l} + \sum_{j\notin \calJ}c_{kj}y_{j,t-l} } \; . $$ 
A node with $A_{\cdot j} = 0$ has $C_{\cdot j} = 0$ and does not enter any factor.
A node with $A_{\cdot j} = \gamma A_{\cdot j_k}$ has $C_{\cdot j} = \gamma e_k$ and enters only factor $f_{kt}$, and $\gamma$ is its weight in it.
A node with $A_{\cdot j} = \gamma_1 A_{\cdot j_k} + \gamma_2 A_{\cdot j_h}$ has $C_{\cdot j} = \gamma_1 e_k + \gamma_2 e_h$; it enters factors $k$ and $h$ with respective weights $\gamma_1$ and $\gamma_2$ and transmits to the union of out-neighborhoods of the two representative senders $j_k$ and $j_h$ with strengths $\gamma_1a_{i,j_k}$, $\gamma_2a_{i,j_h}$ or $\gamma_1a_{i,j_k}+\gamma_2a_{i,j_h}$, depending on whether a receiving unit is reached by the former, by the latter, or by both.

In the following unweighted network, node 3 transmits to all units, node 1 transmits to units 1 and 2, and node 2 does not transmit to any unit:
\begin{align*}
	A = \bmat{ 1 & 0 & 1 \\ 1 & 0 & 1 \\ 0 & 0 & 1 } \; , \quad \Lambda = A_{\cdot \mathcal{J}} = \bmat{ 1 & 1 \\ 1 & 1 \\ 0 & 1 } \; , \quad
	C = \bmat{ 1 & 0 & 0 \\ 0 & 0 & 1 }  \; .
\end{align*}
Since $\rank(A)=2$, an NVAR($p,1$) results in a DFM with two factors, given by nodes 1 and 3, respectively: 
$f_{1t} = \sum_{l=1}^p \alpha_l y_{1,t-l}$ and $f_{2t} = \sum_{l=1}^p \alpha_l y_{3,t-l}$.
The first is sparse; only units 1 and 2 load on it.
The second is global; all units load on it. 
If instead $A$ is such that node 2 shares node 1's transmission pattern, i.e. $A_{\cdot 2} = A_{\cdot 1}=(1,1,0)'$, then $\Lambda$ is unchanged, and only the second column of $C$ changes: $C_{\cdot 2} = C_{\cdot 1} = (1,0)'$.
Factor 1 is then the community formed by nodes 1 and 2, and either node can serve as its representative in $\Lambda_{\cdot 1}$: $f_{1t} = \sum_{l=1}^p \alpha_l ( y_{1,t-l} + y_{2,t-l} )$.
\todo{show also what happens if $A_{\cdot 2} = 0.2 A_{\cdot 3} + 0.3 A_{\cdot 1}$}

\myremark{Selecting $\calJ$ given $A$}{rem_selectJ}{
	We can select $\calJ$ by maximizing the squared volume spanned by the selected transmission patterns, $\det(A_{\cdot \calJ}'A_{\cdot\calJ})$ \citep[maximal volume principle of][]{GoreinovEtAl1997}.
	This leads to a numerically stable $C$.
	It also implies $|c_{kj}| \leq 1 \; \forall \; k,j$ so that no node enters a factor with a larger weight than the latter's representative sender, thus providing a precise notion of representativity.\footnote{
		Replacing $j_k$ by $j$ in $\calJ$ turns $\Lambda$ into $\Lambda M$, where $M$ is $I_r$ with column $k$ replaced by $C_{\cdot j}$. Thus, $\det M = c_{kj}$ and the squared volume changes by the factor $c_{kj}^2$, implying that $|c_{kj}| > 1$ would contradict maximality. See \citet[Lemma 3.1]{GuEisenstat1996}. 
	}
	Exact maximization is combinatorial, but the strong rank-revealing QR factorization of \citet{GuEisenstat1996} approximates this maximum in two steps and has a transparent network interpretation.
	First, QR with column pivoting \citep{BusingerGolub1965} selects nodes greedily, each step adding the node that increases the volume most: $j_1 = \arg\max_j \|A_{\cdot j}\|$ is the node with the strongest transmission pattern; 
	$j_2 = \arg\max_{j \neq j_1} \|(I - P_{j_1}) A_{\cdot j}\|$, with $P_{j_1} = A_{\cdot j_1} (A_{\cdot j_1}' A_{\cdot j_1})^{-1} A_{\cdot j_1}'$, is the node whose transmission pattern is strongest after that of $j_1$ is partialled-out; 
	and so on for $r$ steps.
	Second, for a tolerance $f \geq 1$, a selected and an unselected node are swapped whenever the swap raises the volume by more than the factor $f \geq 1$.\footnote{
		Nodes with proportional transmission patterns are tied, and the tie can be broken by a secondary criterion such as the node's self-link or size. 
	}
	Since the volume ratio of a swap equals $|c_{kj}|$ (see footnote), the procedure stops exactly when $|c_{kj}| \leq f$ for all $k, j$.
	$f = 1$ maximizes the volume (locally).
}

For $r < n$, the NVAR($p,1$) belongs to the class of reduced-rank VARs.
\citet{VeluReinselWichern1986} restrict the lag-polynomial in a VAR($p$) as $\Pi(L)=B(L)C(L)$ for $n \times r$ and $r \times n$ polynomials $B(L)$ and $C(L)$ and single out two special cases: $\Pi_l = B_0 C_{l}$ \citep[cf.][]{BoxTiao1977} and $\Pi_l = B_l C_0$ \citep[leading to the index model of][]{Sims1981,Reinsel1983}.
The NVAR($p,1$) works at the intersection $\Pi_l = B_0 D_l C_0$, 
where it sets $D_l = \alpha_l I_r$.
In their first special case, \citet{VeluReinselWichern1986} resolve the non-uniqueness of the factorization by setting an $r \times r$ block of $B_0$ to $I_r$, thus separating $r$ reference receivers.
My above normalization sets $B_0 = A_{\cdot \calJ}$ so that the $r$ processes in $C_0 y_{t-l}$ are interpreted as representative senders.

The strength of node $j$'s transmission pattern can be quantified by the out-degree $d_j = |\cbr{i:a_{ij} \neq 0}|$ or by the column-norm $\| A_{\cdot j} \|^2$.
With $\Lambda = A_{\cdot \calJ}$, both relate to quantities that are standardly discussed in the factor-model literature.
The latter typically considers large $n$ asymptotics,
whereby the factor process -- and $\Sigma_f$ in particular -- is fixed,
while $y_{t,n}$, $\Lambda_n$, $\xi_{t,n}$ and $\Sigma_{\xi,n}$ depend on $n$.
Factor loadings are standardly specified as bounded \citep[see e.g.][]{StockWatson1998,BaiNg2002,Pesaran2006},
and 
the errors $\xi_{t,n}$ can be be weakly-dependent, 
leading to an approximate factor structure as in \citefour{ChamberlainRothschild1983}{StockWatson1998}{ForniLippi2001}{BaiNg2002};
%
see \cref{assDFM_weakcsdep,assDFM_boundedloadings}.

\myassumptionDFM{}{assDFM_weakcsdep}{
	$\Sigma_{\xi,n}$ is p.d. and $\| \Sigma_{\xi,n} \| \leq K \; \forall \; n$.
}

\myassumptionDFM{}{assDFM_boundedloadings}{
	$\max_{i \leq n} \| \Lambda_{i\cdot,n} \| \leq K \; \forall \; n$.
}

Writing the $k$th singular value of $\Lambda_n$ as proportional to $n^{\alpha_k}$, $\alpha_k \in [0,1]$ denotes the strength of a factor,
whereby $s_k(\Lambda_n)$ can be replaced by the column norm $\| \Lambda_{\cdot k,n} \|^2$ under the principal-components rotation in which $\Lambda_n'\Lambda_n$ is diagonal.\footnote{
	More generally, and useful for my mapping of NVAR dynamics to factor models, linear independence of $\Lambda_n$'s columns 
	implies that diverging column norms lead to diverging singular values.
} \todo{is that footnote statement indeed useful?! + verify that mathematical claim!}
The early literature \citep{ChamberlainRothschild1983,BaiNg2002} studied strong factors, i.e. factors with $\alpha_k = 1$.
More recently, the literature studied weak(er) factors that have $\alpha_k < 1$ 
-- with differing labels "semi-strong", "weak", "weakly influential", etc.
\citep{ChudikPesaran2011,Onatski2012,LettauPelger2020,BaileyEtAl2021,Freyaldenhoven2022,UematsuYamagata2023,BaiNg2023}.
For a particular rotation $\Lambda_n$, it defines a factor to be sparse if its support $|G_{k,n}|<n$, $G_k = \{i:\Lambda_{ik} \neq 0\}$.
A factor can be sparse yet strong, provided that its support increases at rate $n$ \citep{MoenchEtAl2013,AndoBai2017,Freyaldenhoven2026}.
It can also be dense yet weak if its loadings vanish \citep{Kleibergen2009,Onatski2012,AnatolyevMikusheva2022}.
Most recently, the literature has turned to studying factors that are weak due to sparsity, with supports increasing slower than $n$ \citep{BaileyEtAl2021,Freyaldenhoven2022,UematsuYamagata2023}. 

Regardless of the source of factor weakness, studies of the approximate factor model typically do not analyze weak factors with $\alpha_k=0$,
because under weak-cross-sectional dependence, a factor with bounded strength and support over some units $G_k$ is observationally equivalent to idiosyncratic cross-correlation among those units.
Instead, a minimal strength $\alpha_k > 0$ and large $T$ is required to estimate a weak factor \citep[see e.g.][]{Onatski2012,BaileyEtAl2021,Freyaldenhoven2022,BaiNg2023},\footnote{
	Studies of the classical factor model can handle $\alpha_k=0$; see \citet{AndersonRubin1956,JohnstoneLu2009,CaiEtAl2013} for frequentist and \citet{West2003,CarvalhoEtAl2008,KaufmannSchumacher2017,KaufmannSchumacher2019} for Bayesian approaches.
}
and weak factors that violate this assumption are instead treated as residue and averaged out under large $n$ as in \citet{ChudikPesaran2011,PesaranChudik2010}.
Under the NVAR($p,1$), due to the laggedness of network interactions, all factor realizations $f_t = C \sum_{l=1}^p \alpha_l y_{t-l}$ are predictable from the past, while innovations $\xi_t = e_t$ are not.
This allows us to identify factors regardless of their strength, as I explain in \cref{sec_NVARDIMRED}.

The NVAR informs the weak-factor literature by giving factors a structural origin, linking their support and strength to the positions of representative senders in the network.
Sparse factors then naturally arise due to the presence of locally influential units in real-world networks, which tend to be sparse \citep[see e.g.][pp. 791--792 for the production network]{Horvath1998}.
Factor strength then becomes a property of the network $A_n$ and the time profile of innovation transmission $\alpha$, which together determine the dynamics of $y_{t,n}$.
In the following, I analyze this networked origin of factor strength.
Because $\var[f_t] = C_n \Sigma_{x,n} C_n'$ is not fixed under my canonical normalization, 
I redefine factor strength directly in terms of eigenvalues of $\Sigma_{y,n}$.\footnote{
	Alternative normalizations would eliminate the need for this redefinition.
	For example, omitting $n$-subscripts, let $S = C \Sigma_x C'$, take $H = S^{1/2}Q$ with $Q$ orthogonal such that $Q'S^{1/2}\Lambda'\Lambda S^{1/2}Q = D$ is diagonal with decreasing entries.
	Then $\tilde\Lambda = \Lambda S^{1/2} Q$, $\tilde f_t = Q'S^{-1/2}Cx_t$ and $\Sigma_{\tilde f} = I_r$. (Also, $\tilde\Lambda' \tilde\Lambda = D$ and $\tilde\Lambda\tilde\Lambda' = A \Sigma_x A'$.)
	However, the loadings then do not correspond to the transmission patterns of representative senders. 
}
Also, I define weak stationarity as requiring bounded variances,
and I abstract from cross-sectional dependence among innovations $e_{t,n}$.

\myassumptionNVARpq{}{ass_NVARp1_stat}{
	$\det(I_n-\sum_{l=1}^p \alpha_l z^l A_n) \neq 0$ for all $|z| \leq 1$ 
	-- i.e. $\phi_{\lambda_i}(z) = 1 - \lambda_i \sum_{l=1}^p \alpha_l z^l \neq 0$ for all $|z| \leq 1$ and all eigenvalues $\lambda_i$ of $A_n$ \citep[Proposition 5]{P009a} --,
	and $\max_i \var[y_{it,n}] < \infty$.
}

\myassumptionNVARpq{}{ass_NVARp1_actuallagp}{
	$\alpha_p \neq 0$.
}

\myassumptionNVARpq{}{ass_NVARp1_Sigmadiag}{
	$\Sigma_n = \sigma^2 I_n$.
}

\cref{prop_screeplot_NVARp1} characterizes the population screeplot 
-- the eigenvalues of $\Sigma_y$ -- 
implied by the NVAR($p,1$) for a fixed $n$.
By (i), $r=\rank(A)$ eigenvalues are above the noise floor $\sigma^2$ and the remaining $n-r$ equal to it.
By (ii), the elevated eigenvalues follow the singular values of the network:
up to the two scalars $\lambda_{min}(\Sigma_x)$ and $\lambda_{max}(\Sigma_x)$ that do not depend on $j$, 
the screeplot is the squared singular-value profile of the network, 
shifted up by $\sigma^2$.

\myrepproposition{Screeplot of NVAR($p,1$)}{prop_screeplot_NVARp1}{
	Let $y_t$ evolve as in \cref{eq_NVARp1},
	and suppose \cref{ass_NVARp1_stat,ass_NVARp1_actuallagp,ass_NVARp1_Sigmadiag} hold.
	Let 
	$l_0$ be the smallest lag with $\alpha_{l_0} \neq 0$, 
	$x_t = \sum_{l=1}^p \alpha_l y_{t-l}$, 
	and 
	$r=\rank(A)$.
	Then, 
	\begin{itemize}
		
		\item[(i)] $\lambda_j (\Sigma_y) > \sigma^2$ for $j \leq r$ and $\lambda_j(\Sigma_y) = \sigma^2$ for $j>r$,
		
		\item[(ii)] $\sigma^2 + \lambda_{min}(\Sigma_x) s_j(A)^2 \leq \lambda_j(\Sigma_y) \leq \sigma^2 + \lambda_{max}(\Sigma_x) s_j(A)^2$ for $j=1:n$, 
		whereby it holds that 
		$\alpha_{l_0}^2 \sigma^2 \leq \lambda_{min}(\Sigma_x)$
		and 
		$s_j(A)^2 \leq \|A\|_1 \|A\|_\infty \leq \bar{d}^{out} \bar{d}^{in}$;
		
		\item[(iii)] if $A$ is symmetric, then, for every $j$ with $\|\alpha\|_1 s_j(A) < 1$,
		$ \lambda_j(\Sigma_y) \leq \sigma^2 / ( 1 - \|\alpha\|_1 s_j(A) )^2$.

		\item[(iv)] $\sum_{j=1}^n (\lambda_j(\Sigma_y)-\sigma^2) \leq \lambda_{max}(\Sigma_x)n_A$;
		
		\item[(v)] $\sigma^2 \br{ \alpha_{l_0}^2 s_1(A) - \|\alpha\| }_+^2 \leq \lambda_{max}(\Sigma_x) \leq \|\alpha\|_1^2 \, \lambda_1(\Sigma_y)$,
        where $(z)_+ = \max\{z,0\}$.
		
	\end{itemize}

}

\todo{for the following, note that $\alpha$ could also be $\alpha_n$. Say I think of this transmission pattern as fixed and invariant to the size and network structure of the cross-section.}

\citet{ChudikPesaran2011} consider $x_t = \Phi x_{t-1} + u_t$ -- what I call an NVAR($1,1$) --
and split $\Phi$ into a sparse neighborhood part with bounded row norms and a dense non-neighborhood part with entries of order $n^{-1}$ so that the process is cross-sectionally weakly dependent.
In that environment, \citet{PesaranChudik2010} \todo{verify citation}
show that strong dependence can arise from dominant units (hubs), 
i.e. columns of $\Phi$ whose norm increases with $n$.
\citet{PesaranYang2020} show that a strong factor can arise due to a unit whose out-degree diverges.

A hub implies $s_1(A_n) \rightarrow \infty$, as formalized in \cref{rem_hub}.
\cref{prop_screeplot_NVARp1_sandwich} shows that $s_1(A_n) \rightarrow \infty$ is indeed a sufficient condition for the existence of a strong factor, i.e. $\lambda_1(\Sigma_{y,n}) \rightarrow \infty$,
because under \cref{ass_NVARp1_actuallagp}, $\lambda_{min}(\Sigma_{x,n}) \geq \alpha_{l_0}^2 \sigma^2$ is bounded away from zero uniformly in $n$.
However, \cref{prop_screeplot_NVARp1_sandwich,prop_screeplot_NVARp1_sandwichforsigx} together show that $\lambda_1(\Sigma_{y,n}) \rightarrow \infty$ iff $\lambda_{max}(\Sigma_{x,n}) \rightarrow \infty$,
both of which are implied by, but do not require, $s_1(A_n) \rightarrow \infty$.
Thus, we can have a strong factor even without a dominant unit, and, in particular, even if out- and in-degrees stay bounded.
In line with that, \cref{rem_chainedtransmission_tree} illustrates that a strong factor can result from a chained transmission in which $s_1(A_n)$ stays bounded and the process satisfies \cref{ass_NVARp1_stat} for all $n$ and in the limit.\footnote{
	Note that my example differs from \citet[p. 7]{ChudikPesaran2011}, whose chain produces an exploding variance, which motivates their Assumption 4 that prevents this example. 
}
In contrast, \cref{rem_completecommunity} shows that dense communities do not lead to strong factors under stationarity,
because the latter restricts feedback in the network,
and in a community, each member's transmission is fed back by the other members of the community.\footnote{
	In line with that, \cref{rem_hub} shows that stationarity restricts the hub's self-link $a_{jj}$.
}

\myremark{Hub}{rem_hub}{
	Under the conditions of \cref{prop_screeplot_NVARp1},
	suppose $\bar d^{out}_n = cn$.
	If all non-zero links of node $j$ with maximal out-degree are $|a_{ij}| \geq a > 0$, then $\lambda_1(\Sigma_y) \geq \sigma^2 (1+\alpha_{l_0}^2 a^2 cn)$ diverges.
	Stationarity does not preclude this: 
	if, for instance, $j$ is the only node with out-links, 
	then $A = A_{\cdot j} e_j'$ has $a_{jj}$ as its only non-zero eigenvalue, 
	and $\var[y_{it,n}] = \gamma_0(c\alpha,\sigma^2) \; \forall \; i$, 
	where $\gamma_0(\phi,\sigma^2)$ is the variance of a stationary AR($p$) with coefficients $\phi_l$ and innovation variance $\sigma^2$,
	so that \cref{ass_NVARp1_stat} can hold irrespective of $c$ and $n$.
}

\myremark{Chained Transmission}{rem_chainedtransmission_tree}{
    Under the conditions of \cref{prop_screeplot_NVARp1}, let $p = 1$, and let $A$ be a complete binary tree of depth $m\geq 1$:
    $n = 2^{m+1} - 1$ nodes and $a_{ij} = 1$ if $i$ is a child of $j$ and zero otherwise (unit 1 transmits to 2 and 3, unit 2 to 4 and 5, etc.).
	This network has bounded degrees so that $s_1(A) = \sqrt{2}$.
	Yet, $\lambda_1(\Sigma_y) \rightarrow \infty$ whenever $2 \alpha^2 \geq 1$,
	and \cref{ass_NVARp1_stat} holds for $\alpha^2 \in (1/2,1)$.
}

\myremark{Complete Community}{rem_completecommunity}{
	Under the conditions of \cref{prop_screeplot_NVARp1},
	let a set $\calG$ of $m\geq 2$ nodes form a complete community that is not linked to the rest of the network:
	$a_{ij} = a \neq 0$ if $i, j \in \calG$ and zero if exactly one of $i, j$ lies in $\calG$.
	The community adds exactly one eigenvalue $\lambda_j(\Sigma_y)= \gamma_0(am \alpha, \sigma^2)$ above the floor.
	Stationarity requires $|a|=O(1/m)$ and therefore $\Sigma_j(\Sigma_y) \rightarrow \sigma^2$ as $m\rightarrow \infty$.
}

Excluding the environments where 
$\lambda_{max}(\Sigma_{x,n})$ diverges while $s_1(A_n)$ stays bounded, 
%
factor strength is governed by the singular values of $A_n$,
which the literature \citep[e.g.][]{BasakRudelson2021} characterizes for different random graphs.
\cref{rem_erdosrenyi} considers an Erd\H{o}s-Rényi graph with constant link probability $b$ and vanishing link strength $a_n$, 
both restricted to values under which the resulting process $y_{t,n}$ is stationary with probability approaching one.
An NVAR($p,1$) process on this random graph generates 
a single weak factor in \citeposs{Onatski2012} sense
and 
a continuum of eigenvalues that converge in probability to the floor $\sigma^2$ but are above it with probability approaching one.

\myremark{Erd\H{o}s-Rényi}{rem_erdosrenyi}{
	Under the conditions of \cref{prop_screeplot_NVARp1},
	let $a_{ij} = a_n$ with probability $b \in (0,1)$ and zero otherwise, i.i.d. across $i$ and $j$.
	As $n \rightarrow \infty$,
	with probability approaching one,
	stationarity requires $a_n = O(1/n)$.
	For $a_n = c/n$ with fixed $c < 1/(\|\alpha\|_1 b)$ s.t. stationarity holds with probability approaching one,
	we have 
	(i) $s_1(A_n) = cb + O_p(n^{-1/2}) \convprob cb$,
	(ii) $s_2(A_n) = O_p(n^{-1/2}) \convprob 0$,
	and (iii) $\prob[s_n(A_n) > 0] \convprob 1$,
	so that, by \cref{prop_screeplot_NVARp1_sandwich},
	\begin{itemize}
		\item[(i)] $\prob[\lambda_1(\Sigma_y) \geq \sigma^2 (1 + \alpha_{l_0}^2 c^2 b^2) - \varepsilon] \rightarrow 1$ for any $\varepsilon > 0$;
		\item[(ii)] $\lambda_2(\Sigma_y) \convprob \sigma^2$ provided that $\lambda_{max}(\Sigma_x)$ is bounded;
		\item[(iii)] $\prob[\lambda_n(\Sigma_y) > \sigma^2] \convprob 1$.
	\end{itemize}
}

\todo{ see comment here on Erdoy-Renyi with fixed $a$ and vanishing $b_n$}



\section{Inference on Transmission Patterns}
\label{sec_NVARDIMRED}



In this section, I discuss how to infer the transmission patterns that govern cross-sectional and aggregate dynamics under an NVAR($p,1$).
Even under a dense network $A$, the NVAR reduces dimensionality by restricting the dynamic comovement of $y_{it}$ and $y_{j,t+h}$ for any two units $i,j=1:n$ and at all horizons $h\geq 1$ to be the result of lagged transmissions of innovations along bilateral links.
Specifically, under an NVAR($p,q$), observed dynamics follow a VARMA($p,q^*$) process with $q^* = \text{floor}(d/q)$ and $d=p(q-1)$ or $d=(p+1)(q-1)$ in the stock- and flow-case, respectively \citep[Proposition 4]{P009a},
and relative to an unrestricted VARMA($p,q^*$), 
the NVAR($p,q$) reduces the number of parameters for any $p>1$ or $q>1$ from $n^2(p+q^*)$ to $n^2 + p-1$.
This count 
disregards the variance-covariance matrix of innovations $\Sigma$
and 
foreshadows the normalization required to separately identify $\alpha \in \reals^p$ and $A \in \reals^{n\times n}$.
If in addition $A$ is restricted to be sparse, in line with the sparsity of real-world networks, then this further reduces the dimensionality of the estimation problem.
The dynamic comovement among all units at all horizons is then rationalized by dynamic innovation transmissions along a small set of bilateral links.\footnote{
	Note that this transmission is assumed to be uni-directional 
	-- the direct link from $i$ to $j$, $a_{ij}$, transmits innovations from $j$ to $i$ -- and homogeneous across unit pairs $(i,j)$ and over time.
}
\todo{mention pervasive sparsity of real world networks!}






The NVAR($p,1$) from \cref{eq_NVARp1} can be written as the linear regression 
$$ y_{it} = x_{it}'\alpha + e_{it} \quad \text{or} \quad y_t = X_t \alpha + e_t \; , $$
where $x_{it}$ is the $i$th row of $X_t = A\tilde X_t$, with $\tilde X_t = [ y_{t-1},y_{t-2},...,y_{t-p} ]$.
To simplify notation, I suppress the dependence of $X_t$ on $A$.
Compared to an unrestricted VAR($p$),
rather than freely relating $y_{it}$ to the $np$ covariates $\{y_{j,t-l}\}_{j=1:n,l=1:p}$,
the NVAR($p,1$) uses the $n$ links $\{a_{ij}\}_{j=1:n}$ to compress this information into the $p$ covariates $x_{i,t-l} = \sum_{j=1}^n a_{ij}y_{j,t-l}$, $l=1:p$,
and in turn the $p-1$ free parameters in $\alpha$ determine the importance of different lags of $x_{it}$ for the dynamics of $y_{it}$.\footnote{
	Even though $\mean_{t-1}[y_{it}]$ contains the same linear combinations of $\{y_{j,t-l}\}_{j=1:n}$ at all lags $l=1:p$, dynamics at higher horizons $h$ are driven by different linear combinations, since higher-order network connections accumulate over time.
}
Conditioning on $A$ and $\Sigma$, we obtain the Least Squares (LS) estimator for $\alpha$:
\begin{align} \label{eq_NVARp1_alphaHat}
	\hat{\alpha}|(A,\Sigma) =  \sbr{ \sum_{t=1}^T X_t'\Sigma^{-1}X_t }^{-1} \sbr{  \sum_{t=1}^T X_t' \Sigma^{-1} y_t } \; .
\end{align}
As usual, under $e_t\sim N(0,\Sigma)$, it is also the (conditional) Maximum Likelihood (ML) estimator and the posterior-mean and -mode under a Uniform prior for $\alpha|(A,\Sigma)$.
We can estimate $\Sigma$ standardly by $\hat\Sigma|(A,\alpha) = \frac{1}{T}\sum_{t=1}^T e_t e_t'$.
Restricting $\Sigma=\diag(\sigma^2_1,...,\sigma^2_n)$, we have $\hat\sigma_i^2 | (Y,\alpha,A) = T^{-1} \sum_{t=1}^T e_{it}^2$.
The joint ML estimator $(\hat\alpha,\hat\Sigma)|A$ is the joint posterior mode under Uniform priors and can be obtained by iterating on these conditional estimators until convergence \citep[see][]{MengRubin1993}.
\citet[Section 3]{P009a} establishes point-identification of $\alpha|A$ 
and consistency and asymptotic Normality of $(\hat\alpha,\hat\Sigma)|A$ under large $T$ asymptotics.

The NVAR($p,1$) can also be written as the linear regression
\begin{align} \label{eq_NVARp1_linearreg_A}
	y_t = A z_t + u_t \; , \quad \text{or} \; \; Y = Z A' + U \; ,
\end{align}
where $z_t = \sum_{l=1}^p \alpha_l y_{t-l} = \tilde X_t \alpha $, and the $T \times n$ matrices $Y$, $Z$ and $U$ stack $y_t$, $z_t$ and $u_t$ along rows, respectively. 
To simplify notation, I suppress the dependence of $z_t$ on $\alpha$.
In the following, let $\Sigma=\diag(\sigma^2_1,...,\sigma^2_n)$, 
and suppose data on a network $B$ with elements $b_{ij}$ is available.




Under independent priors $a_{ij} \sim N(b_{ij},\lambda_a^{-1})$, we obtain independent Normal conditional posteriors for the rows $a_i = A_{i\cdot}'$ of $A$:
\begin{align*}
	a_i \mid (Y,\alpha,\Sigma,B,\lambda_a) \sim N \br{ \hat a_i , \sigma_i^2 \bar U_i } \; , \quad 
	\bar U_i = \br{ Z'Z + \lambda_a \sigma_i^2 I_n }^{-1} \; , \quad 
	\hat a_i = \bar U_i \br{ Z'Y_{\cdot i} + \lambda_a \sigma_i^2 b_i } \; .
\end{align*}
Their modes $\hat a_i$ are the conditional optimizers of the Least Squares objective function with a Ridge-/L2-penalty
\begin{align} \label{eq_NVARp1_LSRidgeObjFun}
	Q^R_{n,T}(\alpha,A,\Sigma) = T \log |\Sigma| + \sum_{t=1}^T \br{ y_t - A z_t }' \Sigma^{-1} \br{ y_t - A z_t } +  \lambda_a \sum_{i,j=1}^n (a_{ij}-b_{ij})^2  \; .
\end{align}
As $\lambda_a \rightarrow \infty$, we impose $A=B$. 
As $\lambda_a \rightarrow 0$, we ignore $B$ and infer $A$ from the data alone.
To render $(\alpha,A)$ jointly identified, I normalize $\|\alpha\|_2 = 1$ and, if $B=0$, I require the first non-zero element of $\alpha$ to be positive
-- for $B \neq 0$, the penalty distinguishes $(\alpha,A)$ from $(-\alpha,-A)$.\footnote{
	In terms of the implied VAR coefficient-matrices $\Pi_l = \alpha_l A$, the penalty is 
	$\lambda_a \|A-B\|_F^2 = \|\alpha\|_2^{-2} \, \lambda_a \sum_{l=1}^p \| \Pi_l - \alpha_l B \|_F^2$.
	Under $\|\alpha\|_2 = 1$, this is a Ridge-penalty with weight $\lambda_a$ that shrinks the VAR coefficients towards those of an NVAR with network $B$ and the same $\alpha$, 
	whose overall size $\br{ \sum_{l=1}^p \|\alpha_l B\|_F^2 }^{1/2} = \|B\|_F$ does not depend on $\alpha$.
	For $B=0$, it is the standard Ridge-penalty $\lambda_a \sum_{l=1}^p \|\Pi_l\|_F^2$ on the VAR coefficients.
	Under other normalizations, $\|\alpha\|_2$ varies with $\alpha$, and therefore the weight of the penalty, $\lambda_a \|\alpha\|_2^{-2}$, and the size of the target, $\|\alpha\|_2 \|B\|_F$.
	For example, for $B=0$ under $\|\alpha\|_1 = 1$, the penalty favors values of $\alpha$ with a large L2-norm, 
	so that $\hat\alpha$ is pulled towards concentrating all transmission at one lag, 
	as $\|\alpha\|_2 \leq \|\alpha\|_1$ with equality only if $\alpha$ has a single non-zero element.
}
The conditional estimator $\hat\alpha|(A,\Sigma)$ then minimizes $\alpha' M \alpha - 2 \alpha' c$ over the unit sphere, with $M = \sum_{t=1}^T X_t'\Sigma^{-1}X_t$ and $c = \sum_{t=1}^T X_t'\Sigma^{-1}y_t$.\footnote{
	It is given by $\hat\alpha|(A,\Sigma) = \br{ M - \mu I_p }^{-1} c$, 
	where $\mu \leq \lambda_{min}(M)$ is chosen such that $\|\hat\alpha\|_2 = 1$.
}
The joint minimizer of $Q^R_{n,T}(\alpha,A,\Sigma)$ is obtained by iterating on $\hat{\alpha}|(A,\Sigma)$, $\{\hat\sigma^2_i|(A,\alpha)\}_{i=1}^n$ and $\{\hat{a}_i|(\alpha,\Sigma)\}_{i=1}^n$ until convergence.
As $Q^R_{n,T}$ is not jointly convex in $(\alpha,A)$, the iteration may stop at a point that is not the joint minimizer, so I run it from several starting values of $\alpha$ and keep the solution with the lowest $Q^R_{n,T}$.
No domain restrictions on $A$ are required because any parameter value $(\alpha,A)$ can ex-post be rescaled to yield $a_{ij}\in [-1,1] \; \forall \; i,j$, so that $A$ can be interpreted as a network.




Under independent priors $a_{ij} \sim \text{Laplace}(b_{ij},\lambda_a^{-1})$,
the conditional posterior of $A$ still factorizes across rows but is no longer Normal.
Its mode $\hat A|(\alpha,\Sigma)$ -- the Lasso estimator \citep{Tibshirani1996} -- minimizes w.r.t. $A$ the objective function with a Lasso-/L1-penalty
\begin{align} \label{eq_NVARp1_LSLassoObjFun}
	Q^L_{n,T}(\alpha,A,\Sigma) = T \log |\Sigma| + \sum_{t=1}^T \br{ y_t - A z_t }' \Sigma^{-1} \br{ y_t - A z_t } + 2 \lambda_a \sum_{i,j=1}^n |a_{ij}-b_{ij}| \; .
\end{align}
The problem has no closed-form solution: $\hat a_i|(\alpha,\Sigma)$ minimizes $\|Y_{\cdot i} - Z a_i\|^2 + 2 \lambda_a \sigma_i^2 \sum_{j=1}^n |a_{ij}-b_{ij}|$.
In contrast to the Ridge-estimator above, $\hat A|(\alpha,\Sigma)$ sets some links exactly equal to their prior means $b_{ij}$.
Under $B=0$, it yields a sparse network.
In this case, I normalize $\|\alpha\|_1 = 1$ instead of $\|\alpha\|_2 = 1$, with the same sign convention as above.\footnote{
	In terms of the VAR coefficients, $2\lambda_a \sum_{i,j=1}^n |a_{ij}-b_{ij}| = \|\alpha\|_1^{-1} \, 2\lambda_a \sum_{l=1}^p \sum_{i,j=1}^n |(\Pi_l)_{ij} - \alpha_l b_{ij}|$.
	Under $\|\alpha\|_1 = 1$, this is a Lasso-penalty with weight $2\lambda_a$ that shrinks the VAR coefficients towards those of an NVAR with network $B$ and the same $\alpha$, 
	whose overall size $\sum_{l=1}^p \sum_{i,j=1}^n |\alpha_l b_{ij}| = \sum_{i,j=1}^n |b_{ij}|$ does not depend on $\alpha$, analogously to the Ridge case.
}
The conditional estimator of $\alpha$ then minimizes $\alpha' M \alpha - 2 \alpha' c$ over the L1 unit sphere, which amounts to comparing $3^p-1$ candidate solutions, one for each sign-pattern in $\alpha$.
The joint minimizer of $Q^L_{n,T}(\alpha,A,\Sigma)$ is again computed by iteration on conditional estimators.




I refer to the estimators under the Ridge- and Lasso-penalty as NVAR-R and NVAR-L, respectively.
I select $\lambda_a$ by minimizing the AIC or BIC of \citet[eqs. (2.15)--(2.16)]{ZouHastieTibshirani2007}, which trade off the fit against the degrees of freedom of the estimator, given by
the number of links with $\hat a_{ij} \neq b_{ij}$ for NVAR-L 
and 
the trace of $\hat A$ for NVAR-R, 
in addition to the $p-1$ free parameters in $\alpha$.
\cref{appsubsec_NVARIDINFERENCE_modelselection} defines these criteria and the variants I consider.


\section{Applications}
\label{sec_app}


% ...

I use the NVAR to estimate the bilateral links that rationalize output growth dynamics across US sectors and OECD countries.
Throughout, I use network data only to analyze my estimated network;
in the estimation itself, I set $B=0$.

\subsection{Output-Dynamics Across US Sectors}
\label{subsec_app_sectoral}

I take sectoral data from \citet{P009a}, where I update the data constructed in \citet{FoersterSarteWatson2011}.
It features monthly Industrial Production (IP) growth over January 1984 - December 2019 across 117 US mining, utilities and manufacturing sectors provided by the Federal Reserve Board
as well as 
yearly input-output tables provided by the Bureau of Economic Analysis (BEA).

\begin{figure}
	\begin{center}
		\figspaceBeforePlotArea
		\begin{subfigure}[b]{\plotSizeSingle\textwidth}
				\centering
				\includegraphics[width=1\textwidth, clip]{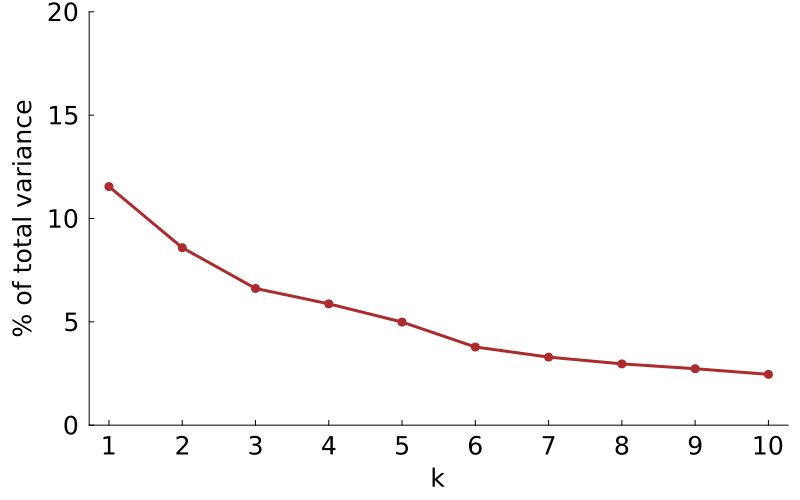}
		\end{subfigure}
		\figspaceAfterPlotArea
	\end{center}
	\caption{Screeplot of Sectoral IP Growth\figspaceBetweenCaptionAndNotes
	\scriptsize {\em Notes:} The figure shows the share of the total variance of sectoral IP growth (in \%) that is accounted for by the $k$-th largest eigenvalue $\lambda_k$ of its sample covariance matrix, $100 \, \lambda_k / \sum_{j=1}^n \lambda_j$, for $k=1,...,10$. The covariance matrix is computed for the $n=117$ demeaned series over February 1984 -- December 2014, the estimation sample of the forecasting exercise.}
	\label{plot_app_secIP_screeplot}

\end{figure}

\cref{plot_app_secIP_screeplot} shows the empirical screeplot of sectoral IP growth.
The absence of a clear separation of eigenvalues points to the presence of weak factors.

I conduct a forecasting exercise
to validate the NVAR-R and NVAR-L models and the different information criteria available for selecting the degree of shrinkage $\lambda_a$.
I estimate the models on all but the last 60 months of data, which I set apart to evaluate the forecasts.
I fit the models only once, for the first forecasting origin, and then re-use the estimated parameters to update the forecasts using the expanding window.
This results in $T \leq 370$ time periods and $nT \approx 43,000$ observations (depending on the lag lengths) available to estimate $n^2 = 13,689$ links.
I consider $p=1:4$ for both NVAR models, which further reduces the number of observations available.
For comparisons, I also estimate a DFM as well as a principal-components (PC) factor model (stated in the Appendix).
I consider $r=1:4$ factors for both and fit a VAR($p$) with $p=1:4$ lags to forecast the factors and, in turn, the observables.
In addition to the sectoral series, I also forecast aggregate IP growth, constructed as the output-weighted average of sectoral IP growth,\footnote{
	I use the Federal Reserve's IP weights of December 2014, the first forecasting origin and the end of the estimation sample.
} for which I also consider ARMA($p,q$) processes with $p=0:6$ and $q=0:4$.

\todo{discuss intuition why useful for forecasting + forecasting-contribution; see latex-comment here}

\begin{figure}[t]
	\begin{center}
		\figspaceBeforePlotArea
		\begin{subfigure}[b]{\plotSizeDouble\textwidth}
			\subcaption*{\scriptsize{Cross-Section}}
				\centering
				\includegraphics[width=1\textwidth, clip]{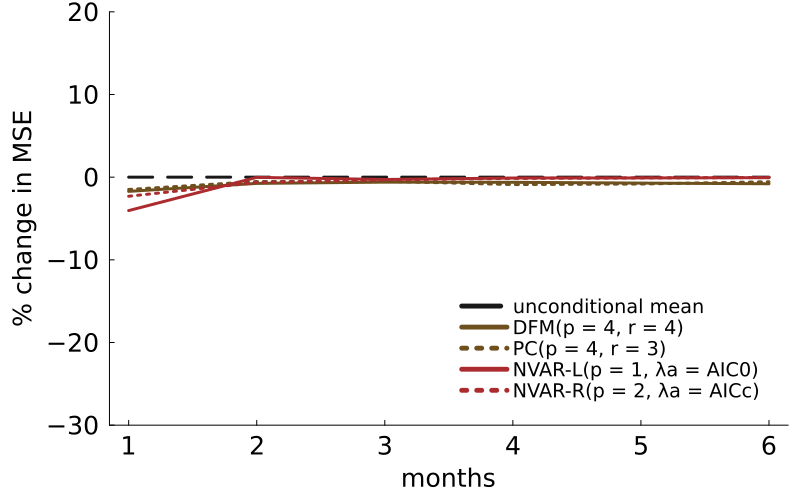}
		\end{subfigure}
		\begin{subfigure}[b]{\plotSizeDouble\textwidth}
			\subcaption*{\scriptsize{Aggregate}}
				\centering
				\includegraphics[width=1\textwidth, clip]{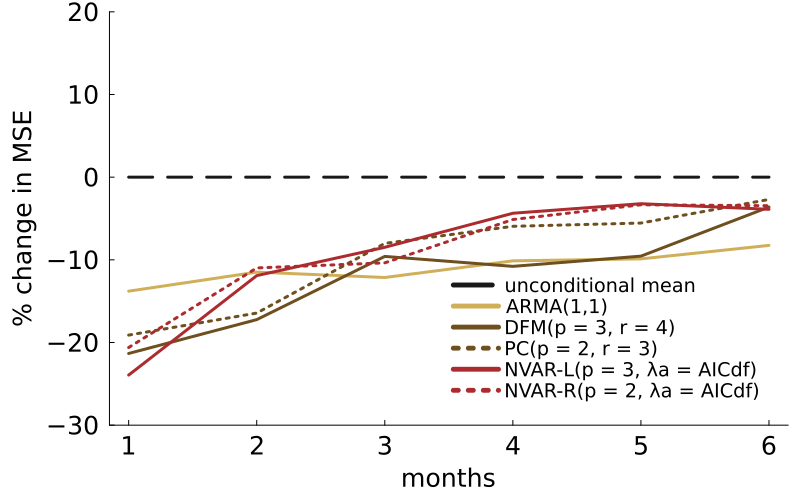}
		\end{subfigure}
		\figspaceAfterPlotArea
	\end{center}
	\caption{Forecasting Sectoral \& Aggregate IP Growth\figspaceBetweenCaptionAndNotes
	\scriptsize {\em Notes:} The figure shows the change in the MSE of each model's forecasts relative to the MSE of the unconditional-mean forecast (dashed line) at horizons of 1 to 6 months. 
	The left panel refers to the $n=117$ sectoral series, with MSEs averaged across sectors. The right panel refers to aggregate IP growth. 
	For each model, the figure shows the specification with the lowest MSE at the first horizon, indicated in the legend by the lag length $p$, the number of factors $r$ and the criterion that selects $\lambda_a$.}
	\label{plot_app_secIP_forc}

\end{figure}

\cref{plot_app_secIP_forc} shows the results.
The y-axis in both plots shows the average Mean Squared Error (MSE) across forecasting origins relative to an unconditional-mean forecast.
The left plot considers forecasts of the sectoral series and shows the average MSE across sectors,
while the right plot shows the MSE when forecasting aggregate IP growth.
For each model -- NVAR-R, NVAR-L, DFM and PC --, the plots show the best-performing model specification, defined as the one that minimizes the (average) MSE at the first horizon.
Sectoral IP growth seems to be forecastable only at the first horizon, at which NVAR-L reduces the MSE relative to the unconditional mean by about 4\%,
while the other three models reduce it by 1.5--2.3\%.
The models lead to larger forecasting gains for aggregate IP growth.
Again NVAR-L outperforms all other models at the first horizon, leading to a MSE reduction of 24\%, while this number is 19--21\% for NVAR-R, DFM and PC and 14\% for the best-performing ARMA process.
At longer horizons, the NVAR models lose this advantage:
the DFM beats the better of the two NVAR models by 5--6 pp at horizons 2, 4 and 5, and the ARMA process does so by 4--7 pp at horizons 4 to 6.

\citet{LongPlosser1983} derive an NVAR($1,1$) process for sectoral output and prices in an RBC production economy with a one-period delay in input-output conversion, which translates into an NVAR($1,1$) for output growth and inflation when coupled with a difference-stationary sectoral productivity process.
In \citet{P009a}, I extend this to an NVAR($p,1$) by assuming that inputs purchased in the past $p$ periods are imperfectly substitutable in production.
In this structural model,
the $A$ that drives sectoral dynamics is the production network of the US economy.

\begin{table}
	\caption{Sectoral Output Dynamics: Estimated Links \& the Input-Output Network}
	\label{tab_app_secIP_links_secforc}
	\centering
	\footnotesize
	\setlength{\tabcolsep}{3pt}
	\begin{tabular}{L{1.4cm}C{1.55cm}C{1.55cm}C{1.55cm}C{1.55cm}C{1.55cm}C{1.55cm}C{1.55cm}C{1.55cm}}
		\hline \hline \tabspaceAfterRule
		& \multicolumn{4}{C{6.7cm}}{Regressions of $\hat a_{ij}$ on $a_{ij}^{IO}$} & \multicolumn{4}{C{6.7cm}}{Equivalent Regressions with Binarized Links} \tabspaceAfterHeaderRow
		\cmidrule(lr){2-5} \cmidrule(lr){6-9}
		& \multicolumn{2}{C{3.2cm}}{Optimal-Forecast Model} & \multicolumn{2}{C{3.2cm}}{$\lambda_a$ Halved} & \multicolumn{2}{C{3.2cm}}{Optimal-Forecast Model} & \multicolumn{2}{C{3.2cm}}{$\lambda_a$ Halved} \tabspaceAfterHeaderRow
		& \multicolumn{2}{c}{\scriptsize AIC0, $p=1$} & \multicolumn{2}{c}{\scriptsize $\lambda_a=23$, $p=1$} & \multicolumn{2}{c}{\scriptsize AIC0, $p=1$} & \multicolumn{2}{c}{\scriptsize $\lambda_a=23$, $p=1$} \tabspaceAfterHeaderRow
		\cmidrule(lr){2-3} \cmidrule(lr){4-5} \cmidrule(lr){6-7} \cmidrule(lr){8-9}
		Links & all & $\hat{a}_{ij}\neq 0$ & all & $\hat{a}_{ij}\neq 0$ & all & $\hat{a}_{ij}\neq 0$ & all & $\hat{a}_{ij}\neq 0$ \tabspaceAfterHeaderRow \cline{1-9}
		\tabspaceAfterRule
		Constant & 0.002\rlap{$^{***}$} & 0.018\rlap{$^{***}$} & 0.004\rlap{$^{***}$} & 0.013\rlap{$^{***}$} & 0.036\rlap{$^{***}$} & 0.329\rlap{$^{***}$} & 0.050\rlap{$^{***}$} & 0.183\rlap{$^{***}$} \tabspaceAfterBodyRow
		 & (0.000) & (0.001) & (0.000) & (0.001) & (0.003) & (0.025) & (0.005) & (0.017) \tabspaceAfterBodyRow
		IO link & 0.022\rlap{$^{***}$} & 0.146\rlap{$^{**}$} & 0.031\rlap{$^{***}$} & 0.125\rlap{$^{**}$} & 0.053\rlap{$^{***}$} & 0.309\rlap{$^{***}$} & 0.099\rlap{$^{***}$} & 0.333\rlap{$^{***}$} \tabspaceAfterBodyRow
		 & (0.008) & (0.076) & (0.014) & (0.066) & (0.012) & (0.070) & (0.017) & (0.053) \tabspaceAfterHeaderRow \cline{1-9}
		\tabspaceAfterRule
		$N$ & 13572 & 1527 & 13572 & 3733 & 13572 & 1527 & 13572 & 3733 \tabspaceAfterBodyRow
		$R^2$ & 0.001 & 0.005 & 0.000 & 0.002 & 0.002 & 0.009 & 0.002 & 0.008 \tabspaceAfterBodyRow
		\tabspaceAfterRule
		\bottomrule
		\multicolumn{9}{L{15.4cm}}{\scriptsize {\em Notes:}
		The table reports OLS regressions of the off-diagonal links of the NVAR-L estimated for sectoral IP growth on a constant and the corresponding links of the input-output network.
		Columns 1--4 use the links themselves, $\hat a_{ij}$ and $a^{IO}_{ij}$.
		Columns 5--8 use binarized links, $\hat b_{ij} = \text{sign}(\hat a_{ij}) \one{|\hat a_{ij}| \geq 0.01}$ and $\one{a^{IO}_{ij} \geq 0.01}$.
		In all columns, $\hat A$ is rescaled such that $\max_{ij}|\hat a_{ij}| = 0.99$ (before binarizing).
		Columns 1--2 and 5--6 refer to the NVAR-L that is ex-post optimal for forecasting sectoral dynamics.
		Columns 3--4 and 7--8 refer to an NVAR-L with the same $p$ and with $\lambda_a$ cut in half. 
		Within each pair of columns, the left regression uses all links, the right one only the links with $|\hat a_{ij}| \geq 0.01$, for which $\hat b_{ij} = \pm 1$.
		The parentheses show heteroskedasticity-robust (HC1) standard errors.
		$^{***}$, $^{**}$ and $^{*}$ denote significance at the 5\%, 10\% and 15\% level, respectively, based on two-sided $t$-tests with these standard errors and $N-2$ degrees of freedom.
		}\\
	\end{tabular}
	\vspace*{-15pt}
\end{table}

\cref{tab_app_secIP_links_secforc} compares the off-diagonal links estimated by the NVAR-L to rationalize sectoral IP dynamics to those from the empirical input-output table from 1997, the year used in \citetwo{FoersterSarteWatson2011}{P009a}.
The first four columns refer to the links as they are, while the last columns refer to binarized links.
In each of those two blocks, 
the first two columns consider the links estimated by the model that optimizes sectoral forecasts, as depicted in the left panel of \cref{plot_app_secIP_forc}, once using all links, once restricting attention to non-zero estimated links,\footnote{
	\cref{tab_app_secIP_links_aggforc} confirm similar findings departing from the NVAR-L model that optimizes aggregate forecasts.
}
while the remaining two columns reduce $\lambda_a$ to half of the value that optimizes forecasts, which leads to a denser network than is optimal for forecasting.
Across all these specifications,
the estimated links exhibit a statistically significant, positive relationship to the empirical production network, though the relationship seems rather weak, as judged by coefficients' values and the $R^2$.
Cutting $\lambda_a$ in half tends to increase the coefficients.
Restricting attention to non-zero estimated links increases $R^2$ by a factor of four to five, though it leaves it at extremely low levels.

\todo{state the conclusion here: the NVAR-estimation gives sensible links; the lagged IOC model of LP and P009a indeed fits well}

\subsection{Output-Dynamics Across Countries}
\label{subsec_app_crosscountry}

Next, I investigate monthly IP growth dynamics across OECD-member countries, -applicants and -partners over January 2001 - December 2019.\footnote{
	As of August 2024, this includes 45 countries. On top of 34 OECD members, there are 8 applicants (Argentina, Brazil, Bulgaria, Croatia, Indonesia, Peru, Romania and Thailand) and 3 partners (China, India, South Africa).
}
I obtain the seasonally adjusted series in levels from the IMF's IFS database and compute month-on-month growth rates as log-differences.
Also, I delete countries with missings, 
which yields a dataset with $n=34$ observations.
For this shorter dataset, I set 36 months apart for forecasting evaluation.
This then results in $T \leq 190$ and $nT \approx 6450$ observations (depending on the lag lengths) available to estimate $n^2 = 1156$ links.

\begin{figure}
	\begin{center}
		\figspaceBeforePlotArea
		\begin{subfigure}[b]{\plotSizeDouble\textwidth}
			\subcaption*{\scriptsize{Screeplot}}
				\centering
				\includegraphics[width=1\textwidth, clip]{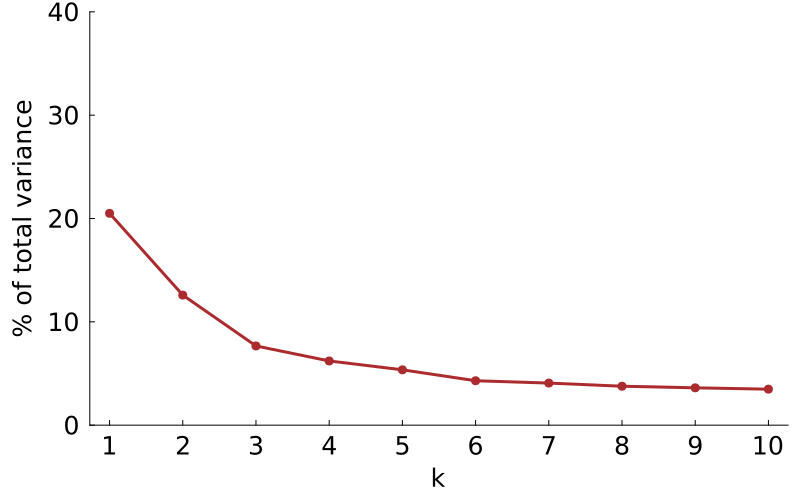}
		\end{subfigure}
		\begin{subfigure}[b]{\plotSizeDouble\textwidth}
			\subcaption*{\scriptsize{Cross-Sectional Forecasts}}
				\centering
				\includegraphics[width=1\textwidth, clip]{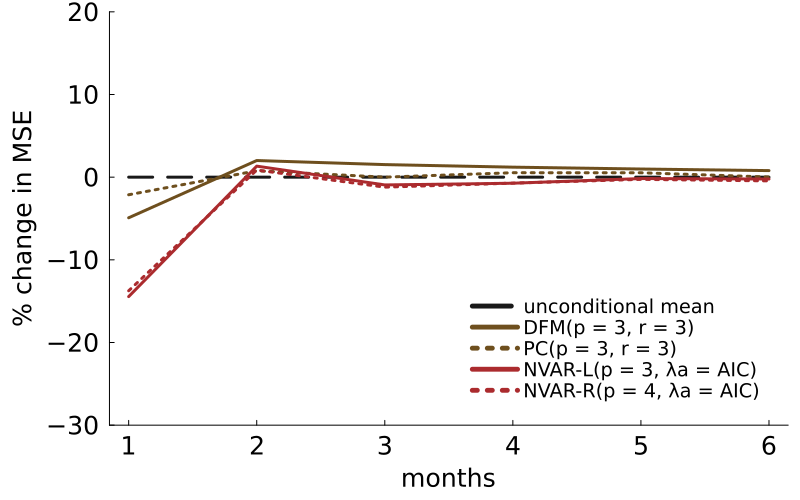}
		\end{subfigure}
		\figspaceAfterPlotArea
	\end{center}
	\caption{Cross-Country IP Growth: Screeplot and Forecasts\figspaceBetweenCaptionAndNotes
	\scriptsize {\em Notes:} The left panel shows the share of the total variance of IP growth across countries (in \%) that is accounted for by the $k$-th largest eigenvalue $\lambda_k$ of its sample covariance matrix, $100 \, \lambda_k / \sum_{j=1}^n \lambda_j$, for $k=1,...,10$. The covariance matrix is computed for the $n=34$ demeaned series over February 2001 -- December 2016, the estimation sample of the forecasting exercise.
	The right panel shows the change in the MSE of each model's forecasts relative to the MSE of the unconditional-mean forecast (dashed line) at horizons of 1 to 6 months, with MSEs averaged across countries.
	For each model, it shows the specification with the lowest MSE at the first horizon, indicated in the legend by the lag length $p$, the number of factors $r$ and the criterion that selects $\lambda_a$.}
	\label{plot_app_cIP_screeplot_forc}

\end{figure}

The left panel of \cref{plot_app_cIP_screeplot_forc} shows the screeplot.
As for sectoral data, it again points to weak factors.
Repeating the forecasting exercise from above,
the right panel shows the models' forecasting performance as evidenced by the average MSE across countries and forecasting origins.
Again the series seems to be forecastable only one month ahead.
Here, NVAR-L and NVAR-R reduce the first-horizon MSE by 14.5\% and 13.8\%, respectively, compared to 4.9\% for the DFM and 2.1\% for PC.

\cref{tab_app_cIP_links} regresses the links estimated by the NVAR-L based on cross-country IP growth dynamics on a few dyadic cross-country variables: 
$i$'s imports from $j$ as a share of its GDP, 
the Foreign Direct Investments (FDI) from $j$ to $i$ relative to the latter's GDP, 
the volatility of the exchange rate between currencies of country $i$ and $j$, 
and a binary link that indicates whether the exchange rate volatility is below 1\% (\myquote{peg-dummy}).
As in \cref{tab_app_secIP_links_secforc}, the columns distinguish regression specifications that use (non-)binarized and/or non-zero links and consider the optimal-forecast model vs a half-$\lambda_a$ variant.
In most of these specifications, 
the estimated network shows a statistically significant, positive relation to exchange rate volatility.
The non-binarized links also show a statistically significant, positive relation to import shares.
As in \cref{tab_app_secIP_links_secforc}, the $R^2$ is generally low, though it increases when restricting attention to non-zero estimated links.
The optimal-forecast model already features a very low $\lambda_a = 5.8$.
Cutting it in half does not alter the non-binarized-link regressions much, while it deteriorates the fit of the regressions that use binarized links.

\begin{table}
	\caption{Cross-Country Output Dynamics: Estimated \& Empirical Links}
	\label{tab_app_cIP_links}
	\centering
	\footnotesize
	\setlength{\tabcolsep}{3pt}
	\begin{tabular}{L{1.6cm}C{1.55cm}C{1.55cm}C{1.55cm}C{1.55cm}C{1.55cm}C{1.55cm}C{1.55cm}C{1.55cm}}
		\hline \hline \tabspaceAfterRule
		& \multicolumn{4}{C{6.7cm}}{Regressions of $\hat a_{ij}$ on Empirical Links} & \multicolumn{4}{C{6.7cm}}{Equivalent Regressions with Binarized Links} \tabspaceAfterHeaderRow
		\cmidrule(lr){2-5} \cmidrule(lr){6-9}
		& \multicolumn{2}{C{3.2cm}}{Optimal-Forecast Model} & \multicolumn{2}{C{3.2cm}}{$\lambda_a$ Halved} & \multicolumn{2}{C{3.2cm}}{Optimal-Forecast Model} & \multicolumn{2}{C{3.2cm}}{$\lambda_a$ Halved} \tabspaceAfterHeaderRow
		& \multicolumn{2}{c}{\scriptsize AIC, $p=3$} & \multicolumn{2}{c}{\scriptsize $\lambda_a=2$, $p=3$} & \multicolumn{2}{c}{\scriptsize AIC, $p=3$} & \multicolumn{2}{c}{\scriptsize $\lambda_a=2$, $p=3$} \tabspaceAfterHeaderRow
		\cmidrule(lr){2-3} \cmidrule(lr){4-5} \cmidrule(lr){6-7} \cmidrule(lr){8-9}
		Links & all & $\hat{a}_{ij}\neq 0$ & all & $\hat{a}_{ij}\neq 0$ & all & $\hat{a}_{ij}\neq 0$ & all & $\hat{a}_{ij}\neq 0$ \tabspaceAfterHeaderRow \cline{1-9}
		\tabspaceAfterRule
		Constant & 0.017\rlap{$^{***}$} & 0.037\rlap{$^{***}$} & 0.013\rlap{$^{***}$} & 0.021\rlap{$^{***}$} & 0.178\rlap{$^{***}$} & 0.344\rlap{$^{***}$} & 0.148\rlap{$^{***}$} & 0.219\rlap{$^{***}$} \tabspaceAfterBodyRow
		 & (0.004) & (0.008) & (0.005) & (0.007) & (0.032) & (0.062) & (0.037) & (0.056) \tabspaceAfterBodyRow
		IM-Share & 0.284\rlap{$^{**}$} & 0.700\rlap{$^{***}$} & 0.410\rlap{$^{***}$} & 0.699\rlap{$^{***}$} & $-$0.034 & 0.022 & 0.030 & 0.064 \tabspaceAfterBodyRow
		 & (0.146) & (0.279) & (0.160) & (0.244) & (0.052) & (0.110) & (0.063) & (0.091) \tabspaceAfterBodyRow
		FDI & $-$0.006 & 0.002 & 0.210 & 0.203 & 0.116 & 0.221 & 0.048 & 0.044 \tabspaceAfterBodyRow
		 & (0.036) & (0.079) & (0.147) & (0.147) & (0.118) & (0.203) & (0.150) & (0.190) \tabspaceAfterBodyRow
		FX vol. & 0.135\rlap{$^{***}$} & 0.168\rlap{$^{***}$} & 0.123\rlap{$^{***}$} & 0.139\rlap{$^{***}$} & 0.119\rlap{$^{***}$} & 0.170\rlap{$^{***}$} & 0.074 & 0.081 \tabspaceAfterBodyRow
		 & (0.053) & (0.078) & (0.055) & (0.071) & (0.048) & (0.086) & (0.057) & (0.080) \tabspaceAfterBodyRow
		Peg & $-$0.005 & $-$0.015 & $-$0.004 & $-$0.009 & $-$0.050 & $-$0.128 & $-$0.004 & $-$0.028 \tabspaceAfterBodyRow
		 & (0.007) & (0.013) & (0.008) & (0.011) & (0.054) & (0.101) & (0.063) & (0.088) \tabspaceAfterHeaderRow \cline{1-9}
		\tabspaceAfterRule
		$N$ & 1122 & 590 & 1122 & 792 & 1122 & 590 & 1122 & 792 \tabspaceAfterBodyRow
		$R^2$ & 0.011 & 0.024 & 0.016 & 0.023 & 0.010 & 0.016 & 0.002 & 0.002 \tabspaceAfterBodyRow
		\tabspaceAfterRule
		\bottomrule
		\multicolumn{9}{L{15.4cm}}{\scriptsize {\em Notes:}
		The table reports OLS regressions of the off-diagonal links of the NVAR-L estimated for cross-country IP growth on a constant and the corresponding links of four networks:
		$i$'s imports from $j$ relative to $i$'s GDP (IM-Share),
		FDI from $j$ to $i$ relative to $i$'s GDP (FDI),
		the volatility of their bilateral exchange rate (FX vol.),
		and a dummy indicating whether this volatility is below 1\% (Peg).
		Columns 1--4 use the links themselves.
		Columns 5--8 use binarized links: $\hat b_{ij} = \text{sign}(\hat a_{ij}) \one{|\hat a_{ij}| \geq 0.01}$, and each network link is replaced by its sign if it is at least 0.01 in absolute value and by zero otherwise, except that FX vol.\ is replaced by $\one{\text{FX vol.} \geq 0.05}$.
		In all columns, $\hat A$ is rescaled such that $\max_{ij}|\hat a_{ij}| = 0.99$ (before binarizing).
		Columns 1--2 and 5--6 refer to the NVAR-L that is ex-post optimal for forecasting cross-country dynamics.
		Columns 3--4 and 7--8 refer to an NVAR-L with the same $p$ and $\lambda_a$ cut in half.
		Within each pair of columns, the left regression uses all links, the right one only the links with $|\hat a_{ij}| \geq 0.01$, for which $\hat b_{ij} = \pm 1$.
		The parentheses show heteroskedasticity-robust (HC1) standard errors.
		$^{***}$, $^{**}$ and $^{*}$ denote significance at the 5\%, 10\% and 15\% level, respectively, based on two-sided $t$-tests with these standard errors and $N-5$ degrees of freedom.
		}\\
	\end{tabular}
	\vspace*{-15pt}
\end{table}

\todo{state the conclusion here: talk about global BCs; see snippets}


\section{Conclusion}
\label{sec_conclusion}

In this paper, I rationalize the strength and type of factors behind cross-sectional processes by assuming that dynamics are generated by innovation transmission along bilateral links among cross-sectional units.
Under lagged transmissions, I show how we can estimate factors regardless of their strength by estimating the links relevant for dynamics.

More work is needed to explore the extent to which the NVAR can improve upon the performance of alternative dimensionality-reduction techniques. Its application to very high-dimensional processes would benefit from refinements of the crude shrinkage priors that I consider in this paper.


\begin{spacing}{1.0}
	\bibliography{P009b}

\begin{thebibliography}{73}
\newcommand{\enquote}[1]{``#1''}
\expandafter\ifx\csname natexlab\endcsname\relax\def\natexlab#1{#1}\fi

\bibitem[\protect\citeauthoryear{Ahrens and Bhattacharjee}{Ahrens and
  Bhattacharjee}{2015}]{AhrensBhattacharjee2015}
\textsc{Ahrens, A. and A.~Bhattacharjee} (2015): \enquote{Two-{Step} {Lasso}
  {Estimation} of the {Spatial} {Weights} {Matrix},} \emph{Econometrics}, 3,
  128--155.

\bibitem[\protect\citeauthoryear{Anatolyev and Mikusheva}{Anatolyev and
  Mikusheva}{2022}]{AnatolyevMikusheva2022}
\textsc{Anatolyev, S. and A.~Mikusheva} (2022): \enquote{Factor models with
  many assets: {Strong} factors, weak factors, and the two-pass procedure,}
  \emph{Journal of Econometrics}, 229, 103--126.

\bibitem[\protect\citeauthoryear{Anderson and Rubin}{Anderson and
  Rubin}{1956}]{AndersonRubin1956}
\textsc{Anderson, T.~W. and H.~Rubin} (1956): \enquote{Statistical {Inference}
  in {Factor} {Analysis},} in \emph{Proceedings of the {Third} {Berkeley}
  {Symposium} on {Mathematical} {Statistics} and {Probability}}, ed. by
  J.~Neyman, Berkeley: University of California Press, vol.~5, 111--150.

\bibitem[\protect\citeauthoryear{Ando and Bai}{Ando and
  Bai}{2017}]{AndoBai2017}
\textsc{Ando, T. and J.~Bai} (2017): \enquote{Clustering {Huge} {Number} of
  {Financial} {Time} {Series}: {A} {Panel} {Data} {Approach} {With}
  {High}-{Dimensional} {Predictors} and {Factor} {Structures},} \emph{Journal
  of the American Statistical Association}, 112, 1182--1198.

\bibitem[\protect\citeauthoryear{Bai and Ng}{Bai and Ng}{2002}]{BaiNg2002}
\textsc{Bai, J. and S.~Ng} (2002): \enquote{Determining the {Number} of
  {Factors} in {Approximate} {Factor} {Models},} \emph{Econometrica}, 70,
  191--221.

\bibitem[\protect\citeauthoryear{Bai and Ng}{Bai and Ng}{2023}]{BaiNg2023}
---\hspace{-.1pt}---\hspace{-.1pt}--- (2023): \enquote{Approximate factor
  models with weaker loadings,} \emph{Journal of Econometrics}, 235,
  1893--1916.

\bibitem[\protect\citeauthoryear{Bailey, Kapetanios, and Pesaran}{Bailey
  et~al.}{2021}]{BaileyEtAl2021}
\textsc{Bailey, N., G.~Kapetanios, and M.~H. Pesaran} (2021):
  \enquote{Measurement of factor strength: {Theory} and practice,}
  \emph{Journal of Applied Econometrics}, 36, 587--613.

\bibitem[\protect\citeauthoryear{Barigozzi and Brownlees}{Barigozzi and
  Brownlees}{2019}]{BarigozziBrownlees2018}
\textsc{Barigozzi, M. and C.~Brownlees} (2019): \enquote{{NETS}: {Network}
  {Estimation} for {Time} {Series},} \emph{Journal of Applied Econometrics},
  34, 347--364.

\bibitem[\protect\citeauthoryear{Barigozzi, Cavaliere, and Moramarco}{Barigozzi
  et~al.}{2025}]{BarigozziCavaliereMoramarco2025}
\textsc{Barigozzi, M., G.~Cavaliere, and G.~Moramarco} (2025): \enquote{Factor
  {Network} {Autoregressions},} \emph{Journal of Business \& Economic
  Statistics}, 1--14.

\bibitem[\protect\citeauthoryear{Basak and Rudelson}{Basak and
  Rudelson}{2021}]{BasakRudelson2021}
\textsc{Basak, A. and M.~Rudelson} (2021): \enquote{Sharp transition of the
  invertibility of the adjacency matrices of sparse random graphs,}
  \emph{Probability Theory and Related Fields}, 180, 233--308.

\bibitem[\protect\citeauthoryear{Bańbura and Modugno}{Bańbura and
  Modugno}{2014}]{BanburaModugno2014}
\textsc{Bańbura, M. and M.~Modugno} (2014): \enquote{Maximum {Likelihood}
  {Estimation} of {Factor} {Models} on {Datasets} with {Arbitrary} {Pattern} of
  {Missing} {Data},} \emph{Journal of Applied Econometrics}, 29, 133--160.

\bibitem[\protect\citeauthoryear{Box and Tiao}{Box and
  Tiao}{1977}]{BoxTiao1977}
\textsc{Box, G. E.~P. and G.~C. Tiao} (1977): \enquote{A canonical analysis of
  multiple time series,} \emph{Biometrika}, 64, 355--365.

\bibitem[\protect\citeauthoryear{Bramoullé, Djebbari, and Fortin}{Bramoullé
  et~al.}{2009}]{BramoulleDjebbariFortin2009}
\textsc{Bramoullé, Y., H.~Djebbari, and B.~Fortin} (2009):
  \enquote{Identification of peer effects through social networks,}
  \emph{Journal of Econometrics}, 150, 41--55.

\bibitem[\protect\citeauthoryear{Businger and Golub}{Businger and
  Golub}{1965}]{BusingerGolub1965}
\textsc{Businger, P. and G.~H. Golub} (1965): \enquote{Linear least squares
  solutions by householder transformations,} \emph{Numerische Mathematik}, 7,
  269--276.

\bibitem[\protect\citeauthoryear{Cai, Ma, and Wu}{Cai
  et~al.}{2013}]{CaiEtAl2013}
\textsc{Cai, T.~T., Z.~Ma, and Y.~Wu} (2013): \enquote{Sparse {PCA}: {Optimal}
  rates and adaptive estimation,} \emph{The Annals of Statistics}, 41,
  3074--3110.

\bibitem[\protect\citeauthoryear{Carvalho, Chang, Lucas, Nevins, Wang, and
  West}{Carvalho et~al.}{2008}]{CarvalhoEtAl2008}
\textsc{Carvalho, C.~M., J.~Chang, J.~E. Lucas, J.~R. Nevins, Q.~Wang, and
  M.~West} (2008): \enquote{High-{Dimensional} {Sparse} {Factor} {Modeling}:
  {Applications} in {Gene} {Expression} {Genomics},} \emph{Journal of the
  American Statistical Association}, 103, 1438--1456.

\bibitem[\protect\citeauthoryear{Cesa-Bianchi and Ferrero}{Cesa-Bianchi and
  Ferrero}{2021}]{CesaBianchi-Ferrero2021}
\textsc{Cesa-Bianchi, A. and A.~Ferrero} (2021): \enquote{The transmission of
  {Keynesian} supply shocks,} \emph{Manuscript, Bank of England}.

\bibitem[\protect\citeauthoryear{Chamberlain and Rothschild}{Chamberlain and
  Rothschild}{1983}]{ChamberlainRothschild1983}
\textsc{Chamberlain, G. and M.~Rothschild} (1983): \enquote{Arbitrage, {Factor}
  {Structure}, and {Mean}-{Variance} {Analysis} on {Large} {Asset} {Markets},}
  \emph{Econometrica}, 51, 1281--1304.

\bibitem[\protect\citeauthoryear{Chudik and Pesaran}{Chudik and
  Pesaran}{2011}]{ChudikPesaran2011}
\textsc{Chudik, A. and M.~H. Pesaran} (2011): \enquote{Infinite-dimensional
  {VARs} and factor models,} \emph{Journal of Econometrics}, 163, 4--22.

\bibitem[\protect\citeauthoryear{Chudik and Pesaran}{Chudik and
  Pesaran}{2013}]{PesaranChudik2010}
---\hspace{-.1pt}---\hspace{-.1pt}--- (2013): \enquote{Econometric analysis of
  high dimensional {VARs} featuring a dominant unit,} \emph{Econometric
  Reviews}, 32, 592--649.

\bibitem[\protect\citeauthoryear{Chudik, Pesaran, and Tosetti}{Chudik
  et~al.}{2011}]{ChudikEtAl2011}
\textsc{Chudik, A., M.~H. Pesaran, and E.~Tosetti} (2011): \enquote{Weak and
  strong cross-section dependence and estimation of large panels,} \emph{The
  Econometrics Journal}, 14, C45--C90.

\bibitem[\protect\citeauthoryear{De~Mol, Giannone, and Reichlin}{De~Mol
  et~al.}{2008}]{DeMolEtAl2008}
\textsc{De~Mol, C., D.~Giannone, and L.~Reichlin} (2008): \enquote{Forecasting
  using a large number of predictors: {Is} {Bayesian} shrinkage a valid
  alternative to principal components?} \emph{Journal of Econometrics}, 146,
  318--328.

\bibitem[\protect\citeauthoryear{de~Paula, Rasul, and Souza}{de~Paula
  et~al.}{2025}]{DePaula-Rasul-Souza2024}
\textsc{de~Paula, A., I.~Rasul, and P.~C.~L. Souza} (2025):
  \enquote{Identifying {Network} {Ties} from {Panel} {Data}: {Theory} and an
  {Application} to {Tax} {Competition},} \emph{Review of Economic Studies}, 92,
  2691--2729.

\bibitem[\protect\citeauthoryear{Efron, Hastie, Johnstone, and
  Tibshirani}{Efron et~al.}{2004}]{EfronEtAl2004}
\textsc{Efron, B., T.~Hastie, I.~Johnstone, and R.~Tibshirani} (2004):
  \enquote{Least angle regression,} \emph{The Annals of Statistics}, 32,
  407--499.

\bibitem[\protect\citeauthoryear{Elhorst}{Elhorst}{2012}]{Elhorst2012}
\textsc{Elhorst, J.~P.} (2012): \enquote{Dynamic spatial panels: models,
  methods, and inferences,} \emph{Journal of Geographical Systems}, 14, 5--28.

\bibitem[\protect\citeauthoryear{Foerster, Sarte, and Watson}{Foerster
  et~al.}{2011}]{FoersterSarteWatson2011}
\textsc{Foerster, A.~T., P.-D.~G. Sarte, and M.~W. Watson} (2011):
  \enquote{Sectoral versus {Aggregate} {Shocks}: {A} {Structural} {Factor}
  {Analysis} of {Industrial} {Production},} \emph{Journal of Political
  Economy}, 119, 1--38.

\bibitem[\protect\citeauthoryear{Forni and Lippi}{Forni and
  Lippi}{2001}]{ForniLippi2001}
\textsc{Forni, M. and M.~Lippi} (2001): \enquote{The {Generalized} {Dynamic}
  {Factor} {Model}: {Representation} {Theory},} \emph{Econometric Theory}, 17,
  1113--1141.

\bibitem[\protect\citeauthoryear{Freyaldenhoven}{Freyaldenhoven}{2022}]{Freyaldenhoven2022}
\textsc{Freyaldenhoven, S.} (2022): \enquote{Factor models with local factors
  — {Determining} the number of relevant factors,} \emph{Journal of
  Econometrics}, 229, 80--102.

\bibitem[\protect\citeauthoryear{Freyaldenhoven}{Freyaldenhoven}{2026}]{Freyaldenhoven2026}
---\hspace{-.1pt}---\hspace{-.1pt}--- (2026): \enquote{Identification through
  sparsity in factor models: {The} l1-rotation criterion,} \emph{Quantitative
  Economics}, 17, 461--496.

\bibitem[\protect\citeauthoryear{Friedman, Hastie, and Tibshirani}{Friedman
  et~al.}{2010}]{FriedmanEtAl2010}
\textsc{Friedman, J., T.~Hastie, and R.~Tibshirani} (2010):
  \enquote{Regularization {Paths} for {Generalized} {Linear} {Models} via
  {Coordinate} {Descent},} \emph{Journal of Statistical Software}, 33, 1--22.

\bibitem[\protect\citeauthoryear{Geweke}{Geweke}{1984}]{Geweke1984}
\textsc{Geweke, J.} (1984): \enquote{Inference and causality in economic time
  series models,} in \emph{Handbook of {Econometrics}}, ed. by Z.~Griliches and
  M.~D. Intriligator, Elsevier, vol.~2, 1101--1144.

\bibitem[\protect\citeauthoryear{Geweke and Zhou}{Geweke and
  Zhou}{1996}]{GewekeZhou1996}
\textsc{Geweke, J. and G.~Zhou} (1996): \enquote{Measuring the {Pricing}
  {Error} of the {Arbitrage} {Pricing} {Theory},} \emph{Review of Financial
  Studies}, 9, 557--587.

\bibitem[\protect\citeauthoryear{Goreinov, Tyrtyshnikov, and
  Zamarashkin}{Goreinov et~al.}{1997}]{GoreinovEtAl1997}
\textsc{Goreinov, S., E.~Tyrtyshnikov, and N.~Zamarashkin} (1997): \enquote{A
  theory of pseudoskeleton approximations,} \emph{Linear Algebra and its
  Applications}, 261, 1--21.

\bibitem[\protect\citeauthoryear{Gu and Eisenstat}{Gu and
  Eisenstat}{1996}]{GuEisenstat1996}
\textsc{Gu, M. and S.~C. Eisenstat} (1996): \enquote{Efficient {Algorithms} for
  {Computing} a {Strong} {Rank}-{Revealing} {QR} {Factorization},} \emph{SIAM
  Journal on Scientific Computing}, 17, 848--869.

\bibitem[\protect\citeauthoryear{Hastie, Tibshirani, and Wainwright}{Hastie
  et~al.}{2015}]{HastieTibshiraniWainwright2015}
\textsc{Hastie, T., R.~Tibshirani, and M.~Wainwright} (2015): \emph{Statistical
  {Learning} with {Sparsity}: {The} {Lasso} and {Generalizations}}, no. 143 in
  Monographs on {Statistics} and {Applied} {Probability}, Boca Raton: CRC
  Press.

\bibitem[\protect\citeauthoryear{Horn and Johnson}{Horn and
  Johnson}{2013}]{HornJohnson1985}
\textsc{Horn, R.~A. and C.~R. Johnson} (2013): \emph{Matrix {Analysis}},
  Cambridge: Cambridge University Press, 2 ed.

\bibitem[\protect\citeauthoryear{Horvath}{Horvath}{1998}]{Horvath1998}
\textsc{Horvath, M.} (1998): \enquote{Cyclicality and {Sectoral} {Linkages}:
  {Aggregate} {Fluctuations} from {Independent} {Sectoral} {Shocks},}
  \emph{Review of Economic Dynamics}, 1, 781--808.

\bibitem[\protect\citeauthoryear{Hurvich and Tsai}{Hurvich and
  Tsai}{1989}]{HurvichTsai1989}
\textsc{Hurvich, C.~M. and C.-L. Tsai} (1989): \enquote{Regression and time
  series model selection in small samples,} \emph{Biometrika}, 76, 297--307.

\bibitem[\protect\citeauthoryear{Johnstone and Lu}{Johnstone and
  Lu}{2009}]{JohnstoneLu2009}
\textsc{Johnstone, I.~M. and A.~Y. Lu} (2009): \enquote{On {Consistency} and
  {Sparsity} for {Principal} {Components} {Analysis} in {High} {Dimensions},}
  \emph{Journal of the American Statistical Association}, 104, 682--693.

\bibitem[\protect\citeauthoryear{Kaufmann and Schumacher}{Kaufmann and
  Schumacher}{2017}]{KaufmannSchumacher2017}
\textsc{Kaufmann, S. and C.~Schumacher} (2017): \enquote{Identifying relevant
  and irrelevant variables in sparse factor models,} \emph{Journal of Applied
  Econometrics}, 32, 1123--1144.

\bibitem[\protect\citeauthoryear{Kaufmann and Schumacher}{Kaufmann and
  Schumacher}{2019}]{KaufmannSchumacher2019}
---\hspace{-.1pt}---\hspace{-.1pt}--- (2019): \enquote{Bayesian estimation of
  sparse dynamic factor models with order-independent and ex-post mode
  identification,} \emph{Journal of Econometrics}, 210, 116--134.

\bibitem[\protect\citeauthoryear{Kleibergen}{Kleibergen}{2009}]{Kleibergen2009}
\textsc{Kleibergen, F.} (2009): \enquote{Tests of risk premia in linear factor
  models,} \emph{Journal of Econometrics}, 149, 149--173.

\bibitem[\protect\citeauthoryear{Korniotis}{Korniotis}{2010}]{Korniotis2010}
\textsc{Korniotis, G.~M.} (2010): \enquote{Estimating {Panel} {Models} {With}
  {Internal} and {External} {Habit} {Formation},} \emph{Journal of Business \&
  Economic Statistics}, 28, 145--158.

\bibitem[\protect\citeauthoryear{Krisztin and Piribauer}{Krisztin and
  Piribauer}{2023}]{KrisztinPiribauer2022}
\textsc{Krisztin, T. and P.~Piribauer} (2023): \enquote{A {Bayesian} approach
  for the estimation of weight matrices in spatial autoregressive models,}
  \emph{Spatial Economic Analysis}, 18, 44--63.

\bibitem[\protect\citeauthoryear{Lam and Souza}{Lam and
  Souza}{2020}]{LamSouza2020}
\textsc{Lam, C. and P.~C. Souza} (2020): \enquote{Estimation and {Selection} of
  {Spatial} {Weight} {Matrix} in a {Spatial} {Lag} {Model},} \emph{Journal of
  Business \& Economic Statistics}, 38, 693--710.

\bibitem[\protect\citeauthoryear{Lam, Yao, and Bathia}{Lam
  et~al.}{2011}]{LamEtAl2011}
\textsc{Lam, C., Q.~Yao, and N.~Bathia} (2011): \enquote{Estimation of latent
  factors for high-dimensional time series,} \emph{Biometrika}, 98, 901--918.

\bibitem[\protect\citeauthoryear{Lee}{Lee}{2007}]{Lee2007}
\textsc{Lee, L.-f.} (2007): \enquote{Identification and estimation of
  econometric models with group interactions, contextual factors and fixed
  effects,} \emph{Journal of Econometrics}, 140, 333--374.

\bibitem[\protect\citeauthoryear{Lee and Yu}{Lee and Yu}{2010}]{LeeYu2011}
\textsc{Lee, L.-f. and J.~Yu} (2010): \enquote{Estimation of {Spatial}
  {Panels},} \emph{Foundations and Trends in Econometrics}, 4, 1--164.

\bibitem[\protect\citeauthoryear{Lettau and Pelger}{Lettau and
  Pelger}{2020}]{LettauPelger2020}
\textsc{Lettau, M. and M.~Pelger} (2020): \enquote{Estimating latent
  asset-pricing factors,} \emph{Journal of Econometrics}, 218, 1--31.

\bibitem[\protect\citeauthoryear{Litterman}{Litterman}{1986}]{Litterman1986}
\textsc{Litterman, R.~B.} (1986): \enquote{Forecasting with {Bayesian} {Vector}
  {Autoregressions}: {Five} {Years} of {Experience},} \emph{Journal of Business
  \& Economic Statistics}, 4, 25--38.

\bibitem[\protect\citeauthoryear{Long and Plosser}{Long and
  Plosser}{1983}]{LongPlosser1983}
\textsc{Long, Jr., J.~B. and C.~I. Plosser} (1983): \enquote{Real {Business}
  {Cycles},} \emph{Journal of Political Economy}, 91, 39--69.

\bibitem[\protect\citeauthoryear{Manski}{Manski}{1993}]{Manski1993}
\textsc{Manski, C.~F.} (1993): \enquote{Identification of {Endogenous} {Social}
  {Effects}: {The} {Reflection} {Problem},} \emph{The Review of Economic
  Studies}, 60, 531.

\bibitem[\protect\citeauthoryear{Maung}{Maung}{2022}]{Maung2022}
\textsc{Maung, K.} (2022): \enquote{Large {Network} {Autoregressions} with
  {Unknown} {Adjacency} {Matrix},} \emph{Manuscript, University of Rochester}.

\bibitem[\protect\citeauthoryear{Meng and Rubin}{Meng and
  Rubin}{1993}]{MengRubin1993}
\textsc{Meng, X.-L. and D.~B. Rubin} (1993): \enquote{Maximum {Likelihood}
  {Estimation} via the {ECM} {Algorithm}: {A} {General} {Framework},}
  \emph{Biometrika}, 80, 267--278.

\bibitem[\protect\citeauthoryear{Mlikota}{Mlikota}{2026}]{P009a}
\textsc{Mlikota, M.} (2026): \enquote{Dynamic {Innovation} {Transmission}
  {Through} {Networks}: {Theory}, {Large} {T}-{Inference}, and {Business}
  {Cycles} by {Lagged} {Input}-{Output} {Conversion},} \emph{arXiv:2211.13610}.

\bibitem[\protect\citeauthoryear{Moench, Ng, and Potter}{Moench
  et~al.}{2013}]{MoenchEtAl2013}
\textsc{Moench, E., S.~Ng, and S.~Potter} (2013): \enquote{Dynamic
  {Hierarchical} {Factor} {Models},} \emph{The Review of Economics and
  Statistics}, 95, 1811--1817.

\bibitem[\protect\citeauthoryear{Onatski}{Onatski}{2012}]{Onatski2012}
\textsc{Onatski, A.} (2012): \enquote{Asymptotics of the principal components
  estimator of large factor models with weakly influential factors,}
  \emph{Journal of Econometrics}, 168, 244--258.

\bibitem[\protect\citeauthoryear{Pesaran}{Pesaran}{2006}]{Pesaran2006}
\textsc{Pesaran, M.~H.} (2006): \enquote{Estimation and {Inference} in {Large}
  {Heterogeneous} {Panels} with a {Multifactor} {Error} {Structure},}
  \emph{Econometrica}, 74, 967--1012.

\bibitem[\protect\citeauthoryear{Pesaran, Schuermann, and Weiner}{Pesaran
  et~al.}{2004}]{PesaranSchuermannWeiner2004}
\textsc{Pesaran, M.~H., T.~Schuermann, and S.~M. Weiner} (2004):
  \enquote{Modeling {Regional} {Interdependencies} {Using} a {Global}
  {Error}-{Correcting} {Macroeconometric} {Model},} \emph{Journal of Business
  \& Economic Statistics}, 22, 129--162.

\bibitem[\protect\citeauthoryear{Pesaran and Yang}{Pesaran and
  Yang}{2020}]{PesaranYang2020}
\textsc{Pesaran, M.~H. and C.~F. Yang} (2020): \enquote{Econometric analysis of
  production networks with dominant units,} \emph{Journal of Econometrics},
  219, 507--541.

\bibitem[\protect\citeauthoryear{Peña and Box}{Peña and
  Box}{1987}]{PenaBox1987}
\textsc{Peña, D. and G.~E.~P. Box} (1987): \enquote{Identifying a
  {Simplifying} {Structure} in {Time} {Series},} \emph{Journal of the American
  Statistical Association}, 82, 836--843.

\bibitem[\protect\citeauthoryear{Reinsel}{Reinsel}{1983}]{Reinsel1983}
\textsc{Reinsel, G.} (1983): \enquote{Some results on multivariate
  autoregressive index models,} \emph{Biometrika}, 70, 145--156.

\bibitem[\protect\citeauthoryear{Schennach}{Schennach}{2018}]{Schennach2018}
\textsc{Schennach, S.~M.} (2018): \enquote{Long {Memory} via {Networking},}
  \emph{Econometrica}, 86, 2221--2248.

\bibitem[\protect\citeauthoryear{Sims}{Sims}{1981}]{Sims1981}
\textsc{Sims, C.~A.} (1981): \enquote{An {Autoregressive} {Index} {Model} for
  the {U}.{S}., 1948-1975,} in \emph{Large-{Scale} {Macro}-{Econometric}
  {Models}}, Amsterdam: North-Holland, 283--327.

\bibitem[\protect\citeauthoryear{Stock and Watson}{Stock and
  Watson}{1998}]{StockWatson1998}
\textsc{Stock, J.~H. and M.~W. Watson} (1998): \enquote{Diffusion {Indexes},}
  \emph{NBER Working Paper No. 6702}.

\bibitem[\protect\citeauthoryear{Stock and Watson}{Stock and
  Watson}{2002}]{StockWatson2002}
---\hspace{-.1pt}---\hspace{-.1pt}--- (2002): \enquote{Forecasting {Using}
  {Principal} {Components} {From} a {Large} {Number} of {Predictors},}
  \emph{Journal of the American Statistical Association}, 97, 1167--1179.

\bibitem[\protect\citeauthoryear{Tibshirani}{Tibshirani}{1996}]{Tibshirani1996}
\textsc{Tibshirani, R.} (1996): \enquote{Regression {Shrinkage} and {Selection}
  {Via} the {Lasso},} \emph{Journal of the Royal Statistical Society Series B:
  Statistical Methodology}, 58, 267--288.

\bibitem[\protect\citeauthoryear{Tibshirani, Bien, Friedman, Hastie, Simon,
  Taylor, and Tibshirani}{Tibshirani et~al.}{2012}]{TibshiraniEtAl2012}
\textsc{Tibshirani, R., J.~Bien, J.~Friedman, T.~Hastie, N.~Simon, J.~Taylor,
  and R.~J. Tibshirani} (2012): \enquote{Strong {Rules} for {Discarding}
  {Predictors} in {Lasso}-{Type} {Problems},} \emph{Journal of the Royal
  Statistical Society Series B: Statistical Methodology}, 74, 245--266.

\bibitem[\protect\citeauthoryear{Uematsu and Yamagata}{Uematsu and
  Yamagata}{2023}]{UematsuYamagata2023}
\textsc{Uematsu, Y. and T.~Yamagata} (2023): \enquote{Estimation of
  {Sparsity}-{Induced} {Weak} {Factor} {Models},} \emph{Journal of Business \&
  Economic Statistics}, 41, 213--227.

\bibitem[\protect\citeauthoryear{Velu, Reinsel, and Wichern}{Velu
  et~al.}{1986}]{VeluReinselWichern1986}
\textsc{Velu, R.~P., G.~C. Reinsel, and D.~W. Wichern} (1986): \enquote{Reduced
  rank models for multiple time series,} \emph{Biometrika}, 73, 105--118.

\bibitem[\protect\citeauthoryear{West}{West}{2003}]{West2003}
\textsc{West, M.} (2003): \enquote{Bayesian {Factor} {Regression} {Models} in
  the “{Large} p, {Small} n” {Paradigm},} in \emph{Bayesian {Statistics}
  7}, ed. by J.~M. Bernardo, M.~J. Bayarri, J.~O. Berger, A.~P. Dawid,
  D.~Heckerman, A.~F.~M. Smith, and M.~West, Oxford: Oxford University Press,
  723--732.

\bibitem[\protect\citeauthoryear{Zhu, Pan, Li, Liu, and Wang}{Zhu
  et~al.}{2017}]{ZhuPanLiLiuWang2017}
\textsc{Zhu, X., R.~Pan, G.~Li, Y.~Liu, and H.~Wang} (2017): \enquote{Network
  vector autoregression,} \emph{The Annals of Statistics}, 45, 1096--1123.

\bibitem[\protect\citeauthoryear{Zou, Hastie, and Tibshirani}{Zou
  et~al.}{2007}]{ZouHastieTibshirani2007}
\textsc{Zou, H., T.~Hastie, and R.~Tibshirani} (2007): \enquote{On the
  “degrees of freedom” of the lasso,} \emph{The Annals of Statistics}, 35,
  2173--2192.

\end{thebibliography}
\end{spacing}




\begin{appendix}
	\markright{This Version: \today }
	\renewcommand{\theequation}{A.\arabic{equation}}
	\setcounter{equation}{0}

	\renewcommand*\thetable{A-\arabic{table}}
	\setcounter{table}{0}
	\renewcommand*\thefigure{A-\arabic{figure}}
	\setcounter{figure}{0}

	\addtocontents{toc}{\protect\setcounter{tocdepth}{1}}










\section{NVAR: Properties}
\label{appsec_model}

\subsection{NVAR to DFM}
\label{appsubsec_model_NVARtoDFM}

\propositionmarker{prop_NVARp1_to_DFM}

\myproofof{prop_NVARp1_to_DFM}{
    Given $r=\rank(A)$, we can find $n \times r$ and $r \times n$ full-rank matrices $B$ and $C$ s.t. $A = BC$. 
	In turn, the NVAR($p,1$) from \cref{eq_NVARp1} can be trivially written as \cref{eq_DFM}. $\blacksquare$
}

\myremark{NVAR Specification Testing}{rem_DFMbasedtestofNVAR}{
	\cref{prop_NVARp1_to_DFM} shows that under an NVAR($p,1$), $\col(\Lambda)=\col(A)$ must hold.
	Thus, it proposes a test to determine whether a cross-sectional series $y_t$ indeed follows an NVAR($p,1$) for a given, observed $A$: first estimate a DFM (e.g. by principal components), then regress each loading column on the columns of $A$ and investigate the fit.
}


\lemmamarker{lemma_stationarityNVARp1}

\lemmapartmarker{lemma_stationarityNVARp1_sufficient} 

\lemmapartmarker{lemma_stationarityNVARp1_necessary} 

\myreplemma{Stationarity of NVAR($p,1$)}{lemma_stationarityNVARp1}{
	Let $y_t$ evolve as in \cref{eq_NVARp1} with $e_t \sim WN(0,\Sigma)$ and $\mean[e_t y_{t-l}']=0$ for $l \geq 1$.
	\begin{itemize}
		\item[(i)] If $\alpha \neq 0$, then $\|\alpha\|_1 \, \rho(A) < 1$ implies stationarity.
		\item[(ii)] If $\alpha_p \neq 0$, then stationarity implies $|\lambda_i| < 1/|\alpha_p|$ for all eigenvalues $\lambda_i$ of $A$.
	\end{itemize}
}

\myproofof{lemma_stationarityNVARp1}{
	Write $\alpha(z) = \sum_{l=1}^p \alpha_l z^l$.
	The process $y_t$ is stationary if and only if $\det(I_n - \alpha(z) A) = \prod_{i=1}^n (1 - \alpha(z) \lambda_i) \neq 0$ for all complex $z$ with $|z| \leq 1$.

	(i) 
	It suffices that $|\alpha(z) \lambda_i| < 1$ for all $i$ and all $|z| \leq 1$.
	For $|z| \leq 1$, $|\alpha(z)| \leq \sum_{l=1}^p |\alpha_l| \, |z|^l \leq \|\alpha\|_1$, and $|\lambda_i| \leq \rho(A)$, so that $|\alpha(z) \lambda_i| \leq \|\alpha\|_1 \, \rho(A) < 1$.

	(ii)
	We have $g_i(z) = 1 - \lambda_i \alpha(z) \neq 0$ for all $|z| \leq 1$ and all $i$.
	Fix $i$. 
	If $\lambda_i = 0$ there is nothing to prove. 
	Otherwise $g_i$ is a polynomial of degree $p$ with leading coefficient $-\lambda_i \alpha_p \neq 0$, and $g_i(0) = 1$.
	Write $g_i(z) = -\lambda_i \alpha_p \prod_{k=1}^p (z - z_k)$ with roots $z_1, \dots, z_p$.
	Evaluating at $z = 0$ gives $1 = -\lambda_i \alpha_p (-1)^p \prod_{k=1}^p z_k$, so that
	$ \prod_{k=1}^p |z_k| = ( |\lambda_i| \, |\alpha_p| )^{-1} $.
	By the root condition, $|z_k| > 1$ for every $k$, hence $\prod_k |z_k| > 1$ and
	$|\lambda_i| \, |\alpha_p| < 1$. 
	$\blacksquare$
}

\lemmamarker{lemma_WeylsInequalities}

\lemmapartmarker{lemma_WeylsInequalities_W1}

\lemmapartmarker{lemma_WeylsInequalities_W2}

\myreplemma{}{lemma_WeylsInequalities}{
	Let $B$, $B_0$ and $E$ be symmetric $n \times n$ matrices.
	It holds that  
	\begin{itemize}
		\item[(i)] $B \succeq B_0 \Rightarrow \lambda_j(B) \geq \lambda_j (B_0) \; \forall \; j$.
		\item[(ii)] $\lambda_j(B_0+E) \leq \lambda_j(B_0) + \lambda_1(E) \; \forall \; j$.
	\end{itemize}
}

\myproof{
	\citet[Corollaries 4.3.12 and 4.3.15]{HornJohnson1985}. Note that they order eigenvalues increasingly. 
    $\blacksquare$
}

\cref{lemma_WeylsInequalities_W1} says that adding a positive semidefinite matrix can only raise every eigenvalue.
\cref{lemma_WeylsInequalities_W2} says that it raises none of them by more than its own largest eigenvalue.

\lemmamarker{lemma_matrixproperties}

\lemmapartmarker{lemma_matrixproperties_1}

\lemmapartmarker{lemma_matrixproperties_2}

\myreplemma{}{lemma_matrixproperties}{
	Let $A$ be an $n \times n$ matrix.
	It holds that  
	\begin{itemize}
		\item[(i)] $\|A\|^2 \leq \|A\|_1 \|A\|_{\infty}$.
		\item[(ii)] if $A \geq 0$, then $\rho(A) \geq \min_i \sum_{j=1}^n a_{ij}$.
	\end{itemize}
}

\myproof{
	\citet[Problem 5.6.P21, Theorem 8.1.22]{HornJohnson1985}.
    $\blacksquare$
}


\propositionmarker{prop_screeplot_NVARp1}

\propositionpartmarker{prop_screeplot_NVARp1_numberofelevatedeigvals}

\propositionpartmarker{prop_screeplot_NVARp1_sandwich}

\propositionpartmarker{prop_screeplot_NVARp1_symmetric}

\propositionpartmarker{prop_screeplot_NVARp1_totalscreeplotbound}

\propositionpartmarker{prop_screeplot_NVARp1_sandwichforsigx}



\myproofof{prop_screeplot_NVARp1_numberofelevatedeigvals,prop_screeplot_NVARp1_sandwich}{
	Write $y_t = Ax_t + e_t$ for $x_t = \sum_{l=1}^p \alpha_l y_{t-l}$, and define $\Omega = A \Sigma_x A'$.
	By stationarity, we have $\Sigma_y = \Omega + \Sigma$.
	We can write 
	$$ \Omega = Q \diag(\mu_1,...,\mu_n)Q' \; , \quad \mu_1 \geq ... \geq \mu_n \geq 0 \; , \quad Q'Q = I_n \; , $$
	where $\mu_j = \lambda_j(\Omega)$, $j=1:n$ are the eigenvalues of $\Omega$.
	Then $\Sigma_y = Q (\diag(\mu) + \sigma^2 I_n )Q'$, so that $\lambda_j (\Sigma_y) = \sigma^2 + \mu_j$, $j=1:n$.

	I now characterize $\mu$.
	First, note that $\Sigma_x$ is p.d.
	To see this, let $l_0$ be the smallest lag with $\alpha_{l_0} \neq 0$ and split
	$x_t = \alpha_{l_0} e_{t-l_0} + (\alpha_{l_0} A x_{t-l_0} + \sum_{l>l_0}\alpha_l y_{t-l})$.
	The bracket depends only on $e_{t-l_0-1}, e_{t-l_0-2}$, etc., so it is uncorrelated with $e_{t-l_0}$ and therefore $\Sigma_x = \alpha_{l_0}^2 \Sigma + \var[\text{bracket}] \succeq \alpha_{l_0}^2 \sigma^2 I_n \succ 0$.
	Note that this implies $\lambda_{min}(\Sigma_x) \geq \alpha_{l_0}^2 \sigma^2$ by \cref{lemma_WeylsInequalities_W1}.
	Second, writing $\Omega = (A\Sigma_x^{1/2})(A\Sigma_x^{1/2})'$ with $\Sigma_x^{1/2}$ non-singular, the rank of $\Omega$ equals the rank of $A\Sigma_x^{1/2}$, which equals $\rank(A) = r$.
	A p.s.d. matrix of rank $r$ has exactly $r$ positive and $n-r$ zero eigenvalues.
	Thus, $\mu_1, ..., \mu_r > 0$ and $\mu_{r+1}, ..., \mu_n = 0$,
	so that 
	$\lambda_j (\Sigma_y) > \sigma^2$ for $j \leq r$ and $\lambda_j(\Sigma_y) = \sigma^2$ for $j>r$.

	We have $\lambda_{min}(\Sigma_x)I_n \preceq \Sigma_x \preceq \lambda_{max}(\Sigma_x)I_n$.
	Pre- and post-multiplying by $A$ and $A'$, respectively, yields
	$\lambda_{min}(\Sigma_x)AA' \preceq \Omega \preceq \lambda_{max}(\Sigma_x)AA'$.
	Applying \cref{lemma_WeylsInequalities_W1} to both relations and using $\lambda_j(AA') = s_j(A)^2$ yields the displayed equation in \cref{prop_screeplot_NVARp1_sandwich}.

    With $|a_{ij}| \leq 1$, $\|A\|_1 \leq \bar{d}^{out}$ and $\|A\|_{\infty} \leq \bar{d}^{in}$.
    Then, by \cref{lemma_matrixproperties_1}, we have $s_1(A)^2 \leq \bar{d}^{out} \bar{d}^{in}$.
    $\blacksquare$
}

\myproofof{prop_screeplot_NVARp1_totalscreeplotbound}{
    Squared singular values add up to the squared Frobenius norm, which is bounded by the number of links:
    $\sum_{j=1}^n s_j(A)^2 = \|A\|_F^2 \leq n_A$.
    Summing the upper bound in \cref{prop_screeplot_NVARp1_sandwich} over $j$ therefore gives the statement.
    $\blacksquare$
}

\myproofof{prop_screeplot_NVARp1_sandwichforsigx}{
    By stationarity, 
	$y_t$ permits the VMA($\infty$)-representation
    $y_t = \sum_{h \geq 0} \Psi_h e_{t-h}$ with $\Psi_0 = I_n$ and $\sum_{h \geq 0} \|\Psi_h\|^2 < \infty$.
    Write $\alpha(L) = \sum_{l=1}^p \alpha_l L^l$, so that $x_t = \alpha(L) y_t$, and define
    $\tilde{x}_t = \alpha(L) x_t = \sum_{l=1}^p \alpha_l x_{t-l}$ and
    $\epsilon_t = \alpha(L) e_t = \sum_{l=1}^p \alpha_l e_{t-l}$.
    Substituting $y_{t-l} = A x_{t-l} + e_{t-l}$ into the definition of $x_t$ yields
	\begin{align} \label{eq_xt_secondorder}
        x_t = \sum_{l=1}^p \alpha_l \br{ A x_{t-l} + e_{t-l} } = A \tilde{x}_t + \epsilon_t,
    \end{align}
    with $\var[\epsilon_t] = \|\alpha\|^2 \sigma^2 I_n$ because $e_t \sim WN(0,\sigma^2I_n)$.

    From the VMA-representation of $y_t$,
    \begin{align*}
        x_t = \sum_{l=1}^p \alpha_l \sum_{h \geq 0} \Psi_h e_{t-l-h} = \sum_{k \geq 0} \Xi_k e_{t-k} \; , \quad
        \Xi_k = \sum_{l=1}^{\min\{k,p\}} \alpha_l \Psi_{k-l} \; .
    \end{align*}
    Since $\alpha_l = 0$ for $l < l_0$, a term $\alpha_l \Psi_{k-l}$ is non-zero only if $l \geq l_0$, which requires $k \geq l_0$.
    Hence $\Xi_k = 0$ for $k < l_0$, and for $k = l_0$ the only admissible index is $l = l_0$, so that $\Xi_{l_0} = \alpha_{l_0} \Psi_0 = \alpha_{l_0} I_n$.
	Thus, the most recent shock in $x_t$ is $e_{t-l_0}$, entering with coefficient $\alpha_{l_0} I_n$.
    Applying $\alpha(L)$ once more,
    \begin{align*}
        \tilde{x}_t = \sum_{l=1}^p \alpha_l \sum_{k \geq 0} \Xi_k e_{t-l-k} = \sum_{m \geq 0} \Theta_m e_{t-m} \; , \quad
        \Theta_m = \sum_{l=1}^{\min\{m,p\}} \alpha_l \Xi_{m-l} \; .
    \end{align*}
    A term $\alpha_l \Xi_{m-l}$ is non-zero only if $l \geq l_0$ and $m - l \geq l_0$, hence only if $m \geq 2 l_0$,
    and for $m = 2 l_0$ the only admissible index is $l = l_0$, so that $\Theta_{2 l_0} = \alpha_{l_0} \Xi_{l_0} = \alpha_{l_0}^2 I_n$.
    Therefore
    \begin{align*}
        \tilde{x}_t = \alpha_{l_0}^2 \, e_{t - 2 l_0} + \sum_{m > 2 l_0} \Theta_m e_{t-m} \; .
    \end{align*}
    Thus, the most recent shock in $\tilde{x}_t$ is $e_{t-2l_0}$, with coefficient $\alpha_{l_0}^2 I_n$.
    The two summands are uncorrelated since $e_t$ is WN, so that
    \begin{align} \label{eq_xtilde_lowerbound}
        \var[\tilde{x}_t] = \alpha_{l_0}^4 \sigma^2 I_n + \sigma^2 \sum_{m > 2 l_0} \Theta_m \Theta_m' \succeq \alpha_{l_0}^4 \sigma^2 I_n \; ,
    \end{align}
    and, therefore, $\var[u' \tilde{x}_t] \geq \alpha_{l_0}^4 \sigma^2$ for every unit vector $u$.

	Now I derive the lower bound.
    If $A = 0$, then $s_1(A) = 0$ and there is nothing to prove.
    Otherwise, let $v$ and $u$ be unit left and right singular vectors of $A$ associated with $s_1(A)$, so that $A' v = s_1(A) u$.
    Pre-multiplying \cref{eq_xt_secondorder} by $v'$ gives
    \begin{align*}
        v' x_t = (A'v)' \tilde{x}_t + v' \epsilon_t = s_1(A) \, u' \tilde{x}_t + v' \epsilon_t \; .
    \end{align*}
    For zero-mean random variables $X$ and $Y$ with finite variances, the triangle inequality in $L^2$ gives
    $\text{sd}(X+Y) \geq \text{sd}(X) - \text{sd}(Y)$ regardless of their correlation.
    With $X = s_1(A) u' \tilde{x}_t$ and $Y = v' \epsilon_t$, \cref{eq_xtilde_lowerbound} and $\var[v' \epsilon_t] = \|\alpha\|^2 \sigma^2$ yield
    \begin{align*}
        \text{sd}(v' x_t) \geq s_1(A) \, \alpha_{l_0}^2 \, \sigma - \|\alpha\| \, \sigma \; .
    \end{align*}
    If the right-hand side is non-negative, squaring gives $\var[v' x_t] \geq \sigma^2 ( \alpha_{l_0}^2 s_1(A) - \|\alpha\| )^2$,
	and the bound then follows from $\lambda_{max}(\Sigma_x) = \max_{\|w\|=1} w' \Sigma_x w \geq v' \Sigma_x v = \var[v' x_t]$.
	Otherwise, the bound is zero and trivially true.

	To get the upper bound, 
    fix a unit vector $w$. 
	By stationarity, $\var[w' y_{t-l}] = w' \Sigma_y w$ for every $l$, so Minkowski's inequality gives
    \begin{align*}
        \text{sd}(w' x_t) = \text{sd} \Big( \sum_{l=1}^p \alpha_l w' y_{t-l} \Big)
        \leq \sum_{l=1}^p |\alpha_l| \, \text{sd}(w' y_{t-l})
        = \|\alpha\|_1 \sqrt{w' \Sigma_y w}
        \leq \|\alpha\|_1 \sqrt{\lambda_1(\Sigma_y)} \; .
    \end{align*}
    Squaring and maximizing over $w$ gives $\lambda_{max}(\Sigma_x) \leq \|\alpha\|_1^2 \lambda_1(\Sigma_y)$.
	$\blacksquare$

}

\myproofof{prop_screeplot_NVARp1_symmetric}{
	Write $A = Q D Q'$ with $D = \diag(d_1, ..., d_n)$ and $Q$ orthogonal, so that $s_j(A) = |d|_{(j)}$, the $j$th largest of $|d_1|, ..., |d_n|$.
	Left-multiplying \cref{eq_NVARp1} by $Q'$ yields $\tilde{y}_t = \sum_{l=1}^p \alpha_l D \tilde{y}_{t-l} + \tilde{e}_t$ for $\tilde{y}_t = Q' y_t$ and $\tilde{e}_t = Q' e_t \sim WN(0, \sigma^2 I_n)$,
	i.e. the $n$ uncoupled scalar AR($p$) processes $\tilde{y}_{kt} = d_k \sum_{l=1}^p \alpha_l \tilde{y}_{k,t-l} + \tilde{e}_{kt}$, $k = 1:n$.
	By stationarity, $\tilde{y}_{kt} = \sum_{h \geq 0} \psi_h(d_k) \tilde{e}_{k,t-h}$, where $\psi_0(\mu) = 1$ and $\psi_h(\mu) = \mu \sum_{l=1}^{\min\{h,p\}} \alpha_l \psi_{h-l}(\mu)$ for $h \geq 1$.
	Since $\tilde{y}_{kt}$ depends only on $\{ \tilde{e}_{ks} \}_{s \leq t}$ and the $\tilde{e}_{kt}$ are uncorrelated across $k$, $\Sigma_{\tilde{y}} = Q' \Sigma_y Q$ is diagonal with entries $\sigma^2 \gamma_0(d_k)$, where $\gamma_0(\mu) = \sum_{h \geq 0} \psi_h(\mu)^2$,
	so that $\lambda_j(\Sigma_y)$ is the $j$th largest of $\sigma^2 \gamma_0(d_1), ..., \sigma^2 \gamma_0(d_n)$.

	Next, I bound $\gamma_0(\mu)$.
	By the recursion, $\psi_h(\mu) = 0$ for $0 < h < l_0$ and $\psi_{l_0}(\mu) = \mu \alpha_{l_0}$, so that $\gamma_0(\mu) \geq \psi_0(\mu)^2 + \psi_{l_0}(\mu)^2 = 1 + \alpha_{l_0}^2 \mu^2$.
	If $|\mu| \, \|\alpha\|_1 < 1$, let $S_H = \sum_{h=0}^H |\psi_h(\mu)|$.
	The recursion gives $|\psi_h(\mu)| \leq |\mu| \sum_{l=1}^{\min\{h,p\}} |\alpha_l| \, |\psi_{h-l}(\mu)|$ for $h \geq 1$, and summing over $h = 1:H$ yields $S_H - 1 \leq |\mu| \, \|\alpha\|_1 \, S_H$, i.e. $S_H \leq (1 - |\mu| \, \|\alpha\|_1)^{-1}$ for every $H$.
	Hence $\gamma_0(\mu) \leq \big( \sum_{h \geq 0} |\psi_h(\mu)| \big)^2 \leq (1 - |\mu| \, \|\alpha\|_1)^{-2}$.

	Finally, let $f_L(s) = 1 + \alpha_{l_0}^2 s^2$, and let $f_U(s) = (1 - \|\alpha\|_1 s)^{-2}$ if $\|\alpha\|_1 s < 1$ and $f_U(s) = \infty$ otherwise.
	Both are non-decreasing on $s \geq 0$, and $f_L(|d_k|) \leq \gamma_0(d_k) \leq f_U(|d_k|)$ for all $k$.
	For a non-decreasing $f$, the $j$th largest of $f(|d_1|), ..., f(|d_n|)$ is $f(|d|_{(j)}) = f(s_j(A))$, and if $g_k \leq f_k$ for all $k$, then the $j$th largest of the $g_k$ is at most the $j$th largest of the $f_k$.
	Therefore, $\sigma^2 f_L(s_j(A)) \leq \lambda_j(\Sigma_y) \leq \sigma^2 f_U(s_j(A))$ for $j = 1:n$, which is the statement.
	For $p = 1$, $\psi_h(\mu) = (\alpha \mu)^h$ and $\gamma_0(\mu) = 1/(1 - \alpha^2 \mu^2)$, so that in fact $\lambda_j(\Sigma_y) = \sigma^2 / (1 - \alpha^2 s_j(A)^2)$.
	$\blacksquare$
}

\myproofof{rem_hub}{
	Because $s_1(A) = \max_{\|v\|=1}\|Av\| \geq \|Ae_j\| \; \forall \; j$,
    $s_1(A)$ is at least the norm of any column: $s_1(A) \geq \max_j \|A_{\cdot j}\|$.
    We then have $s_1(A)^2 \geq a^2 cn$, and the statement on $\lambda_1(\Sigma_{y})$ follows by the lower bound in \cref{prop_screeplot_NVARp1_sandwich}.

	We have $y_{it} = c x_{jt} + e_{it}$ with $x_{jt} = \sum_{l=1}^p \alpha_l y_{j,t-l}$ for every $i$ including the hub $j$.
	Thus, $\var[y_{it}] = \gamma_0(c\alpha,\sigma^2)$.
	$\blacksquare$
}

\myproofof{rem_chainedtransmission_tree}{
    We have $\bar{d}^{out} = 2$, $\bar{d}^{in} = 1$
	and $s_1(A)^2 = \|A\|^2 = 2$ because $A'A = \diag(d^{out}_1, ..., d^{out}_n)$.
	Also, $A^{m+1} = 0$ since there are no walks of length $\geq m+1$.
	Then $(\alpha A)^{m+1} = 0$ so that every eigenvalue $\lambda$ of $\alpha A$ satisfies $\lambda^{m+1} = 0$.
	Therefore, $\rho(\alpha A)=0$.
	Also, 
	$y_t = \sum_{h=0}^{m} \alpha^h A^h e_{t-h}$ 
	and 
	$\Sigma_y=\sigma^2\sum_{h=0}^{m}\alpha^{2h}A^h(A')^h$.
	Let $d_i \in \{0,...,m\}$ be the depth of node $i$.
	For $d_i > 0$, 
	if $h \leq d_i$, row $i$ of $A^h$ has a single entry $1$ in th ecolumn of $i$'s ancestor $h$ levels up, and zero otherwise.
	Thus, $(A^h (A')^h)_{ii} = \one{h \leq d_i}$, 
	and 
	$$ \var[y_{it}] = \sigma^2 \sum_{h=0}^{d_i} \alpha^{2h} = \begin{cases}
		\sigma^2 \frac{1-\alpha^{2(d_i+1)}}{1-\alpha^2} \quad &\text{if} \; \alpha^2 \neq 1 \\
		\sigma^2 (d_i+1) \quad &\text{if} \; \alpha^2 = 1 \\
	\end{cases} \; .$$
	Node $i$ accumulates the shocks of the $d_i$ ancestors on its unique path to the root, one per period of delay.
	For $|\alpha|<1$, $\var[y_{it}] < \sigma^2 /(1-\alpha^2)$ for all $i$ and all $n$
	so that \cref{ass_NVARp1_stat} holds.

	Define the unit vector $v$ with $v_i = 2^{-m/2}$ if $i$ is a leaf and zero otherwise.
	A leaf is a node with no children and therefore out-degree zero.
	In this tree, the leaves are the $2^m$ nodes at depth $m$, i.e. the nodes indexed by $2^m, ..., 2^{m+1}-1$.
	For $0\le h\le m$, 
	the vector $(A')^h v$ is non-zero only on the $2^{m-h}$ nodes at depth $m-h$. 
	Each such node has $2^h$ descendants at depth $m$, so its corresponding entry equals
	$2^h2^{-m/2}$. 
	Thus,
	$\|(A')^h v\|_2^2 = 2^h$.
	Then, 
	\begin{align*}
		\lambda_1(\Sigma_y)
		\ge v'\Sigma_y v
		=\sigma^2\sum_{h=0}^{m}\alpha^{2h} \|(A')^h v\|_2^2
		=\sigma^2\sum_{h=0}^{m}(2\alpha^2)^h \; ,
	\end{align*}
	which is $\geq \sigma^2(m+1) \rightarrow \infty$ if $2\alpha^2 \geq 1$.
	$\blacksquare$
}

In fact, one can show that $\lambda_1(\Sigma_y) = \sigma^2\sum_{h=0}^{m}(2\alpha^2)^h$, 
and the derivation illustrates the reason behind its divergence.
For $h \leq d_i$, let $\anc_h(i)$ be the ancestor of $i$ that is $h$ levels up, with $\anc_0(i)=i$ and $\anc_{d_i}(i)=1$.
For two nodes $i$ and $k$ at the same depth, $g(i,k) = \min \{h: \anc_h(i)=\anc_h(k)\}$ shows how many levels up is their closest common ancestor.
Note that $\anc_h(i)=\anc_h(k)$ iff $h\geq g(i,k)$.
We have $(A^h)_{il} = \one\{ h \leq d_i , \; l = \anc_h(i)\}$
and $[A^h (A')^h]_{ik} = \sum_{l=1}^n (A^h)_{il} (A^h)_{kl} = \one\{ h \leq \min(d_i,d_k), \; \anc_h(i) = \anc_h(k) \}$.
Thus, for two units at the same depth, $\covar(y_{it},y_{kt}) = \sigma^2 \sum_{h=g(i,k)}^d \alpha^{2h}$, and zero otherwise.
Intuitively, two units comove only because of the shocks contributed by their shared ancestors.
Since nodes are ordered by depth, $\Sigma_y$ is block-diagonal: $\Sigma_y = \blockdiag\{\Sigma^{(0)}, \Sigma^{(1)}, ..., \Sigma^{(m)}\}$.
Let $D_d$ be the set of nodes at depth $d$.
Then $|\{k \in D_d : g(i,k) \leq h\}| = 2^h$ is the number of depth-$d$ denscendants of $\anc_h(i)$.
Fix a block $d$ and a node $i \in D_d$.
Its row sum is 
$$ r_d = \sum_{k\in D_d} \covar(y_{it},y_{kt}) = \sigma^2 \sum_{k\in D_d}\sum_{h=g(i,k)}^d \alpha^{2h} = \sigma^2 \sum_{h=0}^d \alpha^{2h} |\{k \in D_d : g(i,k) \leq h\}| = \sigma^2 \sum_{h=0}^d (2\alpha^2)^h \; . $$
For a symmetric matrix $\Sigma^{(d)}$ with non-negative entries and constant row-sum $r_d$, $\lambda_1(\Sigma^{(d)}) = r_d$.
The eigenvalues of a block-diagonal matrix are those of its blocks, so $\lambda_1(\Sigma_y) = \max_d \lambda_1(\Sigma^{(d)}) = r_m = \sigma^2 \sum_{h=0}^m (2\alpha^2)^h$.

\myproofof{rem_completecommunity}{
	The block $A_\calG = a \, \iota_m \iota_m'$ has rank one.
	The singular value of a rank-one matrix $uv^\top$ is $\|u\|_2\|v\|_2$. 
	Since $\|\iota_m\|_2=\sqrt m$, $s_1(A_{\mathcal G}) = |a|m$.
	Because $A\iota_{\mathcal G}=am\,\iota_{\mathcal G}$, 
	$am$ is an eigenvalue of $A$ with eigenvector $\iota_\calG$.

	By \cref{lemma_stationarityNVARp1_necessary}, stationarity requires $|\lambda_i| < 1/|\alpha_p|$ for all eigenvalues $\lambda_i$ of $A$.
	Thus, $|a|m < 1/|\alpha_p|$, i.e. $s_1(A_{\mathcal G})$ is bounded and $|a| = O(1/m)$.

	For an orthogonal $Q = [\iota_\calG/\sqrt{m}, \, Q_\perp]$, 
	the coordinates $Q_\perp' y_{\calG,t} = Q_\perp' e_{\calG,t}$ are WN with variance $\sigma^2 I_{m-1}$,
	while 
	$\tilde{y}_t = \iota_m' y_{\calG,t}/\sqrt{m}$ follows the AR($p$) $\tilde{y}_t = am \sum_{l=1}^p \alpha_l \tilde{y}_{t-l} + \iota_\calG' e_{\calG,t}/\sqrt{m}$.
	Note that $\Sigma_y$ is block-diagonal between $\calG$ and its complement,
	and because $\tilde{y}_t$ and $Q_\perp' y_{\calG,t}$ are uncorrelated at all leads and lags,
	the community adds exactly one eigenvalue above the floor, $\lambda_j(\Sigma_y)=\gamma_0(am \alpha, \sigma^2)$, and $m-1$ eigenvalues equal to $\sigma^2$,
	where $\gamma_0(\mu \alpha,\sigma^2)\geq \sigma^2$ is the variance of a stationary AR($p$) with coefficients $\mu \alpha_l$ and innovation variance $\sigma^2$;
	for $p = 1$, $\sigma^2 \gamma_0(am; \alpha) = \sigma^2/(1 - \alpha^2 (am)^2)$.
	$\blacksquare$
}

\myremark{Chained Transmission II}{rem_chainedtransmission_singlechain}{
	Under the conditions of \cref{prop_screeplot_NVARp1},
	let $p=1$,
	$n \geq 2$,
	and let $A$ be the directed chain $a_{i+1,i}=1$ for $i=1:n-1$ with all other entries zero.
	This sparse network has bounded degrees so that $s_1(A) = 1$.
	Whenever $|\alpha| \geq 1$,
	it still produces a strong factor ($\lambda_1(\Sigma_y) \rightarrow \infty$),
	but $\var[y_{nt}]$ then diverges, thus violating \cref{ass_NVARp1_stat}.
}

\myproofof{rem_chainedtransmission_singlechain}{
	By construction, $Ae_i= e_{i+1}$ if $i <n$ and zero otherwise,
	i.e. the columns of $A$ are $e_2, ..., e_n, 0$.
	Thus, $A'A = \diag(1,...,1,0)$ and so $s_1(A)=1$.
	
	Repeated application shifts each basis vector forward: $A^k e_i = e_{i+k}$ if $i+k \leq n$ and zero otherwise.
	Thus, $A^n e_i = 0$ for every $i$, which implies $A^n = 0$.
	Since $(\alpha A)^n = 0$, every eigenvalue $\lambda$ of $\alpha A$ satisfies $\lambda^n = 0$.
	Therefore, $\rho(\alpha A)=0$, and $y_t$ is stationary for every $n$ and every $\alpha \in \reals$.

	Iterating on $y_{it} = \alpha y_{i-1,t-1} + e_{it}$ from $y_{1t}=e_{1t}$
	gives 
	$y_{it} = \sum_{k=0}^{i-1} \alpha^k e_{i-k,t-k}$.
	Since distinct units never carry the same shock at the same date, $\Sigma_y$ is diagonal with $\var[y_{it}] = \sigma^2 \sum_{k=0}^{i-1} \alpha^{2k}$, and 
	\begin{align*}
		\lambda_1(\Sigma_y) = \var[y_{nt}] = \sigma^2 \sum_{k=0}^{n-1} \alpha^{2k}
		=
		\begin{cases}
			\sigma^2 \, \dfrac{1-\alpha^{2n}}{1-\alpha^2} \; \leq \; \dfrac{\sigma^2}{1-\alpha^2} & \text{if } |\alpha| < 1 \; , \\[8pt]
			n \, \sigma^2 & \text{if } |\alpha| = 1 \; , \\[4pt]
			\sigma^2 \, \dfrac{\alpha^{2n}-1}{\alpha^2-1} & \text{if } |\alpha| > 1 \; .
		\end{cases} 
		\quad \blacksquare
	\end{align*}
}


\myproofof{rem_erdosrenyi}{
	Since any realization $A \geq 0$, we have $\rho(A) \geq \min_i \sum_{j=1}^n a_{ij} = a \min_i d_i^{in}$ by \cref{lemma_matrixproperties_2}.
	By \cref{lemma_stationarityNVARp1_necessary}, stationarity requires $|\lambda_i| < 1/|\alpha_p|$ for all eigenvalues $\lambda_i$ of $A$.
	Hence, on any realized $A$, $a < (|\alpha_p|\min_i d_i^{in})^{-1}$.

	We have $d_i^{in} \sim Bin(n,b)$ with $\mean[d_i^{in}]=nb$.
	Let $E_n = \bigcap_{i=1}^n \{ d_i^{in} \geq nb/2\}$ be the event that no in-degree falls below half its mean and $E_n^C$ its complement.
	By the union bound and the Chernoff lower tail $\prob[X \leq \mean X/2] \leq \exp\cbr{-\mean X/8}$ for a binomial $X$,
	$\prob[E_n^C] \leq \sum_{i=1}^n \prob[d_i^{in} < nb/2] \leq n \exp\cbr{-nb/8}$.
	Thus, $\prob[E_n]$ tends to one as $n \rightarrow \infty$.
	On $E_n$, we have $a < 2/(|\alpha_p| bn)$.
	So, with probability tending to one, stationarity requires $a = O(1/n)$.
	%

	Now let $a_n = c/n$. 
	The bounds on $c$ to ensure stationarity follow from \cref{lemma_stationarityNVARp1_sufficient}.
	Write $A_n = (c/n)B_n$, where $B_n$ has independent $Be(b)$ entries.
	Write $A_n= (cb/n)J_n+(c/n)(B_n-bJ_n)$, where $J_n$ is the matrix of ones,
	and suppose $b \leq 1/2$.
	By \citet[Theorem 1.16]{BasakRudelson2021},
	$\| B_n - bJ_n\| = O(\sqrt{n})$.\footnote{
		For a fixed $b \leq 1/2$, their condition $b \geq c_0 \log n/n$ holds for $n$ sufficiently large.
	}
	Since $s_1(B_n) = \| B_n \|$ and $\|bJ_n\| = nb$, the triangle inequality yields 
	$|s_1(B_n) - nb | \leq \| B_n - bJ_n\| = O(\sqrt{n})$ and therefore 
	$s_1(A_n) = c/n s_1(B_n) = cb + O(n^{-1/2}) \convprob cb$.
	By \citet[Remark 1.17]{BasakRudelson2021},
	$s_2(B_n) = O(\sqrt{nb})$.
	Thus, $s_2(A_n) = c/n s_2(B_n) = O(n^{-1/2}) \convprob 0$.
	For $b > 1/2$, proceed with the complementary Bernoulli matrix $B_n-bJ_n=-[(J_n-B_n)-(1-b)J_n]$ to reach the same conclusions.
	Finally, by \citet[Theorem 1.1 and Remark 1.2]{BasakRudelson2021}, $B_n$ has full rank with probability approaching one.
	Thus, the same holds for $A_n = (c/n)B_n$ at any finite $n$,
	and so all singular values of $A_n$ are non-zero with probability approaching one.
	Given these results for the singular values of $A_n$, the statements about eigenvalues of $\Sigma_y$ follow by \cref{prop_screeplot_NVARp1_sandwich}.
	$\blacksquare$
}




\subsection{DFM to NVAR}
\label{appsubsec_model_DFMtoNVAR}

As established by \citet{Pesaran2006} and subsequently applied repeatedly in the literature \citep[see e.g.][]{ChudikPesaran2011,CesaBianchi-Ferrero2021}, for large $n$, factors can be approximated as linear combinations of observations using appropriate weights.
Following \citet{ChudikPesaran2011}, I apply this technique to lagged rather than contemporaneous observations.
\cref{assW_granularity} requires weights to be granular so that no finite set of units retains non-negligible weight in the limit.
It is stated in the Euclidean form of \citet[Section 7, condition 2]{PesaranSchuermannWeiner2004}.\footnote{
	\citet{Pesaran2006} instead imposes $w^k_{i,n} = O(n^{-1})$ uniformly in $i$ and $\sum_{i=1}^n |w^k_{i,n}| \leq K$,
	which imply \cref{assW_granularity} with $\| w^k_n \|^2 \leq \max_i |w^k_{i,n}| \sum_i |w^k_{i,n}| = O(n^{-1})$ (see his footnote 5) and hence the rate $R_{it,n} = O_p(n^{-1/2})$.
	The same granularity assumption as mine is made in \citet{ChudikEtAl2011}.
	\cref{assW_granularity} is weaker because it permits any rate, e.g. averages over groups of $\sqrt{n}$ units. 

	\citet{Pesaran2006} also assumes the normalization $\sum_{i=1}^n w^k_{i,n} = 1$. This is not needed here because $A_n = \Lambda_n \Phi (W_n \Lambda_n)^{-1} W_n$ is invariant to $W_n \mapsto G W_n$ for any nonsingular $r \times r$ matrix $G$, so that $A_n$ depends on $W_n$ only through the space spanned by its rows and any rescaling of the weights is immaterial.
}
%
\cref{assW_rankcond} is the rank condition of \citet[Eq. (21)]{Pesaran2006}, stated for the square matrix $W_n \Lambda_n$ and strengthened by a bound on the inverse that is uniform in $n$. 
It implies that the rows of $W_n$ are linearly independent, since $r = \rank(W_n\Lambda_n) \leq \rank(W_n) \leq r$.

\myassumptionW{}{assW_granularity}{
	$W_n = [w^1_n, ..., w^r_n]'$ with $\| w^k_n \| \rightarrow 0$ as $n \rightarrow \infty$ for $k = 1:r$.
}

\myassumptionW{}{assW_rankcond}{
	$W_n \Lambda_n$ is full-rank with $\| (W_n \Lambda_n)^{-1} \| \leq K$ for all $n$.
}

\cref{lemma_DFMweightexistence} shows that such weights exist iff $\lambda_{min}(\Lambda_n'\Lambda_n) \to \infty$.
Thus, my NVAR-representation of a DFM in \cref{prop_DFM_to_NVARp1} does not admit weak factors, i.e. a factor $k$ with $\|\Lambda_{\cdot k}\|^2 \leq K$.

\mylemma{}{lemma_DFMweightexistence}{
	Let $\Lambda_n$ be $n \times r$. 
	There exist $r \times n$ matrices $W_n = [w^1_n, \dots, w^r_n]'$
	satisfying \cref{assW_granularity,assW_rankcond} 
	iff $\lambda_{min}(\Lambda_n'\Lambda_n) \to \infty$,
	in which case $W_n = (\Lambda_n'\Lambda_n)^{-1}\Lambda_n'$ is one such choice.
}

\myproof{
	Let $W_n$ satisfy \cref{assW_granularity,assW_rankcond}, 
	and let $v \in \reals^r$ with $\|v\| = 1$. 
	\cref{assW_rankcond} gives $\|W_n \Lambda_n v\| \geq 1 / \|(W_n\Lambda_n)^{-1}\| \geq 1/K$, and
	$\|W_n \Lambda_n v\| \leq \|W_n\| \, \|\Lambda_n v\| \leq \|W_n\|_F \, \|\Lambda_n v\|$ with
	$\|W_n\|_F^2 = \sum_{k=1}^r \|w^k_n\|^2 \to 0$ by W.1. Hence
	$$ \lambda_{min}(\Lambda_n'\Lambda_n) = \min_{\|v\| = 1} \|\Lambda_n v\|^2 \geq \frac{1}{K^2 \, \|W_n\|_F^2} \to \infty \; . $$
	
	Conversely, let $\lambda_{min}(\Lambda_n'\Lambda_n) \to \infty$ 
	and consider $W_n = (\Lambda_n'\Lambda_n)^{-1}\Lambda_n'$.
	Then $W_n \Lambda_n = I_r$, so \cref{assW_rankcond} holds with $K=1$.
	Also, 
	$\|w^k_n\|^2 = \sbr{ (\Lambda_n'\Lambda_n)^{-1} }_{kk} \leq 1/\lambda_{min}(\Lambda_n'\Lambda_n) \to 0$,
	so \cref{assW_granularity} holds. 
	$\blacksquare$
}

To represent the DFM as an NVAR($p,1$),
I also assume that the factors $f_t$ themselves follow an NVAR($p,1$) process. 
This is less restrictive than it may seem: for $p=1$, it means $f_t \sim$ VAR(1), while under $r=1$ it states that $f_t \sim$ AR($p$).

\myassumptionDFM{}{assDFM_factorIsNVARp1}{
	$f_t = \sum_{l=1}^p \phi_l \Phi f_{t-l} + \eta_t$ with $\Phi$ full-rank and $\eta_t \sim WN(0, \Sigma_\eta)$ uncorrelated with $\xi_{s,n}$ for all $t, s$.
}

\propositionmarker{prop_DFM_to_NVARp1}

\myrepproposition{NVAR($p,1$)-Representation of DFM}{prop_DFM_to_NVARp1}{
	Let $y_{t,n}$ evolve as in \cref{eq_DFM},
	assume \cref{assDFM_weakcsdep,assDFM_boundedloadings,assDFM_factorIsNVARp1} hold,
	and let $W_n$ be an $r \times n$ matrix that satisfies \cref{assW_granularity,assW_rankcond}.
	Then, for every $n$,
	\begin{align*}
		y_{t,n} = \sum_{l=1}^p \phi_l A_n y_{t-l,n} + u_{t,n} - R_{t,n} \; , \quad
		A_n = \Lambda_n \Phi (W_n \Lambda_n)^{-1} W_n \; , \quad
		R_{t,n} = \sum_{l=1}^p \phi_l A_n \xi_{t-l,n} \; ,
	\end{align*}
	with
	$u_{t,n} = \Lambda_n \eta_t + \xi_{t,n} \sim WN(0, \Lambda_n \Sigma_\eta \Lambda_n' + \Sigma_{\xi,n})$
	and
	$\rank(A_n) = r$.
	%
	As $n \rightarrow \infty$, we can write $y_{t,n}$ as in \cref{eq_NVARp1} with $\alpha_l = \phi_l$, $l = 1:p$ up to a remainder $R_{it,n} = O_p ( \max_k \| w^k_n \| )$ uniformly in $i = 1:n$, which is $R_{it,n} = O_p(n^{-1/2})$ if $\| w^k_n \| = O(n^{-1/2})$ for $k = 1:r$.\footnote{
		Because the factor representation is not unique, we can re-scale $A_n$ and $\phi$ to ensure $a_{ij,n} \in [-1,1]$.
	}
}

\myproofof{prop_DFM_to_NVARp1}{
	Let $\bar{\xi}_{t,n} \equiv W_n \xi_{t,n} \in \reals^r$ be the vector of weighted averages $\bar{\xi}^k_{t,n} = \sum_{i=1}^n w^k_{i,n} \xi_{it,n}$, $k = 1:r$.
	Left-multiplying \cref{eq_DFM} by $W_n$ and using \cref{assW_rankcond} yields
	\begin{align} \label{eq_factorsfromaverages}
		f_t = (W_n \Lambda_n)^{-1} W_n y_{t,n} - (W_n \Lambda_n)^{-1} \bar{\xi}_{t,n}  \; .
	\end{align}
	Under \cref{assDFM_factorIsNVARp1}, $y_{t,n} = \Lambda_n \br{ \sum_{l=1}^p \phi_l \Phi f_{t-l} + \eta_t } + \xi_{t,n}$.
	Inserting \cref{eq_factorsfromaverages} for $f_{t-l}$, we get
	\begin{align*}
		y_{t,n} = \sum_{l=1}^p \phi_l A_n y_{t-l,n} + u_{t,n} - R_{t,n} \; , \quad
		A_n = \Lambda_n \Phi (W_n \Lambda_n)^{-1} W_n \; , \quad
		R_{t,n} = \Lambda_n \Phi (W_n \Lambda_n)^{-1} \sum_{l=1}^p \phi_l \bar{\xi}_{t-l,n} = \sum_{l=1}^p \phi_l A_n \xi_{t-l,n} \; ,
	\end{align*}
	where $u_{t,n} = \Lambda_n \eta_t + \xi_{t,n}$.
	Since $\eta_t$ and $\xi_{t,n}$ are WN and mutually uncorrelated at all leads and lags, $u_{t,n} \sim WN(0, \Lambda_n \Sigma_\eta \Lambda_n' + \Sigma_{\xi,n})$.
	By \cref{assW_rankcond}, $\Lambda_n$ has full column rank and $W_n$ full row rank, and $\Phi$ has full rank by \cref{assDFM_factorIsNVARp1}, so that $\rank(A_n) = \rank(\Phi) = r$.

	It remains to show that $R_{t,n}$ vanishes as $n \rightarrow \infty$.
	Note that $\mean [ \bar{\xi}_{t,n} ] = 0$.
	Under \cref{assDFM_weakcsdep,assW_granularity},
	\begin{align*}
		\mean \| \bar{\xi}_{t,n} \|^2 = \text{tr} ( W_n \Sigma_{\xi,n} W_n' ) \leq \| \Sigma_{\xi,n} \| \sum_{k=1}^r \| w^k_n \|^2 \leq K \sum_{k=1}^r \| w^k_n \|^2 \rightarrow 0 \; ,
	\end{align*}
	so that $\bar{\xi}_{t,n} \overset{q.m.}{\rightarrow} 0$, as in \citet[Remark 1 and Eq. (31)]{ChudikPesaran2011}.
	%
	By \cref{eq_factorsfromaverages}, this is the usual approximation of $f_t$ by the cross-section averages $(W_n \Lambda_n)^{-1} W_n y_{t,n}$.
	For the NVAR representation, the approximation error must remain negligible after being passed through the loadings of every unit. 
	Write the $i$th element of $R_{t,n}$ as $R_{it,n} = c_{i,n}' v_{t,n}$ with $c_{i,n}' \equiv \Lambda_{i\cdot,n} \Phi (W_n \Lambda_n)^{-1} \in \reals^{1 \times r}$ and $v_{t,n} \equiv \sum_{l=1}^p \phi_l \bar{\xi}_{t-l,n}$.
	By \cref{assDFM_boundedloadings,assW_rankcond}, $\| c_{i,n} \| \leq \| \Lambda_{i\cdot,n} \| \, \| \Phi \| \, \| (W_n \Lambda_n)^{-1} \| \leq K$ for all $i$ and $n$.
	Because $\bar{\xi}_{t,n}$ is WN, $\mean \| v_{t,n} \|^2 = \sum_{l=1}^p \phi_l^2 \, \mean \| \bar{\xi}_{t-l,n} \|^2 \leq K \sum_{k=1}^r \| w^k_n \|^2$. Hence, by the Cauchy--Schwarz inequality,
	\begin{align*}
		\max_{i \leq n} \mean [ R_{it,n}^2 ] \leq \max_{i \leq n} \| c_{i,n} \|^2 \, \mean \| v_{t,n} \|^2 \leq K \sum_{k=1}^r \| w^k_n \|^2 \rightarrow 0 \; ,
	\end{align*}
	so that $R_{it,n} \overset{q.m.}{\rightarrow} 0$ and, by Chebyshev's inequality, $R_{it,n} = O_p ( \max_k \| w^k_n \| )$,\footnote{
        Let $b_n = \max_k \|w^k_n\|$ so that $\sum_k \|w^k_n\|^2 \leq r b_n^2$.
        Then, since $\mean[R_{it,n}]=0$, Chebyshev's inequality gives 
        $\prob[|R_{it,n}| > Mb_n] \leq \mean[R_{it,n}^2]/(M^2b_n^2)$ which is $\leq Kr/M^2$ by the above.
    } 
    both uniformly in $i = 1:n$.
    $\blacksquare$
}

As stated above, \cref{prop_DFM_to_NVARp1} can only accommodate strong factors,
i.e. factors $k$ with $\|\Lambda_{\cdot k}\|^2 \rightarrow \infty$.
With bounded loadings (\cref{assDFM_boundedloadings}),
this means that factors' support cannot vanish with $n$, i.e. factors $f_{kt}$ with $|G_{k,n}| \rightarrow \infty$.
%
%
Intuitively, if only finitely many units load on a factor, this factor cannot be recovered by averaging those units' observables because their idiosyncratic noise does not wash out \citep[see][Remark 3.2]{ChudikEtAl2011}.\footnote{
	Formally, let $\Lambda_n \in \{0,1\}^{n \times r}$ and suppose a factor $k$ has bounded support $|G_{k,n}| \leq m < n$.
	Then, for every row $k'$ of $W_n\Lambda_n$, 
	$|w^{k'\prime}_n\Lambda_{\cdot k,n}| = | \sum_{i \in G_{k,n}} w^{k'}_{i,n} | \leq \sqrt{m}\|w^{k'}_n\| \rightarrow 0$ under \cref{assW_granularity}, so that $\|(W_n\Lambda_n)^{-1}\| \geq 1/\|W_n\Lambda_{\cdot k,n}\| \rightarrow \infty$, meaning that no granular $W_n$ can satisfy \cref{assW_rankcond} in that case.
}
\todo{how is this related to the fact that the number of sparse factors is not identified asymptotically \citep[p. 250]{Onatski2012} ?}
\todo{how does Simon analyze sparse factors, then? Doesn't he do large n ?}
Under factors with $|G_{k,n}| \rightarrow \infty$,
sparse factors ($|G_{k,n}|<n$) are admitted when their supports grow (and do not become asymptotically collinear).
Choosing weights as group averages then still offers a networked interpretation of the DFM.
Suppose $\Lambda_n \in \{0,1\}^{n \times r}$ and take $w^k_n = \iota_{G_{k,n}}/|G_{k,n}|$ so that $\|w^k_n\|^2 = 1/|G_{k,n}|$, $w^{k\prime}_n\Lambda_{\cdot k,n} = 1$ and the remainder rate $O_p(\max_k \|w^k_n\|) = O_p((\min_k |G_{k,n}|)^{-1/2})$ is governed by the weakest factor.
If factor supports $\{G_{k,n}\}_{k=1}^r$ are disjoint, then $W_n\Lambda_n = I_r$ and $A_n=\Lambda_n\Phi W_n$ gives
$a_{ij,n} = \Phi_{k_n(i),k_n(j)}/|G_{k_n(j),n}|$.\footnote{
	Note that this presumes that every unit belongs to some $G_{k,n}$. If some unit $i$ does not, then $A_{i\cdot,n}=0$.
}
The implied $A_n$ is a stochastic-block-type network whose communities are defined by factor supports, where $k_n(i)$ denotes the community of node $i$.
Every node in community $k$ transmits innovations to every node in group $k'$ with strength $\Phi_{k',k}/|G_{k,n}|$, and $\Phi$ is the block-level adjacency matrix that summarizes the aggregated transmission strengths among communities.
\todo{and what if they are not disjoint? Can we say smth briefly about that?}

\myremark{Networked Factor-Errors}{rem_factorerrors}{
	Under an NVAR($p,1$), the factor innovations in the representation of \cref{prop_NVARp1_to_DFM} are $\eta_t = C \sum_{l=1}^p \alpha_l e_{t-l}$,
	i.e. the $k$-th common shock aggregates the lagged idiosyncratic shocks $e_{j,t-l}$ of all nodes $j$ with weights $\alpha_l c_{kj}$; under the canonical normalization $\Lambda = A_{\cdot\calJ}$, $c_{kj}$ is the coordinate of node $j$'s transmission pattern along that of representative sender $j_k$.
	They are WN only for $p = 1$, and they are correlated with $\xi_{t-1}, ..., \xi_{t-p}$ since $\mathrm{Cov}(\eta_t, \xi_{t-l}) = \alpha_l C \Sigma$,
	so that this DFM lies outside the class of \cref{assDFM_factorIsNVARp1}.
}



% ...



\section{NVAR: Identification \& Inference}
\label{appsec_NVARIDINFERENCE}

\subsection{Posterior Derivations}
\label{appsubsec_NVARIDINFERENCE_posteriors}

\paragraph*{$\mathbf{\alpha|A,\Sigma}$}

The (conditional) likelihood under an NVAR($p,1$) with $e_t \sim N(0,\Sigma)$ is
\begin{align*}
	p(Y_{1:n,1:T}|\alpha,A,\Sigma,Y_{1:n,-p+1:0}) = \prod_{t=1}^T p(y_t|\theta,y_{t-p:t-1}) 
	&= \prod_{t=1}^T (2\pi)^{-n/2} |\Sigma|^{-1/2} \exp \cbr{ -\frac{1}{2} e_t'\Sigma^{-1} e_t } \\
	&= (2\pi)^{-nT/2} |\Sigma|^{-T/2} \exp \cbr{ -\frac{1}{2} \sum_{t=1}^T e_t'\Sigma^{-1} e_t } \; ,
\end{align*}
where $e_t = y_t - \sum_{l=1}^p \alpha_l A y_{t-l} = y_t - X_t \alpha$. I write it in short as $p(Y|\alpha,A,\Sigma)$.
Under a Uniform prior for $\alpha$, $p(\alpha) \propto c$, we get the conditional posterior
\begin{align*}
    p(\alpha | Y, A, \Sigma) &\propto p(Y|\alpha,\Sigma)p(\alpha) 
    \propto \exp \cbr{ -\frac{1}{2}\cbr{ \alpha' \sbr{ \sum_{t=1}^T X_t'\Sigma^{-1}X_t }\alpha - 2 \alpha'\sbr{\sum_{t=1}^T X_t' \Sigma^{-1}y_t } } } \; ,
\end{align*}
which shows that
$$ \alpha \mid (Y, A, \Sigma) \sim N \br{ \hat \alpha, \bar{V}_\alpha } \; , \quad \text{with} \quad \bar{V}_\alpha = \sbr{\sum_{t=1}^T X_t'\Sigma^{-1}X_t }^{-1} \; , \quad \hat\alpha = \bar{V}_\alpha \sbr{ \sum_{t=1}^T X_t' \Sigma^{-1} y_t } \; .$$

\paragraph*{$\mathbf{\Sigma|\alpha,A}$}

Under a uniform prior for $\Sigma$, we get
\begin{align*}
	p(\Sigma|Y,\alpha,A) \propto p(Y|\alpha,\Sigma) 
		\propto |\Sigma|^{-T/2} \exp \cbr{ -\frac{1}{2} \sum_{t=1}^T e_t'\Sigma^{-1} e_t } 
		= |\Sigma|^{-T/2} \exp \cbr{ -\frac{1}{2} \trace\sbr{ \Sigma^{-1} E'E } } \; ,
\end{align*}
where $E$ is $T \times n$ and stacks $e_t$ along rows. This shows that
\begin{align*}
	\Sigma\mid(Y,\alpha,A) \sim IW(\bar{S},\bar{v}) \; , \quad \bar{S} = E'E \; , \quad \bar{v} = T-n-1 \; ,
\end{align*}
whose mode is $\hat\Sigma = E'E/T$.
Under $\Sigma=\diag(\sigma^2_1,...,\sigma^2_n)$, flat priors on $\sigma^2_i$ lead to conditional posteriors 
$\sigma_i^2 \mid (Y, \alpha, A) \sim IG\br{ T/2-1 , e_i'e_i / 2 }$, $i=1:n$, whose modes are $\hat\sigma_i^2 = T^{-1} e_i'e_i$.

\paragraph*{$\mathbf{A|\alpha,\Sigma}$ under Normal Prior}

Let $a_i = A_{i\cdot}'$ and $b_i = B_{i\cdot}'$ denote the $i$th rows of $A$ and $B$, written as column vectors, 
and let $Y_{\cdot i}$ denote the $i$th column of $Y$.
Under $\Sigma = \diag(\sigma_1^2,...,\sigma_n^2)$ and independent priors $a_{ij} \sim N(b_{ij},\lambda_a^{-1})$, both the likelihood and the prior factorize across the rows of $A$:
\begin{align*}
	\sum_{t=1}^T \br{ y_t - A z_t }'\Sigma^{-1} \br{ y_t - A z_t } = \sum_{i=1}^n \sigma_i^{-2} \| Y_{\cdot i} - Z a_i \|^2 
	\quad \text{and} \quad 
	\sum_{i,j=1}^n (a_{ij}-b_{ij})^2 = \sum_{i=1}^n \| a_i - b_i \|^2 \; .
\end{align*}
Hence,
\begin{align*}
	p(A|Y,\alpha,\Sigma,B,\lambda_a) &\propto p(Y|\alpha,A,\Sigma)p(A|B,\lambda_a) 
		\propto \prod_{i=1}^n \exp \cbr{ -\frac{1}{2} \sbr{ \sigma_i^{-2} \| Y_{\cdot i} - Z a_i \|^2 + \lambda_a \| a_i - b_i \|^2 } } \\
		&\propto \prod_{i=1}^n \exp \cbr{ -\frac{1}{2} \sigma_i^{-2} \sbr{ a_i' \br{ Z'Z + \lambda_a \sigma_i^2 I_n } a_i - 2 a_i' \br{ Z'Y_{\cdot i} + \lambda_a \sigma_i^2 b_i } } } \; .
\end{align*}
Thus, the rows $a_i$ of $A$ are conditionally independent, with
\begin{align*}
	a_i \mid (Y,\alpha,\Sigma,B,\lambda_a) \sim N \br{ \hat a_i , \sigma_i^2 \bar U_i } \; , \quad 
	\bar U_i = \br{ Z'Z + \lambda_a \sigma_i^2 I_n }^{-1} \; , \quad 
	\hat a_i = \bar U_i \br{ Z'Y_{\cdot i} + \lambda_a \sigma_i^2 b_i } \; .
\end{align*}
Under $\Sigma = \sigma^2 I_n$, we have $\bar U_i = \bar U_A = \br{ Z'Z + \lambda_a \sigma^2 I_n }^{-1}$ for all $i$, 
and this reduces to the matrix-variate Normal 
$A \mid (Y,\alpha,\Sigma,B,\lambda_a) \sim MN \br{ \hat A, \sigma^2 I_n, \bar U_A }$ 
with $\hat A' = \bar U_A \br{ Z'Y + \lambda_a \sigma^2 B' }$.\footnote{
	For a general $\Sigma$,
	$vec(A') \mid (Y,\alpha,\Sigma,B,\lambda_a) \sim N \br{ \bar V \sbr{ (\Sigma^{-1} \otimes Z') vec(Y) + \lambda_a vec(B') } , \bar V }$ 
	with $\bar V = \br{ \Sigma^{-1} \otimes Z'Z + \lambda_a I_{n^2} }^{-1}$.
	This yields a matrix-variate Normal distribution for $A$ only if $\Sigma \propto I_n$ because only then is $\bar V^{-1}$ a Kronecker product.
}
Its mean and mode, $\hat A$ with rows $\hat a_i'$, minimizes $Q^R_{n,T}(\alpha,A,\Sigma)$ over $A$ given $(\alpha,\Sigma)$.

Under the normalization $\|\alpha\|_2 = 1$ and a Uniform prior, $p(\alpha|Y,A,\Sigma)$ is the kernel of $N \br{ \hat \alpha, \bar{V}_\alpha }$ restricted to the unit sphere.
Its mode is $\tilde\alpha = \br{ M - \mu I_p }^{-1} c$, with $M = \bar V_\alpha^{-1}$, $c = \sum_{t=1}^T X_t'\Sigma^{-1}y_t$ and $\mu \leq \lambda_{min}(M)$ such that $\|\tilde\alpha\|_2 = 1$.
To see this, note that $N = M - \mu I_p$ is p.s.d. and $N\tilde\alpha = c$. Hence, for any $\alpha$ with $\|\alpha\|_2 = 1$, using $\alpha'\alpha = \tilde\alpha'\tilde\alpha$,
$$ \br{ \alpha' M \alpha - 2 c'\alpha } - \br{ \tilde\alpha' M \tilde\alpha - 2 c'\tilde\alpha } = (\alpha - \tilde\alpha)' N (\alpha - \tilde\alpha) \geq 0 \; . $$

Under Uniform priors for $\alpha$ and $\sigma_1^2,...,\sigma_n^2$, the joint posterior of $(\alpha,A,\Sigma)$ is 
\begin{align*}
	p(\alpha,A,\Sigma | Y, B, \lambda_a) &\propto p(Y|\alpha,A,\Sigma)p(A|B,\lambda_a) \\
		&\propto |\Sigma|^{-T/2} \exp \cbr{ -\frac{1}{2} \sum_{t=1}^T \br{ y_t - A z_t }'\Sigma^{-1} \br{ y_t - A z_t } } \exp \cbr{ -\frac{1}{2}\lambda_a \sum_{i,j=1}^n (a_{ij}-b_{ij})^2 } \; .
\end{align*}
Since $-2 \log p(\alpha,A,\Sigma | Y, B, \lambda_a) = Q^R_{n,T}(\alpha,A,\Sigma) + const$, the joint posterior mode minimizes $Q^R_{n,T}$.

\paragraph*{$\mathbf{A|\alpha,\Sigma}$ under Laplace Prior}

Under $\Sigma = \diag(\sigma_1^2,...,\sigma_n^2)$ and independent priors $a_{ij} \sim \text{Laplace}(b_{ij},\lambda_a^{-1})$ with density $p(a_{ij}|b_{ij},\lambda_a) = \frac{\lambda_a}{2}\exp\cbr{ -\lambda_a |a_{ij}-b_{ij}| }$, 
the conditional posterior of $A$ again factorizes across rows.
Writing $d_i = a_i - b_i$, $r_i = Z'(Y_{\cdot i} - Z b_i)$, $\kappa_i = \lambda_a \sigma_i^2$ and $\|v\|_1 = \sum_j |v_j|$ for a vector $v$, we get
\begin{align*}
	p(A|Y,\alpha,\Sigma,B,\lambda_a) &\propto \prod_{i=1}^n \exp \cbr{ -\frac{1}{2} \sigma_i^{-2} \| Y_{\cdot i} - Z a_i \|^2 - \lambda_a \| a_i - b_i \|_1 } \\
		&\propto \prod_{i=1}^n \exp \cbr{ -\frac{1}{2} \sigma_i^{-2} \sbr{ d_i' Z'Z d_i - 2 r_i' d_i + 2 \kappa_i \| d_i \|_1 } } \; .
\end{align*}
On each orthant $\cbr{ d_i : \text{sign}(d_i) = s }$, $s \in \cbr{-1,1}^n$, the penalty is linear, $\|d_i\|_1 = s'd_i$. 
Hence, if $Z'Z$ is non-singular, the conditional posterior of $a_i$ is, on each orthant and up to an orthant-specific constant, 
the density of $N \br{ b_i + (Z'Z)^{-1}(r_i - \kappa_i s) , \sigma_i^2 (Z'Z)^{-1} }$.
Its mode, the Lasso estimator $\hat a_i = b_i + \hat d_i$, minimizes the convex function $d' Z'Z d - 2 r_i' d + 2 \kappa_i \|d\|_1$, uniquely if $Z'Z$ is non-singular. 
It is characterized by the Karush-Kuhn-Tucker conditions \citep[eqs. (5.60)--(5.61), p. 121]{HastieTibshiraniWainwright2015}: with $g = r_i - Z'Z \hat d_i$,
$$ g_j = \kappa_i \, \text{sign}(\hat d_{ij}) \quad \text{if} \; \hat d_{ij} \neq 0 \; , \quad |g_j| \leq \kappa_i \quad \text{if} \; \hat d_{ij} = 0 \; . $$
Hence, given the set $\calS = \{ j : \hat d_{ij} \neq 0 \}$ of links that deviate from $B$ and the signs $s = \text{sign}(\hat d_{i\calS})$ of these deviations, 
$$ \hat d_{i\calS} = \br{ (Z'Z)_{\calS\calS} }^{-1} \br{ r_{i\calS} - \kappa_i s }  \quad \text{and} \quad \hat d_{ij} = 0 \; \text{for} \; j \notin \calS \; , $$
which is the form of the Lasso solution between two knots of the LARS path \citep[eq. (3.1), p. 416]{EfronEtAl2004}.
I find $(\calS,s)$ by coordinate descent \citep[Sections 2.1--2.2]{FriedmanEtAl2010}, iterating over $j=1:n$ on the conditional modes 
$\hat d_{ij} | d_{i,-j} = \text{soft}\br{ r_{ij} - \sum_{k \neq j} (Z'Z)_{jk} d_{ik} \, , \, \kappa_i } / (Z'Z)_{jj}$, 
with $\text{soft}(x,\kappa) = \text{sign}(x)\max\cbr{ |x|-\kappa, 0 }$, 
and compute $\hat d_i$ from the closed form above, accepting it once it satisfies the Karush-Kuhn-Tucker conditions, 
as in the working-set approach of \citet[Section 7]{TibshiraniEtAl2012}.

Under the normalization $\|\alpha\|_1 = 1$ and a Uniform prior on the L1 unit sphere, 
the mode of $p(\alpha|Y,A,\Sigma)$ minimizes $\alpha' M \alpha - 2 c'\alpha$ over $\cbr{ \alpha : \|\alpha\|_1 = 1 }$, 
with $M = \sum_{t=1}^T X_t'\Sigma^{-1}X_t$ and $c = \sum_{t=1}^T X_t'\Sigma^{-1}y_t$.
This set is the union of the faces 
$F_{\calS,s} = \cbr{ \alpha : \alpha_l = 0 \; \text{for} \; l \notin \calS , \; s_l \alpha_l > 0 \; \text{for} \; l \in \calS , \; s'\alpha_\calS = 1 }$, 
one for each non-empty $\calS \subseteq \cbr{1,...,p}$ and $s \in \cbr{-1,1}^{|\calS|}$, each of which is open in its affine hull. 
The minimizer is therefore a stationary point of the quadratic on the affine hull of one face, i.e. it solves 
$$ \bmat{ 2 M_{\calS\calS} & s \\ s' & 0 } \bmat{ \alpha_\calS \\ \nu } = \bmat{ 2 c_\calS \\ 1 } $$
for some $(\calS,s)$, where $\nu$ is a Lagrange multiplier. 
Solving this system for all $3^p-1$ pairs $(\calS,s)$, discarding the solutions that lie outside their face, and selecting the one with the lowest value of $\alpha' M \alpha - 2 c'\alpha$ yields the mode.

Under Uniform priors for $\alpha$ and $\sigma_1^2,...,\sigma_n^2$, 
$-2 \log p(\alpha,A,\Sigma | Y, B, \lambda_a) = Q^L_{n,T}(\alpha,A,\Sigma) + const$, 
so that the joint posterior mode minimizes $Q^L_{n,T}$.

\subsection{Model Selection}
\label{appsubsec_NVARIDINFERENCE_modelselection}

For a given $\lambda_a$, let $SSR_i(\lambda_a) = \sum_{t=1}^T \hat e_{it}^2$ denote the sum of squared residuals of unit $i$ at the estimate $(\hat\alpha,\hat A,\hat\Sigma)$ under $\lambda_a$, and let $N = nT$.
I select $\lambda_a$ by minimizing one of the following criteria.\footnote{
	Each criterion is minimized along a decreasing grid of $\lambda_a$, with each estimate initialized at the previous one, followed by a refinement between the best grid points. 
	For NVAR-L, the minimizer lies at a value of $\lambda_a$ at which the set of links with $\hat a_{ij} \neq b_{ij}$ changes \citep[Theorem 3]{ZouHastieTibshirani2007}.
}

\paragraph*{AIC/BIC} 

Following \citet[eqs. (2.15)--(2.16)]{ZouHastieTibshirani2007},
$$ IC(\lambda_a) = \frac{1}{N} \sum_{i=1}^n \frac{SSR_i(\lambda_a)}{\bar\sigma_i^2} + \frac{w_N}{N} \, df(\lambda_a) \; , $$
with $w_N = 2$ (AIC) or $w_N = \log N$ (BIC), and $\bar\sigma_i^2 = SSR_i(0)/T$, the ML estimate of $\sigma_i^2$ without penalty, held fixed across $\lambda_a$.
For NVAR-L, $df(\lambda_a)$ is the number of links with $\hat a_{ij} \neq b_{ij}$ (Theorem 1) plus $p-1$ (if $\hat A \neq 0$).
For NVAR-R, it is the trace of the hat-matrix of the Ridge-step (eq. (1.2)) plus $p-1$,
$df(\lambda_a) = \sum_{i=1}^n \sum_{k=1}^n \delta_k / (\delta_k + \lambda_a \hat\sigma_i^2) + p - 1$, where $\delta_1,...,\delta_n$ are the eigenvalues of $Z'Z$.
The AIC tends to select the model that predicts best, the BIC the true sparse model (p. 2182).

\paragraph*{AICdf/BICdf} 

These are as above but use $\bar\sigma_i^2 = SSR_i(0)/(T - df(0)/n)$, the variance of the unpenalized fit corrected for its degrees of freedom, as recommended by \citet[p. 423]{EfronEtAl2004}. 
It avoids a problem with AIC/BIC if $n$ is small relative to $T$;
then $SSR_i(0)/T$ understates $\sigma_i^2$, which lowers the effective weight on $df(\lambda_a)$ and leads to too little shrinkage.

\paragraph*{AIC0/BIC0} 

These are as above but take $\bar\sigma_i^2$ to be the variance under $A = B$, the limit as $\lambda_a \rightarrow \infty$.
For $B=0$, we have $\bar\sigma_i^2 = T^{-1}\sum_{t=1}^T y_{it}^2$. 
Since nothing is fitted, this avoids the downward bias of $SSR_i(0)/T$, but it overstates $\sigma_i^2$ for predictable series, which leads to more shrinkage.

\paragraph*{AICc} 

This is the AIC of \citet{HurvichTsai1989}, applied equation by equation and summed,
$$ AICc(\lambda_a) = \frac{1}{N} \sum_{i=1}^n \sbr{ T \log \br{ SSR_i(\lambda_a)/T } + T \, \frac{T + k_i}{T - k_i - 2} } \; , $$
where $k_i = df_i(\lambda_a) + (p-1)/n$ and $df_i(\lambda_a)$ is the contribution of row $i$ to $df(\lambda_a)$. 
It corrects the small-sample bias of the AIC when the number of parameters per equation is not small relative to $T$.


\section{Application Details}
\label{appsec_app}




\subsection{Factor Model Estimation}
\label{appsubsec_app_EstFM}

\paragraph*{Dynamic Factor Model (DFM)}

The DFM relates the demeaned data $y_t$ ($n \times 1$) to $r$ latent factors $f_t$ that follow a VAR($p$):
\begin{align*}
	y_t &= \Lambda f_t + \xi_t \; , &\;& \xi_t \sim N(0,\Sigma_\xi) \; , \quad \Sigma_\xi = \diag(\sigma^2_{\xi,1},...,\sigma^2_{\xi,n}) \; , \\
	f_t &= \Phi_1 f_{t-1} + ... + \Phi_p f_{t-p} + \eta_t \; , &\;& \eta_t \sim N(0,I_r) \; .
\end{align*}
The factors are normalized by $\var[\eta_t] = I_r$ and by restricting the first $r$ rows of $\Lambda$ to be lower-triangular with positive diagonal elements.
This adapts the normalization of the static factor model in \citet[eqs. (3) and (21)]{GewekeZhou1996}, who impose $\var[f_t] = I_r$ instead.
I estimate $(\Lambda, \Phi_1,...,\Phi_p, \Sigma_\xi)$ by maximum likelihood,
evaluating the exact Gaussian likelihood with the Kalman filter, initialized at the stationary distribution of the factors.
The likelihood is maximized numerically from several starting values around the principal-components estimates, 
using EM iterations \citep[eqs. (5)--(7), p. 137]{BanburaModugno2014} followed by a quasi-Newton method (L-BFGS) with the analytic score.
Forecasts are $\hat y_{T+h} = \hat\Lambda \hat f_{T+h|T}$, where $\hat f_{T+h|T}$ iterates the estimated factor VAR forward from the Kalman-filtered factors at the forecast origin; 
at later origins, the parameters are kept and only the factors are filtered anew.

\paragraph*{Principal Components (PC) Factor Model}

The PC factor model has the same structure as the DFM,
$$ y_t = \Lambda f_t + \xi_t \; , \quad f_t = \Phi_1 f_{t-1} + ... + \Phi_p f_{t-p} + \eta_t \; , $$
but estimates the factors by the principal components of the standardized data \citep{StockWatson2002} rather than treating them as latent states.
With $D = \diag(d_1,...,d_n)$, $d_i = \br{ T^{-1}\sum_{t=1}^T y_{it}^2 }^{1/2}$, and $\tilde y_t = D^{-1} y_t$, 
let $V$ ($n \times r$) collect the orthonormal eigenvectors of $T^{-1}\sum_{t=1}^T \tilde y_t \tilde y_t'$ that belong to its $r$ largest eigenvalues.
The estimated factors are $\hat f_t = V'\tilde y_t$ and the loadings in the units of $y_t$ are $\hat\Lambda = DV$.
I estimate the VAR($p$) for $\hat f_t$ by OLS without intercept and forecast $\hat y_{T+h} = \hat\Lambda \hat f_{T+h|T}$, where $\hat f_{T+h|T}$ iterates the estimated VAR forward from $\hat f_T,...,\hat f_{T-p+1}$;
at later origins, $D$, $V$ and the VAR coefficients are kept and only the factors $\hat f_t = V'D^{-1}y_t$ are computed on the longer sample.




\subsection{Results}
\label{appsubsec_app_results}

\begin{table}
	\caption{Aggregate Output Dynamics: Estimated Links \& the Input-Output Network}
	\label{tab_app_secIP_links_aggforc}
	\centering
	\footnotesize
	\setlength{\tabcolsep}{3pt}
	\begin{tabular}{L{1.4cm}C{1.55cm}C{1.55cm}C{1.55cm}C{1.55cm}C{1.55cm}C{1.55cm}C{1.55cm}C{1.55cm}}
		\hline \hline \tabspaceAfterRule
		& \multicolumn{4}{C{6.7cm}}{Regression of $\hat a_{ij}$ on $a_{ij}$} & \multicolumn{4}{C{6.7cm}}{Regression of $\one{\hat a_{ij} \geq 0.01}$ on $\one{a_{ij} \geq 0.01}$} \tabspaceAfterHeaderRow
		\cmidrule(lr){2-5} \cmidrule(lr){6-9}
		& \multicolumn{2}{C{3.2cm}}{Optimal-Forecast Model} & \multicolumn{2}{C{3.2cm}}{$\lambda_a$ Halved} & \multicolumn{2}{C{3.2cm}}{Optimal-Forecast Model} & \multicolumn{2}{C{3.2cm}}{$\lambda_a$ Halved} \tabspaceAfterHeaderRow
		& \multicolumn{2}{c}{\scriptsize AICdf, $p=3$} & \multicolumn{2}{c}{\scriptsize $\lambda_a=12$, $p=3$} & \multicolumn{2}{c}{\scriptsize AICdf, $p=3$} & \multicolumn{2}{c}{\scriptsize $\lambda_a=12$, $p=3$} \tabspaceAfterHeaderRow
		\cmidrule(lr){2-3} \cmidrule(lr){4-5} \cmidrule(lr){6-7} \cmidrule(lr){8-9}
		Links & all & $\hat{a}_{ij}\neq 0$ & all & $\hat{a}_{ij}\neq 0$ & all & $\hat{a}_{ij}\neq 0$ & all & $\hat{a}_{ij}\neq 0$ \tabspaceAfterHeaderRow \cline{1-9}
		\tabspaceAfterRule
		Constant & 0.004\rlap{$^{***}$} & 0.014\rlap{$^{***}$} & 0.005\rlap{$^{***}$} & 0.011\rlap{$^{***}$} & 0.050\rlap{$^{***}$} & 0.197\rlap{$^{***}$} & 0.051\rlap{$^{***}$} & 0.111\rlap{$^{***}$} \tabspaceAfterBodyRow
		 & (0.000) & (0.001) & (0.000) & (0.001) & (0.004) & (0.017) & (0.006) & (0.013) \tabspaceAfterBodyRow
		IO link & 0.031\rlap{$^{***}$} & 0.130\rlap{$^{***}$} & 0.034 & 0.064 & 0.094\rlap{$^{***}$} & 0.333\rlap{$^{***}$} & 0.116\rlap{$^{***}$} & 0.251\rlap{$^{***}$} \tabspaceAfterBodyRow
		 & (0.013) & (0.063) & (0.024) & (0.051) & (0.017) & (0.055) & (0.022) & (0.046) \tabspaceAfterHeaderRow \cline{1-9}
		\tabspaceAfterRule
		$N$ & 13572 & 3467 & 13572 & 6267 & 13572 & 3467 & 13572 & 6267 \tabspaceAfterBodyRow
		$R^2$ & 0.000 & 0.002 & 0.000 & 0.000 & 0.002 & 0.008 & 0.002 & 0.004 \tabspaceAfterBodyRow
		\tabspaceAfterRule
		\bottomrule
		\multicolumn{9}{L{15.4cm}}{\scriptsize {\em Notes:}
		The table reports OLS regressions of the off-diagonal links of the NVAR-L estimated for sectoral IP growth on a constant and the corresponding links of the input-output network.
		Columns 1--4 use the links themselves, $\hat a_{ij}$ and $a^{IO}_{ij}$.
		Columns 5--8 use binarized links, $\hat b_{ij} = \text{sign}(\hat a_{ij}) \one{|\hat a_{ij}| \geq 0.01}$ and $\one{a^{IO}_{ij} \geq 0.01}$.
		In all columns, $\hat A$ is rescaled such that $\max_{ij}|\hat a_{ij}| = 0.99$, in columns 5--8 before binarizing.
		Columns 1--2 and 5--6 refer to the NVAR-L that is ex-post optimal for forecasting aggregate IP growth, with $\lambda_a$ selected by the criterion and the lag length $p$ shown in the third header row.
		Columns 3--4 and 7--8 refer to an NVAR-L with $\lambda_a$ set to half of that value and with the same $p$. 
		Within each pair of columns, the left regression uses all links, the right one only the links with $|\hat a_{ij}| \geq 0.01$, for which $\hat b_{ij} = \pm 1$.
		The parentheses show heteroskedasticity-robust (HC1) standard errors.
		$^{***}$, $^{**}$ and $^{*}$ denote significance at the 5\%, 10\% and 15\% level, respectively, based on two-sided $t$-tests with these standard errors and $N-2$ degrees of freedom.
		}\\
	\end{tabular}
	\vspace*{-15pt}
\end{table}

\end{appendix}

\end{document}